\documentclass[11pt,letterpaper,oneside]{article}

\usepackage[T1]{fontenc}
\usepackage[utf8]{inputenc}
\usepackage{lmodern}
\usepackage[margin=1in]{geometry}
\usepackage{microtype}
\usepackage{amsmath,amsthm,amssymb,color}
\usepackage{graphicx}
\usepackage{float}
\usepackage[section]{placeins}
\usepackage{etoolbox}
\pretocmd{\subsection}{\FloatBarrier}{}{\errmessage{Cannot install subsection float barrier}}
\pretocmd{\subsubsection}{\FloatBarrier}{}{\errmessage{Cannot install subsubsection float barrier}}
\usepackage{algorithm}
\usepackage{algpseudocode}
\usepackage[numbers,square]{natbib}
\usepackage{url}
\usepackage[hidelinks]{hyperref}
\hypersetup{pdftitle={Conformal Predictive Recognition for Goodness of Fit},
  pdfauthor={Leo Murao Watson, Ricardo Baptista, Radu V. Craiu, Joshua Speagle}}
\numberwithin{equation}{section}
\allowdisplaybreaks
\providecommand{\doiurl}[1]{\url{#1}}

\newtheorem{thm}{Theorem}
\newtheorem{prop}{Proposition}
\newtheorem{remark}{Remark}
\newtheorem{lemma}{Lemma}
\newtheorem{cor}{Corollary}

\newtheorem*{cpguarantee}{Theorem}

\theoremstyle{remark}

\newcommand{\bY}{\mathbf{Y}}
\newcommand{\ba}{\mathbf{a}}

\newcommand{\Pb}{\mathbb{P}}

\newcommand{\R}{\mathbb{R}}

\newcommand{\Ns}{\mathcal{N}}

\newcommand{\Ss}{\mathcal{S}}

\newcommand{\Ys}{\mathcal{Y}}

\newcommand{\Ybar}{\overline{Y}}

\renewcommand{\iff}{\Leftrightarrow}

\newcommand{\Cp}{\partial C_{n}^{\alpha}}  %

\usepackage{stmaryrd}

\title{Conformal Predictive Recognition for Goodness of Fit}
\author{%
  Leo Murao Watson\thanks{Corresponding author. Email: \href{mailto:leo.watson@mail.utoronto.ca}{\nolinkurl{leo.watson@mail.utoronto.ca}}.} \quad Ricardo Baptista\\[0.4em]
  Radu V. Craiu \quad Joshua Speagle\\[0.6em]
  {\normalsize Department of Statistical Sciences, University of Toronto, Canada}}
\date{}

\begin{document}
\maketitle

\begin{abstract}

We introduce \emph{conformal predictive recognition} (CPR), a goodness-of-fit diagnostic that compares the boundary of a predictive region under a hypothesized probability distribution with the boundary of a conformal prediction set constructed from the observations. The Hausdorff distance between the boundaries quantifies the disagreement in the predictive regions. A score determines which outcomes count as extreme. By choosing different scores, target distributions, and projection directions, CPR can probe different aspects of the model specification by examining several boundaries at once. We characterize the diagnostic in an idealized Gaussian model, extend it to collections of scores, and develop a projection-based implementation for high-dimensional observations. 
In the examples studied, CPR responded to prior–data conflict under a correctly specified likelihood, detected asymmetry with empirical power comparable to classical goodness-of-fit tests, and produced a graded response to anomaly detection.

\end{abstract}

\noindent\textbf{Keywords:} Conformal Prediction; Goodness of Fit; Predictive Model Checking; Bayesian Predictive Inference.

\section{Introduction}

Goodness-of-fit (GOF) analysis assesses whether the observed data are compatible with a proposed probability distribution. A central question is which discrepancies  between the data and the proposed distribution are informative for the GOF task. Pearson's chi-square test compares expected and observed counts in categories or bins \citep{pearson1900criterion, Rolke_2020}. Tests based on the empirical distribution function compare cumulative probabilities \citep{dagostino1986goodness}, while smooth tests examine departures along selected components \citep{rayner2011smooth}. Graphical checks such as a quantile-quantile plot display differences between sample and hypothesized quantiles \citep{wilk1968probability}. The specified alternative can inform the choice of discrepancy for optimizing statistical power, but in general setups where little is known about the form of misspecification, that choice is elusive. In such cases, the intended use of
the distribution can guide the choice of discrepancy.

For example, a practitioner may use the 95th percentile of the proposed distribution as an upper cutoff for future observations. Comparing that value with the sample’s 95th percentile shows how far apart the two cutoffs are and in which direction they differ. The same question arises for an
entire predictive region, although a probability level alone does not
determine which boundaries to compare. Even in one dimension, a central
90\% interval runs from the 5th to the 95th percentile, while another
90\% interval runs from the 9th to the 99th. A departure concentrated
in the upper tail may move the 99th percentile substantially while
leaving the endpoints of the central interval nearly unchanged.

One way to make the choice of region explicit is to assign each outcome \(y\) a fixed score \(s(y)\), with larger scores indicating more extreme outcomes. For example, \(s(y)=y\) treats large outcomes as extreme, while \(s(y)=|y-c|\) treats outcomes far from a specified center \(c\) as extreme in either direction. Let \(R\) be the hypothesized distribution and \(s_R\) be the score evaluated under \(R\). The target region at nominal coverage \(1-\alpha\) consists of the outcomes \(y\) for which \(\Pb_{Y\sim R}\{s_R(Y)\ge s_R(y)\}>\alpha\). The data provide an empirical counterpart to this region. Since the region is intended to cover a future observation, we rank the candidate’s score alongside the scores of the \(n\) observed outcomes to determine inclusion within the data-dependent region:

\begin{equation}
  p_s(y)=\frac{1+\sum_{i=1}^{n}\mathbf 1\{s(Y_i)\geq s(y)\}}{n+1},
\qquad
C_n^\alpha(s)=\{y:p_s(y)>\alpha\}  
\end{equation}

The score may itself depend on the observations. Suppose that we estimate the center \(c\) from the observed sample. Each
observation has then contributed to the center from which its distance
is measured. We can give a candidate \(y\) the same role by including
it in the fit. Let \(s_y(t)\) denote the score assigned to \(t\) by a
model fitted symmetrically to the augmented sample
\((Y_1,\ldots,Y_n,y)\). Using this common fit, the rank becomes
\begin{equation}
\label{eq: gof-cp}
p_{s_y}(y)=\frac{1+\sum_{i=1}^{n}\mathbf{1}\{s_y(Y_i)\geq s_y(y)\}}{n+1},
\qquad
C_n^\alpha=\{y:p_{s_y}(y)>\alpha\}.
\end{equation}
Extending the rank comparison to a score fitted on the augmented
sample gives full conformal prediction
\citep{angelopoulos2026theoreticalfoundationsconformalprediction}. Note that this conformal construction is different from an ordinary model-based predictive region as the candidate's ranked score determines whether it enters the reference set. 
Moreover, the resulting set has finite-sample marginal coverage of at least \(1-\alpha\) under exchangeability, including when the working model is
misspecified \citep{fong2021}.

Conformal predictive recognition (CPR) compares the boundary of the set in Equation~\ref{eq: gof-cp} with the boundary implied by the target distribution at the same nominal predictive level. We measure their Hausdorff distance and assess how unusual the observed distance is by repeating the construction on samples drawn from the target. Large CPR values indicate aspects of the predictive geometry that are not supported by the observed data. Whether a candidate enters the reference set depends on how many observations the score ranks as at least as extreme. This gives CPR a way to probe departures along a model-informed ordering while allowing the data to move the reference boundary in ways the working model’s own predictive region may be unable to express.

Several prior works have examined the relationship between conformal sets and model-based predictive regions. 
 Fong and Holmes \citep{fong2021} develop scalable methods for producing conformal Bayesian predictive intervals and mention that comparing a
Bayesian posterior predictive interval with a conformal interval
constructed from the same working model is an informal check of fit. In contrast, for the CPR implementation, the target distribution can be specified separately from the
working model used for scoring. 
Under suitable
conditions, a conformal set based on leave-one-out predictive density
scores converges in Hausdorff distance to a posterior predictive
density region
\citep[Theorem~11]{caprio2026categorytheoreticanalysisconformalprediction}.
Other work studies how closely a conformal region constructed by
ranking kernel density estimates approximates a population
minimum-volume region \citep{lei2013distribution}, or uses bootstrap
Hausdorff distances to quantify uncertainty in an estimated density
contour \citep{chen2017density}. In these last two settings, the
population region is the focus of the estimation.

Within the goodness-of-fit literature, CPR is related to
quantile-based tests. A test constructed from selected sample
quantiles is asymptotically equivalent, under local alternatives,
to a corresponding test based on grouped counts
\citep{bofinger1973goodness}. Another approach fits location and
scale by quantile least squares and assesses fit using the residual
differences between sample and fitted quantiles
\citep{adjieteh2025quantile}. The simplest connection to CPR arises
with the one-sided score \(s(y)=y\). For a continuous target on the
real line and a finite conformal cutoff, the CPR statistic is the
absolute difference between the target \((1-\alpha)\)-quantile and
the sample order statistic selected for predictive coverage.
Appendix~\ref{app:rank-reductions} identifies fitted scores for
which the conformal cutoff also reduces to an order statistic.

In several dimensions, quantile-based methods differ in the
geometric features they compare. One test of multivariate normality
uses the minimum-volume ellipsoids that contain specified
fractions of the sample \citep{beirlant1999generalized}. A 
spatial quantile-based test retains location information by integrating
squared distances between sample and target quantiles at matching
indices \citep{dhar2014comparison}. A graphical approach overlays
smoothed empirical quantile contours on their theoretical
counterparts, as illustrated for a bivariate Gaussian distribution in
\cite[Fig.~6]{faugeras2021functional}. CPR uses a score to specify
which predictive boundary to examine and conformal ranks to construct
its counterpart from the data.

The paper is organized as follows. Section~\ref{sec:bckrnd} reviews conformal prediction. Section~\ref{sec:conformal-predictive-repair} defines CPR, and Section~\ref{sec:normal-normal} studies its behavior in a normal--normal model. Section~\ref{sec:extend} develops targets and score collections that probe different model components. Section~\ref{sec:multivariate-observations} introduces projection-based CPR for multivariate observations and applies it to image features from the MVTec Cable dataset. Section~\ref{sec:disc} concludes with limitations and directions for future work.

\section{Conformal Prediction}
\label{sec:bckrnd}
\label{subsec:full-conformal-background}

Given observations \(Y_1,\ldots,Y_n\), conformal prediction
constructs a set of plausible values for a future observation \(Y_{n+1}\),
at a prescribed marginal miscoverage level \(\alpha\). For a practical introduction to conformal prediction, see
\citep{angelopoulos2023gentle}. A broader treatment of its theoretical
foundations and extensions is given in
\citep{angelopoulos2026theoreticalfoundationsconformalprediction}.

More precisely, let \(Y_1,\ldots,Y_{n+1}\) be exchangeable. For a candidate \(y \in \Ys\), write \(Z^{(y)}=(Y_1,\ldots,Y_n,y)\).
The nonconformity score \(S(Y_i;Z^{(y)})\) scores the observation \(Y_i\)
using the augmented sample \(Z^{(y)}\). The rule must be invariant to
permutations of its second argument, and higher scores indicate more
atypical observations. A simple example is the absolute residual
\[
    S(Z_i^{(y)};Z^{(y)})=|Z_{i}^{(y)}-\widehat\mu^{(y)}|,
\]
where \(\widehat\mu^{(y)}\) is a point prediction fitted using \(Z^{(y)}\).
This procedure is known as full conformal prediction and is summarized
in Algorithm~\ref{alg:full-conformal}.

\begin{algorithm}[H]
\caption{Full conformal prediction}
\label{alg:full-conformal}
\begin{algorithmic}[1]
\Require \(\alpha\), data \(Y_{1:n}\), and symmetric rule \({S}\)
\For{each candidate \(y\in\mathcal Y\)}
\State Set \(Z^{(y)}=(Y_1,\ldots,Y_n,y)\)
\State Compute \(S_i(y)=S(Y_i;Z^{(y)})\), \(i=1,\ldots,n\)
\State Compute \(S_{n+1}(y)=S(y;Z^{(y)})\)
\State Set \(p_{S}(y)=\frac1{n+1}\sum_{i=1}^{n+1}
\mathbf 1\{{S_i(y)}\ge{S_{n+1}(y)}\}\)
\EndFor
\State \Return \(C_n^\alpha=\{y\in\mathcal Y:p_{\mathrm{S}}(y)>\alpha\}\)
\end{algorithmic}
\end{algorithm}
When the candidate is the future observation \(Y_{n+1}\), symmetry
of the scoring rule makes the \(n+1\) scores exchangeable, which
gives the following coverage guarantee.
\begin{cpguarantee}[Full conformal coverage  \citep{angelopoulos2026theoreticalfoundationsconformalprediction}]
Let \(Y_1,\ldots,Y_{n+1}\) be exchangeable. For every \(\alpha\in(0,1)\), the prediction set in
Algorithm~\ref{alg:full-conformal} satisfies the marginal coverage guarantee\footnote{Exact marginal
coverage \(1-\alpha\) can be achieved with appropriate smoothing.}
\[
    \Pb\!\left\{
         Y_{n+1}\in C_n^\alpha
    \right\}
    \ge 1-\alpha
\]
\end{cpguarantee}

Research on conformal prediction has developed in several directions.
One concerns the cost of fitting a model for each candidate response.
Split conformal prediction fits the model once and calibrates the score
cutoff on held-out observations, while
Jackknife+ constructs prediction intervals by reusing leave-one-out
fits across candidate responses \citep{barber2021jackknifeplus}.
A second direction relaxes exchangeability. Weighted conformal methods
address covariate shift between training and test populations
\citep{tibshirani2019covariate} and feedback covariate shift, where the
test covariate distribution depends on the training data
\citep{fannjiang2022pnas}. Related work bounds the loss of coverage
under more general departures from exchangeability
\citep{barber2023conformal}. A third direction broadens the guarantee
itself, for example by extending the marginal coverage guarantee to conditional coverage, \citep{gibbs_conformal_2025} or by controlling
the expected value of a bounded loss that decreases as the prediction
set grows \citep{angelopoulos2024conformal}.

In this paper, we use full conformal prediction under exchangeability. The score
specifies what counts as extreme, and the candidate's rank among the
augmented scores determines whether it enters the reference set.
For goodness of fit, we ask whether the target places its boundary
unusually far from this data-informed boundary at the same nominal
coverage.

\section{Conformal Predictive Recognition}
\label{sec:conformal-predictive-repair}

We refer to the hypothesized predictive distribution and its associated score boundary as the \emph{target} and \emph{target boundary}.

Let \(Y_1,\ldots,Y_n\in\mathcal Y\subseteq\mathbb R^d\) denote the
assessment data. Fix a predictive miscoverage level \(\alpha\in(0,1)\)
and a symmetric nonconformity rule \(S\), with larger scores indicating
greater atypicality. In this paper, we consider both Bayesian and frequentist scores in the examples. Applying Algorithm~\ref{alg:full-conformal} with
\(S\) gives the conformal \(p\)-value \(p_S(y)\) and the corresponding conformal prediction set
\begin{equation}
 C_n^\alpha(S):=\{y:p_S(y)>\alpha\}.
\end{equation}

The target distribution \(R\) is specified before inspecting the
assessment data. It may be data-free, as with a prior predictive
distribution, or estimated from a separate dataset.

For the distribution-based scores considered here, let \(\mathcal Q\) be a
class of probability distributions containing the target \(R\) and the fitted
predictive distributions. Specify a distribution-dependent score function
\(\psi(t;Q)\), measurable in \(t\) for each \(Q\in\mathcal Q\), with larger
values indicating greater atypicality. Let \(\widehat Q_{Z^{(y)}}\) be a
predictive distribution fitted to the augmented sample by a
permutation-invariant procedure. The conformal score and its target
counterpart are
\[
 S(t;Z^{(y)})=\psi\!\left(t;\widehat Q_{Z^{(y)}}\right),
 \qquad
 S_R(t):=\psi(t;R).
\]
Thus, the target score evaluates the same score function in the target
distribution. Fixed predictive scores are included by taking
the constant \(\widehat Q_{Z^{(y)}}\) in the augmented sample.
In the boundary and discrepancy notation below, dependence on the specified
score function \(\psi\) is implicit. 

Define the target boundary by
\begin{equation}
\label{eq:extended-reference-population-set}
 B_R^\alpha(S)
 :=\partial\left\{y:
 \mathbb P_{Y\sim R}\{S_R(Y)\ge S_R(y)\}>\alpha
   \right\}.
\end{equation}
This is the boundary of the score-induced target region under \(R\).\footnote{With score ties, the convention still uniquely defines \(B_R^\alpha(S)\), although the target region can have probability greater than \(1-\alpha\).}
Conformal predictive recognition compares this target boundary, which is fixed
conditional on any separate training data, with the conformal boundary
obtained from the assessment data. The single-score diagnostic is
\begin{equation}
\label{eq:extended-component-discrepancy}
 D_n(R;S,\alpha)
 :=d_H\!\left(\partial C_n^\alpha(S),B_R^\alpha(S)\right),
\end{equation}
where
\[
d_H(A,B):=
\max\left\{
  \sup_{a\in A}\inf_{b\in B}\|a-b\|_2,\;
  \sup_{b\in B}\inf_{a\in A}\|a-b\|_2
\right\}.
\]

Sections~\ref{subsec:multiple-scores} and~\ref{sec:multivariate-observations} extend this formulation to collections of scores and projection directions, allowing the diagnostic to examine different features of the distribution. The score, predictive level, and projection directions can be tailored to scientifically relevant departures, as in Section~\ref{subsec:gp-lengthscale-optimal-projections}. When \(R\) can be simulated, independent reference datasets provide a calibrated scale on which to interpret the observed discrepancy.

\section{Normal-Normal Illustrative Example}
\label{sec:normal-normal}

To provide intuition for conformal predictive recognition, we illustrate the density-score diagnostic in a Gaussian location model with
known unit variance and a prior fixed before observing the assessment data:
\begin{equation}
\label{eq: NN-setup}
\begin{aligned}
    \text{DGP:}\quad
    & Y_1,\dots,Y_n \overset{\mathrm{iid}}{\sim} \Ns(\theta,1), \\
    \text{Model:}\quad
    & Y \mid \vartheta \sim \Ns(\vartheta,1),
      \qquad \vartheta \sim \Ns(\mu_0,\tau_0^2).
\end{aligned}
\end{equation}

For this example, \(S\) is the negative log posterior predictive density fitted to the augmented sample. Under the conditions stated by Hoff \citep[Section~4.1]{Hoff2023}, a related posterior-predictive score minimizes Bayes risk under prediction-set volume loss among procedures with the same frequentist coverage.\footnote{Theorem~11 of Caprio \citep{caprio2026categorytheoreticanalysisconformalprediction} and the results of Hoff \citep{Hoff2023} use leave-one-out posterior-predictive scores, whereas our Bayesian examples use candidate-refitted add-one-in scores. Appendix~\ref{app:extended-normal-full-conformal-equivalence} gives conditions under which the resulting conformal rankings and prediction sets coincide; those conditions hold in this example.} This decision-theoretic connection motivates the score, although the formulation below uses the candidate-refitted version explicitly.

For each
candidate \(y\), form the augmented sample
\(Z^{(y)}=(Y_1,\ldots,Y_n,y)\) and define
\[
 \begin{aligned}
 \widehat f_y(t)
 &:=\int_\Theta p(t\mid\vartheta)
 \pi(\vartheta\mid Z^{(y)})\,d\vartheta,\\
 S_i(y)&:=-\log\widehat f_y(Y_i),
 \quad i=1,\ldots,n,\\
 S_{n+1}(y)&:=-\log\widehat f_y(y).
 \end{aligned}
\]
The normal prior is conjugate to the normal likelihood, so
\(\widehat f_y\) is the density of the Gaussian convolution of this posterior with the
likelihood and is also normal.
Its mean and variance are, respectively,
\[
\frac{\tau_0^{-2}\mu_0+\sum_{i=1}^nY_i+y}
     {\tau_0^{-2}+n+1}
\qquad\text{and}\qquad
1+\frac{1}{\tau_0^{-2}+n+1}.
\]

All \(n+1\) augmented observations are scored using the same
candidate-refitted posterior predictive distribution. Algorithm~\ref{alg:full-conformal}
uses these scores to construct \(C_n^\alpha\). Here
\(\psi(t;Q)=-\log q(t)\), where \(q\) is the density of \(Q\) with respect
to Lebesgue measure. For a target \(R\) with density \(r\), evaluating the
same score function at \(R\) gives \(S_R(t)=-\log r(t)\), which
implies that \(B_R^\alpha(S)\) is the boundary
of the \(1-\alpha\) highest-density predictive region. Throughout this
example, we suppress the fixed score and the level notation and write
\(C_n^\alpha\), \(B_R\), and \(D_n(R)\).
\subsection{Prior-Based Target Distribution}
\label{subsec:fixed-reference}

A simple data-free target is the unit-variance Gaussian distribution centered at the prior mean:\footnote{We set the target variance to one for ease of analysis. The next subsection allows a different target variance.}
\[
    R_c:=\Ns(\mu_0,1).
\]
Comparing its boundary with the conformal boundary diagnoses disagreement between the prior center \(\mu_0\) and the sampling-law center \(\theta\). The magnitude of that disagreement is
\[
    \Delta:=|\mu_0-\theta|.
\]
Let \(\Phi\) and \(\phi\) denote standard-normal cdf and density, and
write \(z_p:=\Phi^{-1}(p)\). Put \(z_\alpha:=z_{1-\alpha/2}\) and define
\[
\begin{aligned}
    B_{R_c}&:=\{\mu_0-z_\alpha,\mu_0+z_\alpha\}.
\end{aligned}
\]
Appendix~\ref{app:extended-normal-full-conformal-equivalence} derives an equivalent deleted-sample rank representation for the known-unit-variance model, yielding a more efficient implementation.\footnote{Sorting the interval endpoints and performing an \(O(n)\) scan yields the complete prediction set in \(O(n\log n)\) total time, compared with \(O(mn)\) operations for rank evaluation on a grid of \(m\) candidates.} The resulting interval endpoints have the same algebraic form as those in the normal-model construction of Bersson and Hoff \citep{BerssonHoff2024}, whose working model integrates over an unknown sampling variance. Because the centers of the comparison intervals do not depend on the candidate, each rank comparison reduces to checking membership in a fixed interval; the construction nevertheless remains fully conformal.

\begin{thm}[Disagreement under prior-center mismatch]
\label{thm:normal-normal-misspecified}
\begingroup
Fix \(\alpha\in(0,1)\), \(\theta,\mu_0\in\mathbb R\), and
\(0<\tau_0^2<\infty\), and suppose \({\Delta}>0\). There are finite
constants \(C_{\mathrm{pop}}=C_{\mathrm{pop}}(\alpha,\tau_0^2)>0\) and
\(C_{\mathrm{emp}}=C_{\mathrm{emp}}(\alpha)>0\), and a finite constant
\(C_0=C_0(\alpha)>0\), such that, for every \(\beta\in(0,1)\) and every
\[
 n\ge C_0\left\{1+\tau_0^{-2}\Delta+\log(4/\beta)\right\},
\]
with probability at least \(1-\beta\),
\begin{equation}
\label{eq:misspecified-separation-rate}
\begin{aligned}
    {D_n(R_c)}
    \ge{}&{\Delta}
    -C_{\mathrm{pop}}
        \left(\frac{{\Delta}}{n}+\frac1n\right)\\
    &-C_{\mathrm{emp}}
        \left\{
        \sqrt{\frac{\log(4/\beta)}{n}}+\frac1n
        \right\}.
\end{aligned}
\end{equation}

Thus, the conformal and target boundaries remain separated by the nonvanishing discrepancy \(\Delta\), up to approximation terms that vanish at stochastic rate \(n^{-1/2}\).

\endgroup
\end{thm}

\noindent\textit{Proof idea.}
The oracle boundary \(B^*_\theta=\{\theta-z_\alpha,\theta+z_\alpha\}\)
has Hausdorff distance \(\Delta\) from \(B_{R_c}\). The reverse triangle
inequality therefore gives
\[
 D_n(R_c)\ge\Delta
 -d_H(\partial C_n^\alpha,B^*_\theta).
\]
\begingroup
The boundary error on the right splits into a deterministic
population approximation and an empirical fluctuation. Smoothness of the
population score and regular level crossings control the former at order
\((1+\Delta)/n\). DKW control of the empirical CDF and concentration of the
sample mean control the empirical fluctuation by a term proportional to \(\sqrt{\frac{\log(4/\beta)}{n}}\). Bounding the subtracted error by the
sum of these two terms proves the claim. The proof also tracks the constants
and verifies that the displayed lower bound on \(n\) is sufficient for the
population geometry and empirical smallness conditions. The detailed
definitions, propositions, and full proof are in
Appendix~\ref{app:normal-normal-proofs}.
\endgroup

Conversely, when the sampling law agrees with \(R_c\), the conformal boundary converges to the target boundary at rate \(O_{\mathbb P}(n^{-1/2})\).

\begin{samepage}
\begin{cor}[Agreement under an aligned prior center]
\label{cor:normal-normal-well-specified}
\begingroup
Fix \(\alpha\in(0,1)\) and \(0<\tau_0^2<\infty\).
Suppose \(\mu_0=\theta\), so that \({\Delta}=0\).
With the same constants \(C_{\mathrm{pop}},C_{\mathrm{emp}},C_0\) as in
Theorem~\ref{thm:normal-normal-misspecified}, for every \(\beta\in(0,1)\)
and every
\[
 n\ge C_0\{1+\log(4/\beta)\},
\]
with probability at least \(1-\beta\),
\[
    {D_n(R_c)}
    \le
    \frac{C_{\mathrm{pop}}}{n}
    +C_{\mathrm{emp}}
    \left\{
        \sqrt{\frac{\log(4/\beta)}{n}}+\frac1n
    \right\}.
\]
{Consequently, \(D_n(R_c)=O_{\mathbb P}(n^{-1/2})\) and
\(D_n(R_c)\to0\) in probability.}
\endgroup
\end{cor}
\end{samepage}

\noindent\textit{Proof idea.}
\begingroup
Here the oracle and target boundaries coincide:
\(B^*_\theta=B_{R_c}\). The ordinary triangle inequality through the
population boundary bounds \(D_n(R_c)\) by the population approximation
error and the empirical fluctuation. Applying the same two approximation
propositions directly with \(\Delta=0\) yields orders \(n^{-1}\) and
\(n^{-1/2}\), respectively, and hence the bound displayed. The full proof
is in Appendix~\ref{app:normal-normal-diagnostic-proofs}.
\endgroup

Together, Theorem~\ref{thm:normal-normal-misspecified} and Corollary~\ref{cor:normal-normal-well-specified} characterize the diagnostic signal. When the prior and sampling-law centers agree, \(D_n(R_c)\) converges to zero; for any fixed \(\Delta>0\), it remains bounded away from zero asymptotically. Independent datasets generated from \(R_c\) can then be used to calibrate the finite-sample magnitude of an observed discrepancy, as described in Section~\ref{subsec:experimental-calibration}.

\subsection{Prior Predictive Target Distribution}
\label{subsec:normal-normal-prior-predictive}

The target \(R_c\) is analytically convenient but does not equal the model's prior predictive distribution. We therefore consider the prior predictive distribution of a future observation \(\widetilde Y\) as a second, model-based target \citep{evans2006prior}. This choice changes the diagnostic question: it compares the data-adaptive conformal boundary with the uncertainty encoded by the prior predictive distribution, including both its center and spread. Its density is
\[
\begin{aligned}
r_{\mathrm{pp}}(y)
&:=\int_{\mathbb R}p(y\mid\vartheta)\pi(\vartheta)\,d\vartheta.
\end{aligned}
\]
Under the posited model, the prior predictive target is
\[
\begin{aligned}
R_{\mathrm{pp}}&:=\Ns(\mu_0,1+\tau_0^2).
\end{aligned}
\]
For this Gaussian distribution, the central \(1-\alpha\) predictive interval is also the \(1-\alpha\) highest-density region. Its boundary is
\[
\begin{aligned}
B_{R_{\mathrm{pp}}}
&:=\{\mu_0-z_\alpha\sqrt{1+\tau_0^2},
\mu_0+z_\alpha\sqrt{1+\tau_0^2}\}.
\end{aligned}
\]

As \(n\) increases, the conformal boundary approaches the sampling-law boundary \(\{\theta-z_\alpha,\theta+z_\alpha\}\). The Hausdorff distance between this limiting boundary and \(B_{R_{\mathrm{pp}}}\) is \(\Delta+b_\tau\), where \(\Delta\) is the center discrepancy and
\[
\begin{aligned}
b_\tau&:=z_\alpha\{\sqrt{1+\tau_0^2}-1\}
\end{aligned}
\]
is the difference in half-widths. The boundary approximation underlying the following corollaries yields, for fixed \(\alpha,\theta,\mu_0\), and \(\tau_0^2\),
\[
D_n(R_{\mathrm{pp}})-(\Delta+b_\tau)=O_{\mathbb P}(n^{-1/2}).
\]
Consequently, the diagnostic converges to \(\Delta+b_\tau\). In particular, when \(\theta=\mu_0\), it still converges to \(b_\tau>0\) because the prior-predictive target is more dispersed than the conditional sampling law.

\begin{cor}[Disagreement under a prior-predictive center mismatch]
\label{cor:normal-normal-prior-predictive}
\begingroup
Fix \(\alpha\in(0,1)\), \(\theta,\mu_0\in\mathbb R\), and
\(0<\tau_0^2<\infty\), and suppose \(\Delta>0\). With the constants
\(C_{\mathrm{pop}},C_{\mathrm{emp}},C_0\) of
Theorem~\ref{thm:normal-normal-misspecified}, for every
\(\beta\in(0,1)\) and every
\[
 n\ge C_0\left\{1+\tau_0^{-2}\Delta+\log(4/\beta)\right\},
\]
with probability at least \(1-\beta\),
\begin{equation}
\label{eq:normal-normal-prior-predictive-rate}
\begin{aligned}
 {D_n(R_{\mathrm{pp}})}
 {\ge{}}&{\Delta+b_\tau
 -C_{\mathrm{pop}}\left(\frac{\Delta}{n}+\frac1n\right)}\\
 &{-C_{\mathrm{emp}}\left\{
 \sqrt{\frac{\log(4/\beta)}{n}}+\frac1n\right\}.}
\end{aligned}
\end{equation}
\endgroup
\end{cor}

\noindent\textit{Proof idea.}
{Apply the reverse Hausdorff triangle inequality to the
oracle-boundary approximation in the proof of
Theorem~\ref{thm:normal-normal-misspecified}, using
\(d_H(B^*_\theta,B_{R_{\mathrm{pp}}})=\Delta+b_\tau\).}

\begin{cor}[Prior-predictive discrepancy under aligned centers]

\label{cor:normal-normal-prior-predictive-centered}
\begingroup
Fix \(\alpha\in(0,1)\) and \(0<\tau_0^2<\infty\), and
suppose \(\theta=\mu_0\), so that \(\Delta=0\). With the constants
\(C_{\mathrm{pop}},C_{\mathrm{emp}},C_0\) of
Theorem~\ref{thm:normal-normal-misspecified}, for every
\(\beta\in(0,1)\) and every
\[
 n\ge C_0\{1+\log(4/\beta)\},
\]
with probability at least \(1-\beta\),
\[
{
 D_n(R_{\mathrm{pp}})\le b_\tau+
 \frac{C_{\mathrm{pop}}}{n}
 +C_{\mathrm{emp}}\left\{
 \sqrt{\frac{\log(4/\beta)}{n}}+\frac1n\right\}.
}
\]
{This bound and the bound in
Corollary~\ref{cor:normal-normal-well-specified} hold on the same
approximation event. The underlying boundary approximation also gives
\(D_n(R_{\mathrm{pp}})=b_\tau+O_{\mathbb P}(n^{-1/2})\), so
\(D_n(R_{\mathrm{pp}})\to b_\tau>0\) in probability.}
\endgroup
\end{cor}

\noindent\textit{Proof idea.}
{Apply the Hausdorff triangle inequalities to the
oracle-boundary approximation in the proof of
Corollary~\ref{cor:normal-normal-well-specified}, using
\(d_H(B^*_\theta,B_{R_{\mathrm{pp}}})=b_\tau\) when \(\Delta=0\).}

\section{Extending the Framework}
\label{sec:extend}

The preceding example used a single score to diagnose disagreement associated with the prior. Misspecification can also arise from the likelihood or from other model components. Section~\ref{subsec:normal-normal-validation} illustrates how the choice of target changes the aspect of the model being assessed, and Section~\ref{subsec:multiple-scores} combines several scores to probe complementary distributional features.

\subsection{Numerical Illustration: Multiple Model Components}
\label{subsec:normal-normal-validation}

In the normal--normal setup of Section~\ref{sec:normal-normal}, we compare a data-free target with a target fitted to the assessment data. We retain the prior predictive target \(R_{\mathrm{pp}}\) and also consider the posterior predictive distribution \(R_n\), fitted once to \(Y_{1:n}\) without the candidate \(y\):
\[
\begin{aligned}
 \Ybar_n&:=\frac1n\sum_{i=1}^nY_i,
 \qquad v_n=(n+\tau_0^{-2})^{-1},\\
 m_n&=v_n(n\Ybar_n+\tau_0^{-2}\mu_0),
 \qquad R_n=\Ns(m_n,1+v_n).
\end{aligned}
\]

\begin{figure}[H]
\centering
\includegraphics[width=0.96\textwidth]{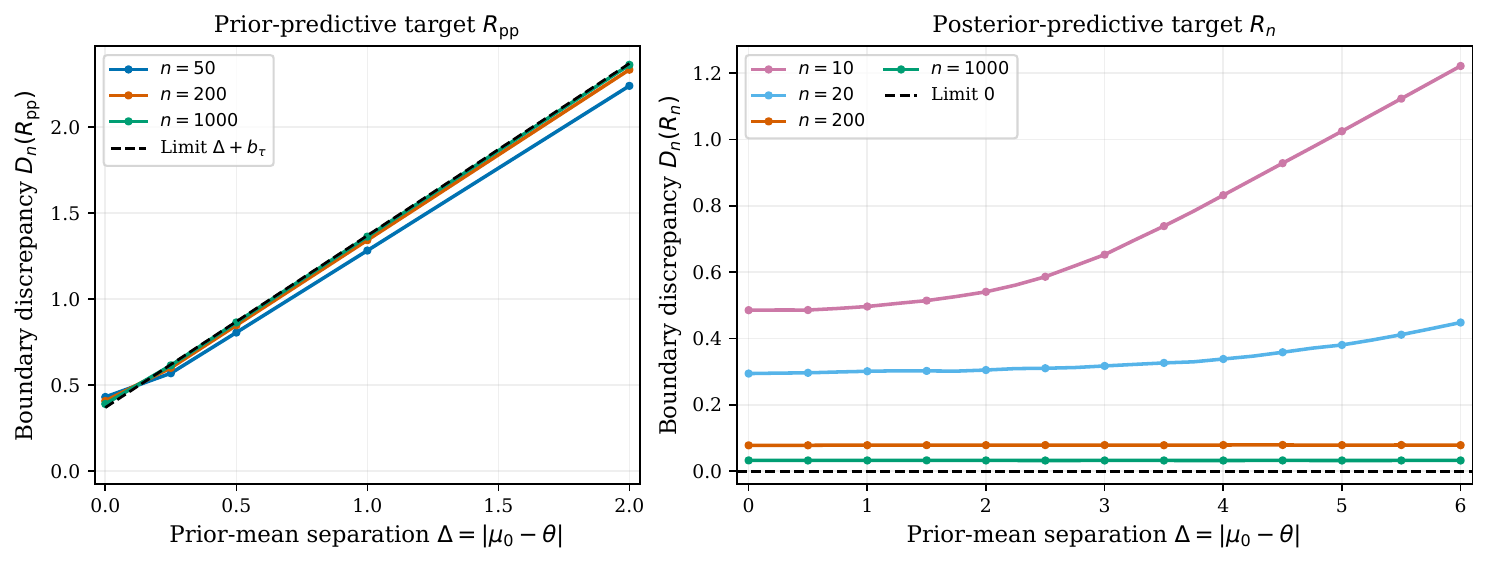}
\caption{Normal--normal boundary diagnostics against the fixed prior
predictive law \(R_{\mathrm{pp}}=\Ns(\mu_0,1.5)\) (left) and the posterior
predictive law \(R_n=\Ns(m_n,1+v_n)\) fitted to the same \(n\) observations
(right). The panels use separate horizontal and vertical scales. The DGP is
\(\Ns(0,1)\), the working prior is \(\Ns(\mu_0,0.5)\), and the predictive
miscoverage level is \(\alpha=0.10\). The prior-predictive panel retains
\(\Delta\in\{0,0.25,0.5,1,2\}\) and \(n=50,200,1000\). The extended
posterior-predictive panel uses \(\Delta=0,0.25,\ldots,6\) and
\(n=10,20,200,1000\). Each curve demonstrates the median across the same 4,000 saved datasets
per sample size; extending the prior-mean grid generated no new Monte Carlo
datasets. We reiterate the posterior {target} excludes candidate \(y\), while
conformal scoring retains candidate refitting. Dashed lines show the limiting
targets \(\Delta+b_\tau\) (left) and \(0\) (right), with
\(b_\tau\approx0.370\).}
\label{fig:normal-normal-boundary-signal}
\end{figure}

Both comparisons use the same full-conformal boundary and retain the candidate-refitted score construction; only the target boundary changes. Figure~\ref{fig:normal-normal-boundary-signal} contrasts \(D_n(R_n)\to0\) with \(D_n(R_{\mathrm{pp}})\to\Delta+b_\tau\). In this example the likelihood is correctly specified, and, for fixed \(\mu_0\) and \(0<\tau_0^2<\infty\), the posterior predictive distribution approaches the sampling law even when the prior center differs from \(\theta\). Consequently, the posterior-predictive target absorbs the prior discrepancy asymptotically, whereas the data-free prior-predictive target retains it. This contrast shows that CPR diagnoses disagreement relative to the chosen target; it does not by itself uniquely identify the source of misspecification. Appendix~\ref{app:normal-normal-validation} gives the simulation details and establishes the \(O_{\mathbb P}(n^{-1/2})\) rate for the posterior-target discrepancy.

\subsection{Multiple Scores}
\label{subsec:multiple-scores}

A single score probes only the distributional features encoded by its level sets.
To examine complementary features, let \(\mathcal S\) be a finite collection of score rules, with a prespecified level \(\alpha_s\) for each \(s\in\mathcal S\). Apply the single-score construction in Section~\ref{sec:conformal-predictive-repair} using the corresponding target score \(S_{R,s}\), and write \(C_n(s):=C_n^{\alpha_s}(s)\) and \(B_R(s):=B_R^{\alpha_s}(s)\).

The scalar basket is indexed by \(\mathcal J=\mathcal J_{\mathcal S}=\{(s,\alpha_s):s\in\mathcal S\}\). For a component \(j=(s,\alpha_s)\), write \(C_n(j)=C_n(s)\) for the conformal region and \(B_R(j)=B_R(s)\) for the target boundary. Set
\[
\begin{aligned}
\Delta_n(j;R)&=d_H\!\left(\partial C_n(j),B_R(j)\right),\\
\widehat D_{n,\mathcal J}(R)&=\max_{j\in\mathcal J}\Delta_n(j;R).
\end{aligned}
\]
The component discrepancies show which prespecified score--level pairs produce the largest boundary disagreements with the target, while their maximum summarizes the basket. This localization is relative to the chosen basket and does not by itself identify the source of model misspecification.

Algorithm~\ref{alg:Basket-Statistic} gives the generic construction. Its raw maximum summarizes the largest geometric disagreement in the basket. Section~\ref{subsec:component-standardization} places component discrepancies on comparable reference scales, and Section~\ref{subsec:experimental-calibration} calibrates their maximum against datasets generated from the target.

\begin{algorithm}[H]

\caption{Boundary basket statistic}
\label{alg:Basket-Statistic}
\begin{algorithmic}[1]
\Require data \(Y_{1:n}\), prescribed target \(R\), a finite basket
\(\mathcal J\), component score rules and levels \(\alpha_s\), and target
boundaries \(\{B_R(j):j\in\mathcal J\}\)
\For{each component \(j\in\mathcal J\)}
\State Construct \(C_n(j)\) from the component observations using
Algorithm~\ref{alg:full-conformal} with score \(s\) and level \(\alpha_s\)
\State Extract the boundary \(\partial C_n(j)\)
\State Set \(\Delta_n(j;R)\gets d_H(\partial C_n(j),B_R(j))\)
\EndFor
\State Set \(\widehat D_{n,\mathcal J}(R)\gets\max_{j\in\mathcal J}\Delta_n(j;R)\)
\State \Return \(\bigl(\{\Delta_n(j;R)\}_{j\in\mathcal J},
\widehat D_{n,\mathcal J}(R)\bigr)\)
\end{algorithmic}
\end{algorithm}

\subsubsection{Density and tail scores}
\label{subsec:experimental-score-basket}

For the Bayesian scalar examples, let
\(\widehat q_y\) and \(\widehat F_y\) be the density and CDF of the same
candidate-refitted Bayesian posterior predictive distribution.
The Bayesian examples score all augmented observations under a common fit.
When the target \(R\) has density \(r\) and CDF \(F_R\), the following pairs
instantiate the construction in Section~\ref{sec:conformal-predictive-repair}
by evaluating the same score function at the fitted predictive distribution
and at \(R\).
\begin{center}
\small
\begin{tabular}{c l l}
\hline
Score & \shortstack[l]{Candidate-refitted\\full-conformal score} &
\shortstack[l]{Target score\\under \(R\)} \\
\hline
\(D\) & \(S_D(t;y)=-\log\widehat q_y(t)\) &
\(S_{R,D}(t)=-\log r(t)\) \\
\(L\) & \(S_L(t;y)=-\log\widehat F_y(t)\) &
\(S_{R,L}(t)=-\log F_R(t)\) \\
\(U\) & \(S_U(t;y)=-\log\{1-\widehat F_y(t)\}\) &
\(S_{R,U}(t)=-\log\{1-F_R(t)\}\) \\
\hline
\end{tabular}
\end{center}
The density score compares a density level-set boundary, while the two tail
scores compare lower and upper quantile boundaries.
Each score has an associated level \(\alpha_L, \alpha_D,\alpha_U\).
The scalar basket is
\(\mathcal J_{DLU}=\{(D,\alpha_D),(L,\alpha_L),(U,\alpha_U)\}\).

When all augmented observations are evaluated under the same strictly increasing predictive CDF, the lower- and upper-tail conformal boundaries reduce to empirical order statistics. The density boundary similarly reduces to an order statistic of absolute deviations when the predictive density decreases strictly with distance from a center that does not depend on the candidate. These reductions concern only the conformal boundary, and they do not replace the target boundary or the subsequent calibration. Appendix~\ref{app:rank-reductions} gives their exact scope.

The user-specified levels \(\alpha_s\) determine which target boundaries are examined and should be chosen before inspecting the assessment data. Their diagnostic relevance depends on the model and on the departures of scientific interest. In our Gaussian-target experiments, we use \(\alpha_D=0.10\) and \(\alpha_L=\alpha_U=0.05\). These choices align all three probes with the endpoints of a central 90\% Gaussian region: the density score assesses both endpoints jointly, while each tail score assesses one endpoint.

For a specified local departure, one can instead choose the level that maximizes asymptotic sensitivity at a fixed calibration threshold. Appendix~\ref{app:gp-optimal-quantile} derives such benchmarks for individual Gaussian scale-boundary diagnostics. Because these optima depend strongly on the model and departure, we use the aligned levels above as interpretable defaults. Alternative levels should be selected using scientific considerations or independent design data. If they are chosen adaptively from the assessment data, that selection must also be reproduced during reference calibration.

\subsubsection{Standardization of each score-specific discrepancy}
\label{subsec:component-standardization}
\label{sec:component-standardization}

To place component discrepancies on a common reference scale, simulate a pilot bank \({\mathcal D_{\mathrm{pil}}}\) from the prescribed target distribution \(R\), independently of the assessment data and with the same sample size. Estimate the reference mean \(\widehat m_{0j}\) and standard deviation \(\widehat\sigma_{0j}\) of each component discrepancy, and hold these estimates fixed for both assessment and calibration of the maximum. Define
\begin{equation}
\label{eq:component-standardization}
Z_j=\frac{\Delta_n(j;R)-\widehat m_{0j}}{\widehat\sigma_{0j}},
\qquad
T=\max_{j\in\mathcal J}Z_j.
\end{equation}
For scalar components \(j=(s,\alpha_s)\), we abbreviate
\(Z_{(s,\alpha_s)}\) as \(Z_s\), giving the notation
\(T=\max_s Z_s\) used in Section~\ref{subsec:skew-normal-localization}.
Appendix~\ref{app:shared-scalar-protocol} gives the pilot estimator formulas.

\subsubsection{Calibration of the maximum}
\label{subsec:experimental-calibration}

We calibrate \(T\) using \(B_{\mathrm{cal}}\) datasets of the assessment sample size drawn independently from \(R\) and independently of both the assessment and pilot data. For each reference dataset, compute \(T_b^{\mathrm{cal}}\) using exactly the same construction and the same fixed component standardization used for the observed value \(T_0\). The resulting upper-rank diagnostic is
\begin{equation}
\label{eq:maximum-monte-carlo-pvalue}
p_{\mathrm{MC}}
=\frac{1+\sum_{b=1}^{B_{\mathrm{cal}}}
\mathbf1\{T_b^{\mathrm{cal}}\ge T_0\}}{B_{\mathrm{cal}}+1}.
\end{equation}

Small values of \(p_{\mathrm{MC}}\) indicate that the observed maximum is unusually large relative to datasets generated from \(R\). We flag values with \(p_{\mathrm{MC}}\le\delta\), where the outer calibration threshold \(\delta\) is distinct from the component miscoverage levels \(\alpha_s\). Conditional on the independent pilot bank, the assessment statistic and the \(B_{\mathrm{cal}}\) calibration statistics are exchangeable when the assessment data are generated from \(R\). The plus-one rank construction therefore bounds the probability of a flag by \(\delta\), up to the discreteness of the attainable rank threshold.

\subsection{Numerical Illustration: Normal-SN}
\label{subsec:skew-normal-localization}

We illustrate the diagnostic value of multiple scores using a Gaussian working model and a standardized skew-normal (SN) data-generating distribution. Let
\[
 X_i\stackrel{\mathrm{iid}}{\sim}\mathrm{SN}(0,1,a),
 \qquad f_X(x)=2\phi(x)\Phi(ax),
\]
and define
\[
 \delta_a=\frac{a}{\sqrt{1+a^2}},\qquad
 m_a=\delta_a\sqrt{\frac2\pi},\qquad
 v_a=1-\frac{2\delta_a^2}{\pi}.
\]
We transform these variables to obtain the observations
\begin{equation}
 \label{eq:skew-standardized-dgp}
 Y_i=\mu_0+s_0\frac{X_i-m_a}{\sqrt{v_a}},
 \qquad s_0=\sqrt{1+\tau_0^2},
\end{equation}
and assess the following working Bayesian model:
\begin{equation}
 \label{eq:skew-working-model}
 Y_i\mid\mu\stackrel{\mathrm{iid}}{\sim}\Ns(\mu,1),
 \qquad \mu\sim \Ns(\mu_0,\tau_0^2),
\end{equation}
which implies the prior-predictive target \(R=\Ns(\mu_0,1+\tau_0^2)\).
Here, the tail boundaries are empirical order statistics,
whereas the density boundary retains dependence on the Bayesian model through the fitted center
(Appendix~\ref{app:rank-reduction-scope}).

For every \(a\), this transformation matches the first two moments of the prior-predictive target: \(E(Y_i)=\mu_0\) and \(\operatorname{Var}(Y_i)=1+\tau_0^2\). Thus, changes with \(a\) isolate sensitivity to non-Gaussian shape, including skewness and tail asymmetry, rather than to mean or variance. When \(a=0\), the marginal law of \(Y_i\) equals \(R\).

\begin{figure}[H]

\centering
\includegraphics[width=\textwidth]{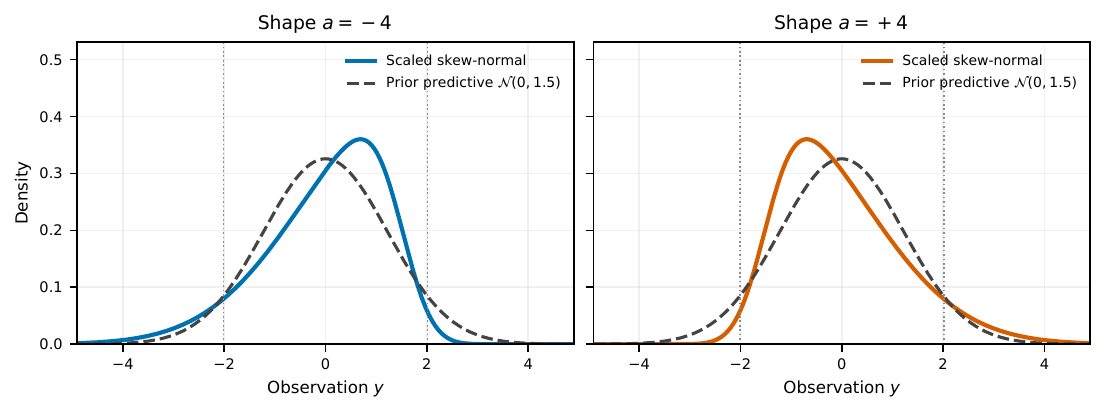}
\vspace{0.5em}
\includegraphics[width=\textwidth]{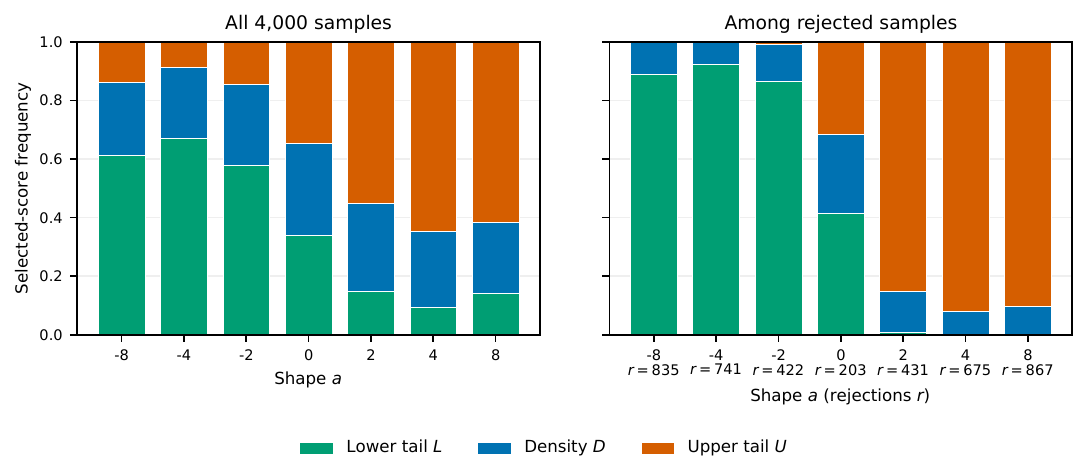}
\caption{{Normal--SN departure geometry and selected-score
behavior. Top: prior-predictive-matched skew-normal DGPs at \(a=-4\)
(left) and \(a=4\) (right), with the prescribed \(R=\Ns(0,1.5)\) target
under \(\mu_0=0\) and \(\tau_0^2=0.5\) dashed. Every density has mean
zero and variance \(1.5\). Bottom: selected-score frequencies at \(n=50\)
over \(a\in\{-8,-4,-2,0,2,4,8\}\). The left panel uses all 4,000
datasets at each shape as its denominator; the right panel conditions on
combined rejection at level \(0.05\), with \(r\) giving the number of
rejected datasets. The selected score maximizes \(Z_s\).}}
\label{fig:skew-normal-shape-and-selection}
\end{figure}

\begin{figure}[H]

\centering
\includegraphics[width=\textwidth]{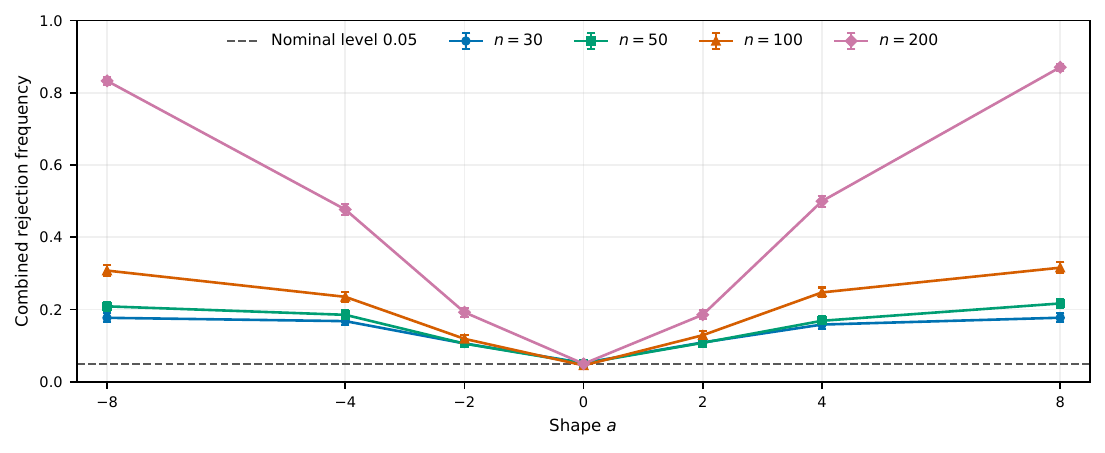}
\caption{Empirical CPR rejection probabilities as a function
of skew-normal shape \(a\), with \(\mu_0=0\), \(\tau_0^2=0.5\), and
prior-predictive target \(R=\Ns(0,1.5)\). The density, lower-tail, and
upper-tail scores use \((\alpha_D,\alpha_L,\alpha_U)=(0.10,0.05,0.05)\).
Curves correspond to \(n=30,50,100,200\). Each point is the fraction of
4,000 evaluation datasets rejected by the calibrated maximum
\(T=\max_s Z_s\) at outer level \(\delta=0.05\). Error bars are pointwise
95\% Wilson intervals conditional on the fixed pilot and calibration banks.
The horizontal line marks the nominal rejection level \(0.05\).
Appendix~\ref{app:skew-normal-specification} gives the full simulation
protocol, baseline comparisons, and localization results.}
\label{fig:skew-normal-diagnostic-values-by-shape}
\end{figure}

Across most configurations in this experiment, CPR flags shape discrepancies at least as frequently as the classical goodness-of-fit comparators. Figure~\ref{fig:skew-normal-shape-and-selection} links representative departure shapes to the CPR component with the largest standardized discrepancy: the top row displays the data-generating distributions at \(a=-4\) and \(a=4\), and the bottom row reports component-selection frequencies over the full shape grid at \(n=50\). Figure~\ref{fig:skew-normal-diagnostic-values-by-shape} reports the frequency with which the calibrated maximum \(T=\max_s Z_s\) falls beyond the \(\delta=0.05\) reference threshold. Pointwise 95\% Wilson intervals quantify Monte Carlo uncertainty from the 4,000 evaluation datasets conditional on the fixed pilot and calibration banks; they do not include variability from regenerating those banks. Appendix~\ref{app:pilot-rank-conventions} quantifies that additional variability when data are generated from the target. Appendix Figure~\ref{fig:skew-normal-rejection-by-shape} compares the corresponding flag frequencies with four baseline diagnostics.

{Appendix~\ref{app:skew-normal-specification} reports the
complete comparison, including the \(a=0\) null points and the
localization results.}

With multiple scores, the component attaining the largest standardized discrepancy indicates which boundary in the prespecified basket disagrees most strongly with \(R\). The bottom row of Figure~\ref{fig:skew-normal-shape-and-selection} reports these selection frequencies at \(n=50\). Conditional on datasets flagged by the combined maximum, the lower-tail component is selected for \(92.3\%\) of the 741 flagged datasets at \(a=-4\), and the upper-tail component is selected for \(92.0\%\) of the 675 flagged datasets at \(a=4\). Because this summary is selected after observing the same component discrepancies and is conditional on the combined flag, it is an informal localization diagnostic rather than component-wise inference; formal post-selection inference is left for future work.

\section{Multivariate Observations}
\label{sec:multivariate-observations}

In this section, we adapt CPR to multivariate data. Although Algorithm~\ref{alg:Basket-Statistic} applies in principle to vector-valued outcomes, constructing and comparing multivariate predictive boundaries can be computationally demanding in high dimensions. We therefore apply scalar CPR to one-dimensional projections, replacing one multivariate boundary comparison with a collection of scalar comparisons that are efficient in the examples considered here. The Cramér--Wold device \citep{CramerWold1936} motivates this reduction: two multivariate laws agree if and only if their distributions agree along every projection direction. A finite projection basket, however, examines only its chosen directions and can miss departures visible elsewhere.

Let $P$
denote the (true) law of $\bY$, and let $F$ be any candidate
distribution on $\R^q$ specified for $\bY$. For $\ba \in {\Ss^{q-1}}$, write
$F_{\ba}$ for the law induced by $F$ on the linear combination, that is,
the pushforward of $F$ under $\mathbf{x} \mapsto \ba^\top \mathbf{x}$,
and $P_{\ba}$ for the corresponding true law of $\ba^\top \bY$. We say
that $F$ is \emph{misspecified} for $\bY$ if $F \neq P$, and that the
induced law for $\ba^\top \bY$ is misspecified if
$F_{\ba} \neq P_{\ba}$.

\begin{prop}[Projection motivation (Cram\'er--Wold)]
\label{prop:misspec}
$F$ is misspecified for $\bY$ if and only if there exists
$\ba \in {\Ss^{q-1}}$ such that the induced law $F_{\ba}$ for $\ba^\top \bY$
is misspecified.
\end{prop}

\noindent\textit{Proof idea.}
If \(F=P\), every projected law agrees. Conversely, 
agreement for all unit directions implies agreement for every
linear projection, since any nonzero \(\mathbf t\in\mathbb R^q\)
is a scalar multiple of
\(\ba=\mathbf t/\|\mathbf t\|_2\in\Ss^{q-1}\).
The Cram\'er--Wold theorem then gives \(F=P\).
Taking the contrapositive gives the result.

In practice, we select a fixed finite set of projection directions
\(\mathcal V\subseteq\Ss^{q-1}\). Combining these directions with the score
family \(\mathcal S\) and the levels assigned
in Section~\ref{subsec:experimental-score-basket} gives the projected basket
\[
 \mathcal J_{\mathcal V}
   =\{(\ba,s,\alpha_s):\ba\in\mathcal V,\ s\in\mathcal S\}.
\]
For each component \(j=(\ba,s,\alpha_s)\), construct the scalar
conformal region \(C_n(j)\) from the projected observations
\(\ba^{\mathsf T}Y_i\). Compare its boundary with the corresponding score
boundary \(B_R(j)\) in the projected target distribution \(R_{\ba}\).

\paragraph*{Projected baskets and calibration}

The projected discrepancies are placed on a common reference scale by applying the component standardization in Section~\ref{subsec:component-standardization} and the calibrated maximum in Section~\ref{subsec:experimental-calibration} to \(\mathcal J_{\mathcal V}\). Each pilot or calibration dataset is generated jointly from the multivariate target and then projected along every direction. This preserves the dependence among projected components when calibrating their maximum.

\paragraph*{Projection designs.}
The choice of projection directions determines which departures the diagnostic can reveal. When no particular form of misspecification is anticipated, orthogonal directions provide a model-agnostic way to explore the unit sphere. For each of \(B\) blocks, we draw a \(q\times q\) matrix with independent standard normal entries and compute its QR factorization. We multiply column \(r\) of the orthogonal factor \(Q\) by \(\operatorname{sign}(U_{rr})\), where \(U_{rr}\) is the \(r\)th diagonal entry of the upper-triangular factor \(U\), and retain the resulting \(q\) orthonormal directions. The \(Bq\) directions are generated once and held fixed for pilot standardization, calibration, and assessment.

\paragraph*{Directions for local covariance departures.}

When departures are described by a differentiable covariance family,
a direction can instead target the largest local relative variance change. We state the following result
for a certain class of distributions, noting that this is a highly model-specific design problem.

\begin{lemma}[Direction of maximal local relative variance change]
\label{lem: optimal-projection}
Let \(\{P_\eta:\eta\in I\}\) be distributions on \(\mathbb R^q\)
with finite second moments and covariance \(C(\eta)\), where
\(I\subset\mathbb R\) is open and \(\eta_0\in I\). Assume \(C\)
{is differentiable at \(\eta_0\), and let
\(C_0:=C(\eta_0)\) be positive definite. Set
\(\dot C_0:=C'(\eta_0)\) and
\(H_0:=C_0^{-1/2}\dot C_0C_0^{-1/2}\).}
If \(u_*\) is a unit eigenvector of \(H_0\) with an eigenvalue of
the largest absolute magnitude, then \(a_*\propto C_0^{-1/2}u_*\)
maximizes, over nonzero \(a\), the absolute change in relative variance of
\[
 \left|\frac{a^{\mathsf T}\dot C_0a}{a^{\mathsf T}C_0a}\right|.
\]
\end{lemma}

\begin{proof}
For nonzero \(a\), the standardized projection
\(X(a)=a^{\mathsf T}Y/(a^{\mathsf T}C_0a)^{1/2}\) is well defined
since \(C_0\) is positive definite. Differentiability gives
\[
 \operatorname{Var}_{P_{\eta_0+h}}\{X(a)\}
 =1+h\frac{a^{\mathsf T}\dot C_0a}{a^{\mathsf T}C_0a}+o(|h|).
\]
Setting \(u=C_0^{1/2}a/(a^{\mathsf T}C_0a)^{1/2}\) gives
\(\|u\|_2=1\) and
\[
 \frac{a^{\mathsf T}\dot C_0a}{a^{\mathsf T}C_0a}
 =u^{\mathsf T}H_0u.
\]
The covariance matrices and their derivatives are real symmetric, so \(H_0\)
is real symmetric. Its absolute Rayleigh quotient is maximized by a unit
eigenvector \(u_*\) associated with an eigenvalue of the largest absolute
magnitude. The inverse transform  gives \(a_*\propto C_0^{-1/2}u_*\).
\end{proof}

Normalize \(a_*\) to unit length when indexing directions by \(\Ss^{q-1}\).
Here ``optimality'' refers specifically to the largest local relative variance change, which we use as a surrogate for first-order diagnostic sensitivity.

\subsection{Numerical Illustration: Multivariate Gaussian Process}
\label{subsec:GP-examples-new}

\subsubsection{Shared experimental setup}
Both GP experiments apply the projection methods in
Section~\ref{sec:multivariate-observations}, with the same three scores,
component standardization, and calibrated maximum. The covariance model,
candidate grid, and paired simulation design are specified below.
\subsubsection{Gaussian-process correlation-length departures}
\label{sec:gp-lengthscale-experiment}
To study dependence misspecification in curve-valued data, we consider
independent latent curves \(f_i\) drawn from a zero-mean Gaussian process
with a squared-exponential covariance kernel
\[
 k_\ell(x,x')=\exp\!\left\{-\frac{(x-x')^2}{2\ell^2}\right\}.
\]
The variance of the signal is fixed at one, and the correlation length \(\ell>0\)
controls the dependence between inputs. At common points on the grid \(x_1,\ldots,x_q\),
we observe
\[
 Y_i(x_j)=f_i(x_j)+\epsilon_{ij},\qquad
 \epsilon_{ij}\overset{\mathrm{iid}}{\sim}\Ns(0,\sigma_\epsilon^2),
\]
with observation noise independent of the latent curves and its variance
also held fixed. In our setup, an observation is the complete vector
\(Y_i=(Y_i(x_1),\ldots,Y_i(x_q))^{\mathsf T}\), whose induced law is
\[
 \begin{aligned}
 Y_i&\overset{\mathrm{iid}}{\sim}P_\ell=\Ns_q(0,C_\ell),\\
 [C_\ell]_{uv}&=k_\ell(x_u,x_v)+\sigma_\epsilon^2\mathbf1\{u=v\}.
 \end{aligned}
\]
Changing \(\ell\) changes the dependence within the curve while leaving the
 marginal distributions in the pointwise direction unchanged.

Both experiments fix the data-generating law at \(P^*=P_{\ell^*}\), with
\(\ell^*=0.2\), and vary the candidate target \(R_k=P_{\ell_k}\).
The Experiment~1 uses a wide projection basket. Experiment~2 uses the additional
assumption that departures occur only through \(\ell\) to construct a
targeted projection. Both use the three scores and the boundary levels
assigned in Section~\ref{subsec:experimental-score-basket}, with component
standardization from Section~\ref{subsec:component-standardization} and
maximum calibration from Section~\ref{subsec:experimental-calibration}.
The appendix Table~\ref{tab:gp-density-specification} records the observation
grid, sample sizes, candidate grid, and the full simulation
specification.

\subsubsection{Experiment 1: Diagnostics with Orthogonal Projections}
\label{subsec:gp-reference-grid-experiment}

For each candidate \(k\), we calibrate the diagnostic under the target distribution \(R_k\) and assess its disagreement with data generated from \(P^*\). We use \(Bq\) orthogonal directions from the construction above, with \(B=1\) and \(q=20\). The directions are drawn once and shared across all candidate targets.
For each candidate \(k\), we consider its corresponding target-normalized projection for each projection direction \(a_{br}\):
\[
 X_{i,k,br}
 =\frac{a_{br}^{\mathsf T}Y_i}
        {\{a_{br}^{\mathsf T}C_{\ell_k}a_{br}\}^{1/2}}.
\]
When \(P^*=R_k\), every \(X_{i,k,br}\) is marginally standard normal.

For each candidate projection, let \(\eta=\log\ell\) and
\(\eta_k=\log\ell_k\). We use the centered Gaussian scale-mixture
Bayesian model
\[
 \begin{gathered}
 X_{i,k,br}\mid\eta\overset{\mathrm{iid}}{\sim}
 \Ns\!\left(0,
   \frac{a_{br}^{\mathsf T}C_{e^\eta}a_{br}}
        {a_{br}^{\mathsf T}C_{\ell_k}a_{br}}\right),\\
 \eta\sim\Ns(\eta_k,0.75^2).
 \end{gathered}
\]
For a candidate value \(z\), let \(q_{k,br,z}\) and \(F_{k,br,z}\) be
the density and CDF of the posterior predictive obtained by augmenting
the projected sample with \(X_{n+1,k,br}=z\). We apply the three scores
from Section~\ref{subsec:experimental-score-basket} to every augmented
observation using this same fit.
{In both GP experiments, these boundaries reduce to order
statistics of projected observations and their absolute values, so
posterior evaluation is unnecessary for their computation
(Appendices~\ref{app:gp-projection-ecdf} and~\ref{app:rank-reductions}).}

For candidate \(k\), the projected basket from
Section~\ref{sec:multivariate-observations} is
\[
 \mathcal J_{k,s}=\{(b,r,s,\alpha_s):b=1,\ldots,B,\ r=1,\ldots,q\},
 \qquad
 \mathcal J_k=\mathcal J_{k,D}\cup\mathcal J_{k,L}\cup\mathcal J_{k,U}.
\]

For each sample size and candidate target, independent pilot and
calibration banks from \(R_k\) implement the joint simulation procedure
of Section~\ref{sec:multivariate-observations}. Evaluation datasets are
generated once from the fixed \(P^*\) and reused across candidates and
projection strategies.

\begin{figure}[H]

\centering
\includegraphics[width=0.8\linewidth]{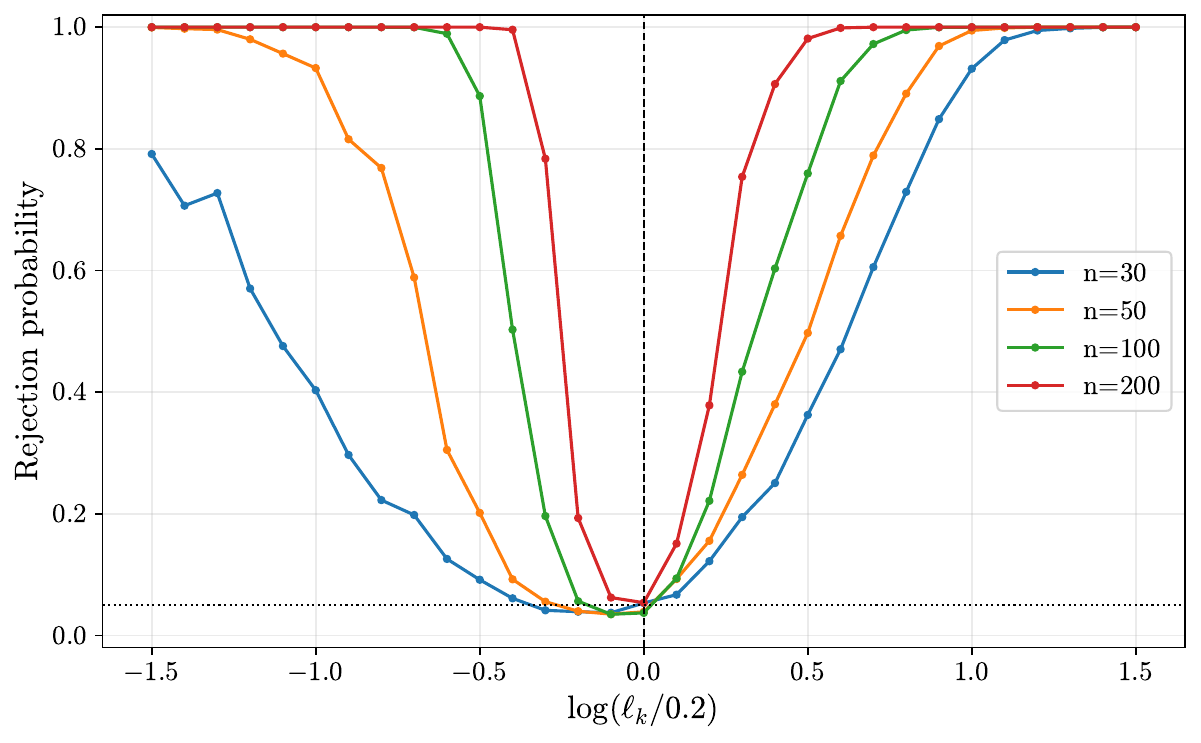}
\caption{Empirical rejection probabilities for the three-score orthogonal
projection basket, with one block of 20 directions and 60 components. The DGP is fixed at
\(P_{0.2}\), and the 31 candidate target distributions satisfy
\(\log(\ell_k/0.2)=-1.5,-1.4,\ldots,1.5\). Curves show
\(n=30,50,100,200\), using 4,000 shared evaluation datasets per sample size.
The curves condition on the prespecified orthogonal basis
and fixed pilot and calibration banks. Appendix
Figure~\ref{fig:gp-reference-grid-seed-bands} shows direction-variability
bands at all four sample sizes; Figure~\ref{fig:gp-scores-local-vs-orthogonal}
compares projection strategies at \(n=100\).
The horizontal dotted line marks the outer level
\(\delta=0.05\) and the vertical dashed line marks the true parameter value.
Complete settings appear in Appendix
Table~\ref{tab:gp-density-specification}.}
\label{fig:gp-density-reference-grid-rejection}
\end{figure}

Figure~\ref{fig:gp-density-reference-grid-rejection} reports, for several sample sizes, the frequency with which the orthogonal-basket diagnostic exceeds its calibrated \(\delta=0.05\) threshold. The curves are conditional on the prespecified orthogonal basis and the fixed pilot and calibration banks. Appendix Figure~\ref{fig:gp-reference-grid-seed-bands} summarizes variation across 20 bases, and Figure~\ref{fig:gp-scores-local-vs-orthogonal} compares projection strategies at \(n=100\). At the matching target \(R_k=P^*\), the flag frequency is close to the calibration threshold up to Monte Carlo error. Away from the matching target, larger samples generally make the disagreement easier to detect.

\subsubsection{Experiment 2: locally optimal projection versus orthogonal and IID baskets}
\label{subsec:gp-lengthscale-optimal-projections}
Suppose that the zero-mean Gaussian covariance family is adequate and that uncertainty concerns only the correlation length \(\ell^*\). The diagnostic can then focus on departures of \(\ell^*\) from a candidate value \(\ell_k\). Lemma~\ref{lem: optimal-projection} provides a direction that is locally most sensitive, in relative-variance terms, to such departures.
Set \(\eta=\log\ell\), \(\eta_k=\log\ell_k\), and
\(C_k=C_{\ell_k}\). For the squared-exponential covariance with fixed
signal variance one and fixed noise variance, the derivative is
\[
 \dot C_k=
 \left.\frac{\partial C_{e^\eta}}{\partial\eta}\right|_{\eta=\eta_k},
 \qquad
 [\dot C_k]_{uv}
 =k_{\ell_k}(x_u,x_v)\frac{(x_u-x_v)^2}{\ell_k^2}.
\]
The observation-noise variance is positive, so \(C_k\) is positive definite; the kernel is also smooth in \(\eta\). Lemma~\ref{lem: optimal-projection} therefore applies and identifies a projection with maximal local relative-variance sensitivity to changes in \(\ell\). For each candidate, let \(u_k^*\) be a unit eigenvector of \(C_k^{-1/2}\dot C_kC_k^{-1/2}\) whose eigenvalue has the largest absolute magnitude, and define
\[
 a_k^*=\frac{C_k^{-1/2}u_k^*}{\|C_k^{-1/2}u_k^*\|_2}.
\]
This candidate-specific direction is determined by the target family,
independently of the assessment data. We apply the same three Bayesian
{scores and} candidate-specific calibration used in
Experiment~1 to its target-normalized projection.

\begin{figure}[H]

\centering
\includegraphics[width=0.96\linewidth]{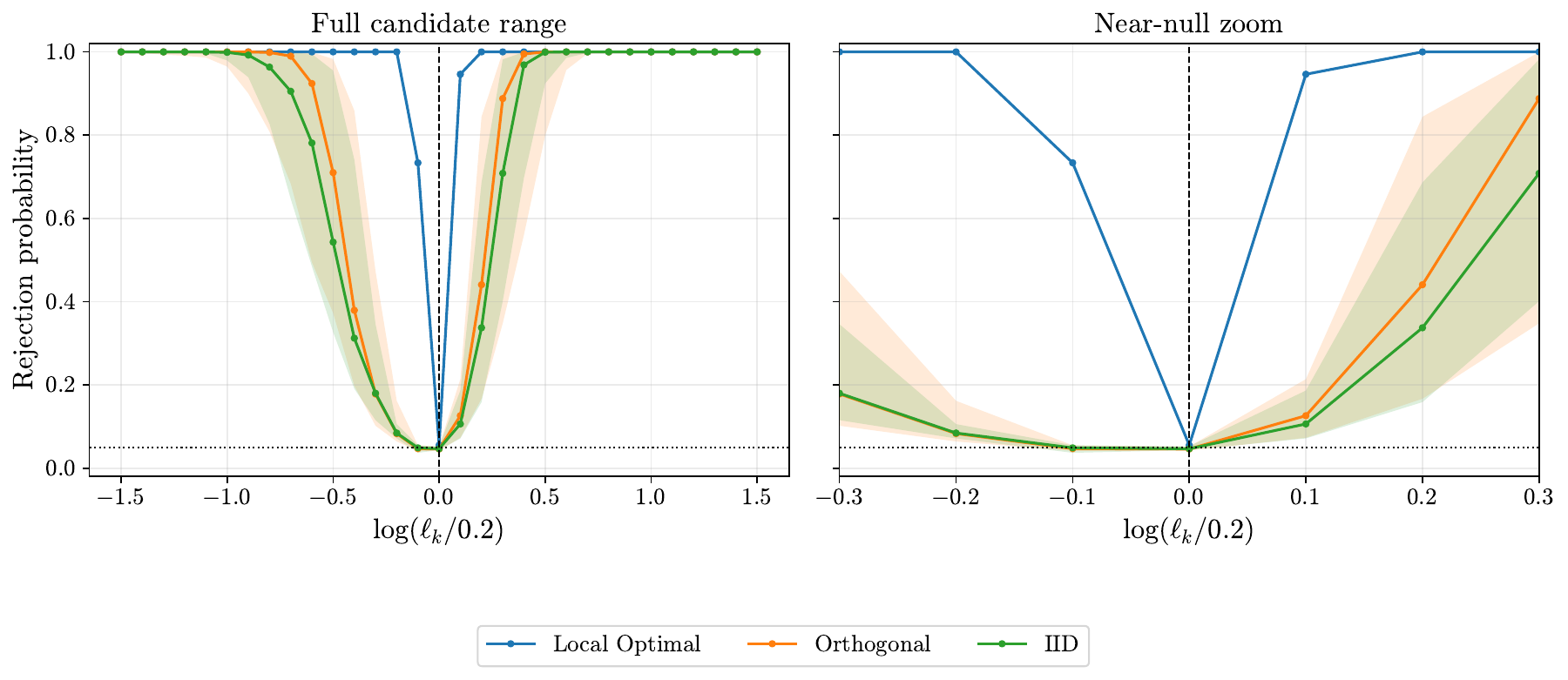}
\caption{Locally optimal projection versus orthogonal and IID
projection baskets at \(n=100\). The DGP is \(P_{0.2}\), with 31 target distributions specified by
\(\log(\ell_k/0.2)=-1.5,-1.4,\ldots,1.5\). Local Optimal has three score
components; each random basket has 20 directions and 60 components. Each method has its own separate null calibration and is evaluated using 4,000 shared evaluation datasets. Orthogonal and IID curves are medians over 20 realizations, and shading shows empirical 10th--90th percentiles across these direction
realizations at each candidate, conditional on the shared pilot,
calibration and evaluation banks. Local Optimal uses the deterministic
direction specified by Lemma~\ref{lem: optimal-projection}.
Left: all target distributions. Right: log offsets in
\([-0.3,0.3]\). The horizontal dotted line marks \(\delta\), and the
vertical dashed line marks the \(\ell\) corresponding to the true parameter. Complete settings appear
in Appendix Table~\ref{tab:gp-density-specification}.}
\label{fig:gp-scores-local-vs-orthogonal}
\end{figure}

As part of our analysis, we compare the locally optimal projection of
Lemma~\ref{lem: optimal-projection} with orthogonal and IID direction baskets. The locally
optimal direction contributes three components, while each random basket
applies the scores along its \(Bq\) directions.

At the matching parameter value, the flag frequency for the Local Optimal direction and the median flag frequencies across random direction designs are close to the calibrated value \(0.05\). Away from that value, Figure~\ref{fig:gp-scores-local-vs-orthogonal} shows that the targeted direction detects the prespecified correlation-length departures more frequently than the model-agnostic baskets, as expected from its construction.

\newcommand{\CableTrainCount}{224}
\newcommand{\CableGoodCount}{58}
\newcommand{\CableDefectCount}{92}
\newcommand{\CableDimension}{117}
\newcommand{\CableRetainedVariance}{99.0014\%}

\subsection{Real World Application: Cable Data}
\label{subsec:mvtec-cable}

\subsubsection{Dataset and fitted {target}}
We next audit a Gaussian feature model for Cable, one category of the
MVTec AD industrial anomaly detection benchmark \cite{bergmann2019mvtec},
following the modeling approach of Rippel et al.\ \cite{rippel2021gaussian}.
This dataset contains 224 nondefective training images, 58 nondefective test images, and 92 defective test images.
The authors process each image into a deep feature tensor representation using ImageNet-pretrained EfficientNet-B0 \cite{tan2019efficientnet}, and then spatially average them to obtain a vector $X_i \in \R^{192}$. Next, they apply PCA to obtain vectors \(Z_i \in \R^q\), with \(q=117\), that explain 99\% of training variance.
On the $Z_1,\dots,Z_{224}$, the authors fit $N_{117}(\widehat\mu,\widehat\Sigma)$\footnote{We note that Gaussian modeling of pretrained deep features is an established anomaly
detection approach: Rippel et al.\ use multivariate Gaussian features and
Mahalanobis scores, while PaDiM fits location-specific Gaussian patch
features \cite{rippel2021gaussian,defard2020padim}.},
using the sample mean and a Ledoit--Wolf shrinkage covariance \cite{ledoit2004covariance}
\[
  \begin{aligned}
  I_i &\longrightarrow g(I_i) \in \R^{192 \times 7 \times 7}
       \longrightarrow X_i\in\R^{192}\\
      &\longrightarrow Z_i\in\R^{117}
       \longrightarrow W_i\in\R^{117}.
  \end{aligned}
\]
This gives the fitted target distribution
and corresponding whitened feature vectors
\[
 R_{\mathrm{fit}}=N_q(\widehat\mu,\widehat\Sigma),\qquad
 W_i=\widehat\Sigma^{-1/2}(Z_i-\widehat\mu).
\]
Note that because the mean and covariance are estimated, held-out whitened
vectors need not have the exact \(N_q(0,I_q)\) law, even under a common
Gaussian population.

\subsubsection{Applying CPR}
\label{subseq: ACPR}

We use CPR to assess whether the training and assessment vectors are consistent with iid sampling from a common multivariate Gaussian distribution. The family-level reference condition is
\begin{equation}
\label{eq:cable-reference}
\begin{gathered}
Z^{\mathrm{train}}_1,\ldots,Z^{\mathrm{train}}_{224},
Z^{\mathrm{test}}_1,\ldots,Z^{\mathrm{test}}_{58}
\stackrel{\mathrm{iid}}{\sim}N_q(\mu,\Sigma),\\
\text{for some }\mu\in\mathbb R^q,\quad\Sigma\succ0.
\end{gathered}
\end{equation}
We compare selected predictive boundaries with those of the fitted Gaussian target and then examine how the diagnostic changes as defective images are introduced into the held-out assessment set.

We apply density, lower-tail, and upper-tail scores to orthonormal
projections of the whitened observations, using the score levels in
Section~\ref{subsec:experimental-score-basket} and the 
standardization and maximum calibration of the components in
Sections~\ref{subsec:component-standardization}
and~\ref{subsec:experimental-calibration}.
After whitening, the frozen Gaussian scores give the
order-statistic reductions of Appendix~\ref{app:rank-reductions}, with
the indices specified in Appendix~\ref{app:cable-score-boundaries} and
without
candidate refitting of the scoring distribution.

For comparison, projected
Anderson--Darling (AD) applies the Anderson--Darling statistic along the
same directions and combines the results through their maximum.

Both procedures use a fitted parametric bootstrap that repeats estimation
of the training mean and covariance while holding the feature representation
and PCA transformation fixed. This gives an approximate calibration for the
unknown Gaussian family. The Appendices~\ref{app:cable-training-refit}
and~\ref{app:cable-ad-baselines} give the bootstrap procedure and the
projected-AD statistic.

\subsubsection{Contamination results and interpretation}
\label{subseq:contam}

We construct batches of \(n=58\) images containing exactly \(k\) defective and \(58-k\) nondefective images. If one image is selected uniformly from such a batch, its marginal distribution is
\[
\begin{gathered}
Q_k=\left(1-\frac{k}{58}\right)P_{\mathrm{test,good}}
    +\frac{k}{58}P_{\mathrm{test,defective}},\\
k=0,\ldots,58,
\end{gathered}
\]
where the two distributions are the empirical distributions of whitened features in the corresponding test pools. The joint batch distribution is not \(Q_k^{58}\): the defect count is fixed, and images are sampled without replacement within each pool. For each contamination count, we generate 1,000 such batches and use the same batches for both procedures and all 20 projection designs. With no defective images, every batch contains the same 58 nondefective test images, so each design yields one diagnostic result for that batch rather than 1,000 independent evaluations.

\begin{figure}[H]

  \centering
  \includegraphics[width=\textwidth]{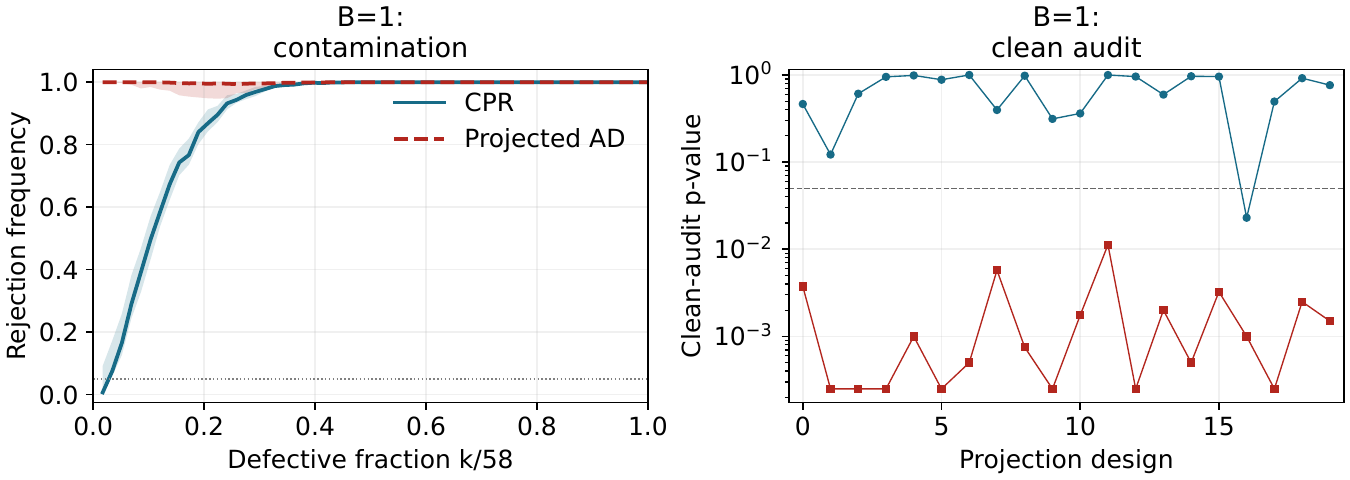}
  \caption{Cable results for 20 one-basis projection designs. For each contamination count, each design's flag frequency is computed over 1,000 batches. The left panel shows the median and descriptive 10th--90th percentiles of these frequencies across designs. The right panel shows each design's calibrated rank values for the \textit{same} batch of 58 nondefective images, with the diagnostic threshold indicated.}
  \label{fig:cable-main-results}
\end{figure}

Figure~\ref{fig:cable-main-results} shows that CPR responds progressively as defective images are introduced. The nondefective batch is not flagged in 19 of the 20 projection designs, while the median flag frequency increases from 0.7\% with one defective image to 39.3\% with five and 76.7\% with ten. Projected AD flags the nondefective batch in every design and almost every contaminated batch, so its output provides little separation between the observed nondefective and contaminated batches in this experiment. By contrast, the changing CPR values show how selected predictive boundaries can yield a graded diagnostic response to contamination.

Nondefective labels do not imply that the Gaussian feature model is correct. Consequently, the projected-AD flags need not be false positives, and the absence of a CPR flag does not establish Gaussianity.

Because the Gaussian target is estimated, its bootstrap calibration is only approximate. In a separate Gaussian simulation using the fitted covariance (Table~\ref{tab:cable-bootstrap-size}), CPR crossed the nominal 5\% threshold in 8.5\% of replications, compared with 5.5\% for projected AD. CPR therefore should not be interpreted as having exact 5\% calibration in this setting. Appendix~\ref{app:cable-training-refit} quantifies the Monte Carlo uncertainty and clarifies the scope of this comparison.

\section{Discussion and future work}
\label{sec:disc}

We introduced CPR, a goodness-of-fit diagnostic based on discrepancies between conformal and target predictive boundaries. Choices of target, score, boundary level, and projection direction determine which aspects of the model are probed, making the framework applicable to both scalar and multivariate data. These choices can help localize disagreement, but they do not in general identify a unique source of misspecification.

An important direction for future work is to move from detecting disagreement to characterizing its form. The normal--SN example provides an informal illustration: in Figure~\ref{fig:skew-normal-shape-and-selection}, the selected boundary components distinguish lower- from upper-tail discrepancies. Formal interpretation will require uncertainty quantification for the direction and magnitude of these departures, particularly when several scores and boundary levels simultaneously indicate disagreement.

A complementary challenge is the efficient recovery of multivariate conformal boundaries, especially when conformal and target boundaries intersect or differ in complex ways. An oriented boundary discrepancy may retain information about the direction of disagreement that is lost in the unsigned Hausdorff distance. Developing and interpreting such discrepancies is another promising direction.
\section*{Acknowledgments}

The authors acknowledge the use of ChatGPT to audit some of the mathematical arguments in the preparation of this paper, and to assist in the wording of some passages and writing of code for experiments.

\section*{Funding}
LMW was supported by the Natural Sciences and Engineering Research Council of Canada (NSERC) through the PGS-D Program. RB was supported by the NSERC-RGPIN2026-07896 Discovery Grant. RVC was supported by the NSERC-RGPIN-2024-04506 Discovery Grant. JSS was
supported by the NSERC-RGPIN-2023-04849 Discovery Grant.

\section*{Supplementary Material}
Appendix~\ref{app:normal-normal-proofs} contains the normal--normal model
proofs supporting Section~\ref{sec:normal-normal}.
Appendix~\ref{app:normal-normal-validation} contains the simulation protocol
and additional details for the numerical illustration in
Section~\ref{subsec:normal-normal-validation}.
{Appendix~\ref{app:gp-computational-details} specializes the rank
reductions to the GP scores and contains computational details and
local Gaussian-scale benchmarks for}
the Gaussian-process experiments in {Sections~\ref{subsec:gp-reference-grid-experiment}
and~\ref{subsec:gp-lengthscale-optimal-projections}}.
Appendix~\ref{app:cable-robustness} contains implementation details and
calibration details for the MVTec Cable example in
Section~\ref{subsec:mvtec-cable}.
Appendix~\ref{app:shared-scalar-protocol} contains shared calibration details
for Sections~\ref{subsec:component-standardization}
and~\ref{subsec:experimental-calibration}, and the completed skew-normal
specification and localization results for
Section~\ref{subsec:skew-normal-localization}.
{Appendix~\ref{app:rank-reductions} gives the general rank
reductions, their finite-sample boundary identities, and their scope across
the examples.}

\clearpage
\appendix

\section{Proofs for the normal--normal model}
\label{app:normal-normal-proofs}

\begingroup
Throughout this appendix, \(\alpha\in(0,1)\),
\(\theta,\mu_0\in\mathbb R\), and \(0<\tau_0^2<\infty\). We use
\(\Delta=|\theta-\mu_0|\), the {targets} defined in
Section~\ref{sec:normal-normal}, the diagnostic defined in
Section~\ref{sec:conformal-predictive-repair}, and the Gaussian oracle boundary
\[
    B^*_\theta:=\{\theta-z_\alpha,\theta+z_\alpha\}.
\]
For the directional arguments only, write
\[
\begin{aligned}
    d_{\to}(A,B)&:=\sup_{a\in A}\inf_{b\in B}|a-b|,\\
    d_H(A,B)&=\max\{d_{\to}(A,B),d_{\to}(B,A)\},\\
    d(y,A)&:=\inf_{a\in A}|y-a|=d_{\to}(\{y\},A).
\end{aligned}
\]
The constants in the population approximation below are uniform over
\(\theta\) and \(\mu_0\), i.e. independent of \(\Delta\). Their dependence on the mean parameters enters
only through the displayed factor \(\Delta\).
\endgroup

\subsection{Exact full-conformal representation}
\label{app:extended-normal-full-conformal-equivalence}

Define the auxiliary deleted-sample center
\[
    \Ybar_{-k}:=\frac1{n-1}\sum_{i\ne k}Y_i,
\]
and let
\[
    \nu_{n-1}:=(\tau_0^{-2}+n-1)^{-1},
    \qquad
    w:=(n-1)\nu_{n-1},
\]
and
\[
    \mu_{-k}=w\Ybar_{-k}+(1-w)\mu_0.
\]
The common predictive variance cancels from each pairwise density comparison,
and the exact full-conformal rank fraction can be written as
\begin{equation}
    \label{eq:empirical-score-main}
    s_n(y)
    :=
    \frac1n\sum_{k=1}^n
    \mathbf 1\{|y-\mu_{-k}|\le |Y_k-\mu_{-k}|\}.
\end{equation}
With
\begin{equation}
    \label{eq:exact-threshold-main}
    \alpha_n:=\frac{\lfloor\alpha(n+1)\rfloor}{n},
    \qquad
    r_n:=|\alpha_n-\alpha|\le\frac1n,
\end{equation}
the conformal set is
\[
    C_n^\alpha=\{y:s_n(y)\ge\alpha_n\}.
\]

\begin{lemma}[Exact full-conformal representation]
\label{lem:extended-normal-full-conformal-equivalence}
For every realized sample \(Y_{1:n}\) and candidate \(y\in\mathbb R\), the
score \(s_n(y)\) in \eqref{eq:empirical-score-main} satisfies
\[
    p_{\mathrm{full}}(y)=\frac{1+ns_n(y)}{n+1},
\]
where \(p_{\mathrm{full}}\) is obtained from the symmetric add-one-in
posterior-predictive density scores of Fong and Holmes \citep{fong2021}.
The deleted-sample centers in \(s_n\) are only an algebraic representation
of the same pairwise rankings. Hence
\[
    C_n^\alpha=\{y:p_{\mathrm{full}}(y)>\alpha\},
    \qquad
    \mathbb P\{Y_{n+1}\in C_n^\alpha\}\ge1-\alpha
\]
whenever \(Y_1,\ldots,Y_{n+1}\) are exchangeable. If the augmented scores
have no ties, then the coverage equals
\[
    1-\frac{\lfloor\alpha(n+1)\rfloor}{n+1}.
\]
With ties, the weak comparison used below remains conservative.
\end{lemma}

\begin{proof}
For a candidate \(y\), write
\[
    Z_i^{(y)}=Y_i\quad(i\le n),
    \qquad Z_{n+1}^{(y)}=y,
\]
and let
\[
    \lambda:=\tau_0^{-2},
    \qquad {\Ybar_n:=\frac1n\sum_{i=1}^nY_i},
    \qquad D:=\lambda+n.
\]
The auxiliary center based on the original sample with \(Y_k\) removed is
\begin{equation}
\label{eq:extended-full-conformal-ck}
    c_k:=\mu_{-k}
    =\frac{\lambda\mu_0+{n\Ybar_n}-Y_k}{D-1}.
\end{equation}

\begingroup
The add-one-in posterior parameters are
\[
    v_{n+1}:=(D+1)^{-1},
    \qquad
    m_y^{\mathrm{AOI}}
    :=\frac{\lambda\mu_0+{n\Ybar_n}+y}{D+1}.
\]
Thus,
\[
    \vartheta\mid Z^{(y)}
    \sim\Ns(m_y^{\mathrm{AOI}},v_{n+1}),
\]
and \(\widehat f_y\) is the density of
\(\Ns(m_y^{\mathrm{AOI}},1+v_{n+1})\). The predictive variance
\(1+v_{n+1}\) is common to all augmented observations and therefore
cancels from pairwise density comparisons. Direct expansion using
\eqref{eq:extended-full-conformal-ck} gives
\endgroup
\begin{equation}
\label{eq:extended-aoi-positive-factor}
\begin{aligned}
&(y-m_y^{\mathrm{AOI}})^2-(Y_k-m_y^{\mathrm{AOI}})^2\\
&\qquad=
 \frac{D-1}{D+1}
 \left\{(y-c_k)^2-(Y_k-c_k)^2\right\}.
\end{aligned}
\end{equation}
The multiplier is positive, so the density-score ordering satisfies
\[
    {S_k^{\mathrm{AOI}}(y)}\ge{S_{n+1}^{\mathrm{AOI}}(y)}
    \quad\Longleftrightarrow\quad
    |Y_k-\mu_{-k}|\ge|y-\mu_{-k}|.
\]
Equality is preserved. The candidate compares with itself, and therefore
\[
\begin{aligned}
    p_{\mathrm{full}}(y)
    &:=
    \frac1{n+1}\sum_{i=1}^{n+1}
    \mathbf 1\!\left\{
        {S_i^{\mathrm{AOI}}(y)}
        \ge {S_{n+1}^{\mathrm{AOI}}(y)}
    \right\}\\
    &=\frac{1+ns_n(y)}{n+1}.
\end{aligned}
\]

Finally, \(K(y):=ns_n(y)\) is integer-valued, so
\[
\begin{aligned}
    p_{\mathrm{full}}(y)>\alpha
    &\Longleftrightarrow K(y)+1>\alpha(n+1)\\
    &\Longleftrightarrow
      K(y)\ge\lfloor\alpha(n+1)\rfloor\\
    &\Longleftrightarrow s_n(y)\ge\alpha_n.
\end{aligned}
\]
This proves the set identity, including the strict-threshold convention.
Permutation symmetry of the augmented scores gives the usual full-conformal
rank guarantee \citep{Vovk2005,fong2021}. Without ties, the candidate rank
is uniform on \(\{1,\ldots,n+1\}\), which gives the displayed coverage
formula. With ties, counting all weak exceedances makes the conformal
\(p\)-value super-uniform and hence conservative. Under the absolutely
continuous Gaussian laws considered here, score ties occur only on a finite
union of null affine equalities and therefore have probability zero.
\end{proof}

\begin{remark}[Add-one-in and leave-one-out scoring]
\label{rem:extended-full-conformal-scope}
\begingroup
The add-one-in and leave-one-out constructions fit different predictive
distributions. In the candidate-refitted add-one-in procedure used here,
following Fong and Holmes \citep{fong2021}, the candidate is included before
fitting and one posterior predictive distribution scores all augmented
observations. In the leave-one-out construction used by Hoff
\citep[Section~4.1]{Hoff2023} and Caprio
\citep[Theorem~11]{caprio2026categorytheoreticanalysisconformalprediction},
each augmented observation is scored under a posterior predictive
distribution fitted after removing that observation. These procedures need
not agree in general.

In the known-variance conjugate normal location model, however,
Lemma~\ref{lem:extended-normal-full-conformal-equivalence} shows
that they induce the same pairwise rankings, conformal \(p\)-values, and
prediction sets, although their fitted distributions and numerical scores
differ. This is the known-variance analogue of the equivalent-conformity
result of Bersson and Hoff \citep{BerssonHoff2024}. Subject to the remaining
assumptions in the cited results, Hoff's Bayes-risk conclusion and Caprio's
asymptotic-agreement conclusion therefore apply to this common prediction
set.

The other examples use their stated full-conformal or fixed-score
constructions directly, without invoking an analogous add-one-in--leave-one-out
equivalence. The identity here relies on the shared predictive variance,
radial Gaussian density ordering, and affine conjugate update that produce
the positive-factor relation in
\eqref{eq:extended-aoi-positive-factor}.
\endgroup
\end{remark}

\begingroup
Lemma~\ref{lem:extended-normal-full-conformal-equivalence} shows that the set
analyzed below is exactly the full-conformal set. Its finite-sample predictive
coverage is distinct from calibration of the model-diagnostic \(p\)-value,
which is a separate Monte Carlo step.
\endgroup

\subsection{Population and empirical approximation bounds}
\label{app:normal-normal-approximation-statements}

The proof separates deterministic population approximation from empirical
fluctuation. Define the population-averaged rank function and its
\(\alpha\)-level boundary
\begin{equation}
    \label{eq:population-boundary}
    s_{n,\mathrm{pop}}(y):=\mathbb E_\theta[s_n(y)],
    \qquad
    B^*_{n,\mathrm{pop}}
    :=\{y:s_{n,\mathrm{pop}}(y)=\alpha\}.
\end{equation}
This is the level boundary of the averaged rank function, rather
than an expectation of the random conformal boundary. It separates
population approximation from empirical fluctuation.

Since
\(d_H(B^*_{\theta},{B_{R_c}})={\Delta}\), the reverse triangle inequality gives
\begin{equation}
\label{eq:separation-decomposition}
\begin{aligned}
    &d_H(\Cp,{B_{R_c}})\\
    &\quad\ge {\Delta}
    -\underbrace{d_H(B^*_{n,\mathrm{pop}},B^*_{\theta})}_{
        \text{finite-}n\text{ approx.}}
    -\underbrace{d_H(\Cp,B^*_{n,\mathrm{pop}})}_{
        \text{empirical fluctuation}}.
\end{aligned}
\end{equation}
The next two propositions control the two error terms in
\eqref{eq:separation-decomposition}.

\begin{prop}[Population-boundary approximation]
\label{prop:population-boundary-approximation}
\begingroup
Put \(r=z_\alpha/2\), and let \(\mathcal K_r\) be the union of the two windows
\[
    [\theta-z_\alpha-r,\theta-z_\alpha+r]
    \quad\text{and}\quad
    [\theta+z_\alpha-r,\theta+z_\alpha+r].
\]
There is a finite constant \(C_{\mathrm{geom}}=C_{\mathrm{geom}}(\alpha)>0\)
such that, whenever
\[
 n\ge C_{\mathrm{geom}}\{1+\tau_0^{-2}\Delta\},
\]
the equation
\(s_{n,\mathrm{pop}}(y)=\alpha\) has exactly two simple roots, one in each
component of \(\mathcal K_r\).  There are constants
\(m_{\alpha,r},\gamma_r>0\), independent of \(n\), such that
\[
    \inf_{y\in\mathcal K_r}|s'_{n,\mathrm{pop}}(y)|
    \ge m_{\alpha,r},
    \qquad
    \inf_{y\notin\mathcal K_r}
    |s_{n,\mathrm{pop}}(y)-\alpha|
    \ge\frac{\gamma_r}{2}.
\]
Moreover, for a finite constant
\(C_{\mathrm{pop}}=C_{\mathrm{pop}}(\alpha,\tau_0^2)>0\),
\begin{equation}
\label{eq:population-boundary-rate}
    d_H(B^*_{n,\mathrm{pop}},B^*_{\theta})
    \le
    C_{\mathrm{pop}}
    \left(\frac{{\Delta}}{n}+\frac1n\right).
\end{equation}
\endgroup
\end{prop}

Near each oracle boundary point, the population score has slope
bounded away from zero. Its approximation error is of order
\((1+\Delta)/n\) on those boundary neighborhoods. An inverse-slope argument
converts this local score error into boundary-location error; uniform
separation from the target level outside the neighborhoods excludes
additional population roots.

\begin{prop}[DKW empirical-boundary approximation]
\label{prop:dkw-empirical-boundary-approximation}
\begingroup
There are finite constants \(C_{\mathrm{DKW}}=C_{\mathrm{DKW}}(\alpha)>0\)
and \(C_{\mathrm{emp}}=C_{\mathrm{emp}}(\alpha)>0\) such that, for every
\(\beta\in(0,1)\) and every \(n\) that satisfies the population condition
in Proposition~\ref{prop:population-boundary-approximation} and
\[
 n\ge C_{\mathrm{DKW}}\{1+\log(4/\beta)\},
\]
with probability at least \(1-\beta\),
\begin{equation}
\label{eq:dkw-empirical-boundary-rate}
    d_H(\Cp,B^*_{n,\mathrm{pop}})
    \le
    C_{\mathrm{emp}}
    \left\{
        \sqrt{\frac{\log(4/\beta)}{n}}+\frac1n
    \right\}.
\end{equation}
\endgroup
\end{prop}

\begingroup
The next two subsections prove these propositions. Each proof is organized
into the steps needed later, without introducing additional formal results.
\endgroup

\subsection{{Proof of the population-boundary approximation}}
\label{app:proof-population-boundary-approximation}

\begin{proof}[{Proof of Proposition~
\ref{prop:population-boundary-approximation}}]
\begingroup
\begingroup
We establish the population representation, regular two-root geometry, and
the sharper boundary approximation in four steps.
\endgroup

\medskip
\noindent\textit{Step 1: Population representation.}

Under the posited model, the auxiliary deleted-sample posterior predictive
mean is
\[
\begin{aligned}
    \mu_{-k}
    &=
    \nu_{n-1}
    \left(
        \frac{\mu_0}{\tau_0^2}
        +(n-1)\Ybar_{-k}
    \right) \\
    &=
    w\Ybar_{-k}+(1-w)\mu_0,
\end{aligned}
\]
where
\[
    w:=(n-1)\nu_{n-1},
    \qquad
    \nu_{n-1}:=(\tau_0^{-2}+n-1)^{-1}.
\]
Define
\[
    h_n:=(1-w)(\mu_0-\theta),
    \qquad
    x_n:=\frac{w^2}{n-1}.
\]
Let \(Z\sim \Ns(0,1)\) be independent of \(Y\sim \Ns(\theta,1)\), and, for
\(h\in\mathbb R\) and \(x\ge0\), define the generic random center and its
population score by
\[
\begin{aligned}
    M_{h,x}&:=\theta+h+\sqrt{x}Z,\\
    s_{h,x}(y)
    &:=
    \mathbb P\{|y-M_{h,x}|\le |Y-M_{h,x}|\}.
\end{aligned}
\]
The deleted-sample center satisfies the distributional identity
\[
    \mu_{-k}\overset{d}{=}M_{h_n,x_n},
\]
and \(Y_k\) is independent of \(\mu_{-k}\). Since
\(1-w=\tau_0^{-2}/(\tau_0^{-2}+n-1)\),
the exact finite-sample bounds for \(h_n\) and \(x_n\) are recorded in
\eqref{eq:population-parameter-bounds} below.

For {reference}, the generic score has a compact bivariate-Gaussian
representation. For \(x>0\), let
\[
    \sigma_x:=\sqrt{1+4x},
    \qquad
    \rho_x:=(1+4x)^{-1/2}.
\]
Write \(\Phi_2(u,v;\rho)\) for the standard bivariate normal distribution
function with correlation \(\rho\).  Then
\[
\begin{aligned}
    s_{h,x}(y)
    &=
    \Phi_2\!\left(
        \theta-y,
        \frac{y-\theta-2h}{\sigma_x};
        \rho_x
    \right)\\
    &\quad+
    \Phi_2\!\left(
        y-\theta,
        \frac{\theta-y+2h}{\sigma_x};
        \rho_x
    \right).
\end{aligned}
\]
Indeed, with
\[
U:=Y-y,
\qquad
V:=Y+y-2M_{h,x},
\]
expanding the difference of squares gives the event identity
\[
\{|y-M_{h,x}|\le |Y-M_{h,x}|\}=\{UV\ge0\},
\]
while
\[
\begin{pmatrix}U\\V\end{pmatrix}
\sim
\Ns_2\!\left(
\begin{pmatrix}\theta-y\\y-\theta-2h\end{pmatrix},
\begin{pmatrix}1&1\\1&1+4x\end{pmatrix}
\right).
\]
Standardizing the two same-sign quadrants in \(\{UV\ge0\}\) yields the displayed formula.

At the oracle parameters \(h=x=0\), the generic score reduces to
\begin{equation}
    \label{eq:oracle-score}
    s_\theta(y)
    :=s_{0,0}(y)
    =2\{1-\Phi(|y-\theta|)\},
\end{equation}

whose \(\alpha\)-level boundary is
\[
    B^*_\theta=\{\theta-z_\alpha,\theta+z_\alpha\}.
\]

The next result verifies the population geometry needed to transfer uniform
score error into boundary error.  Put
\[
    L_0:=\sup_u\phi(u)=\frac1{\sqrt{2\pi}},
    \qquad
    L_\phi:=\sup_u|\phi'(u)|<\infty.
\]

\medskip
\noindent\textit{Step 2: Population-boundary geometry.}
Recall that \(r=z_\alpha/2\), and define the two oracle-root windows
\[
\begin{aligned}
    \mathcal K_r
    :={}&
    [\theta-z_\alpha-r,\theta-z_\alpha+r]\\
    &\cup
    [\theta+z_\alpha-r,\theta+z_\alpha+r].
\end{aligned}
\]
Define the positive oracle margin
\[
\begin{aligned}
    \gamma_r
    :=\min\Bigl\{&
    2\{1-\Phi(z_\alpha-r)\}-\alpha,\\
    &\alpha-2\{1-\Phi(z_\alpha+r)\}
    \Bigr\}>0.
\end{aligned}
\]
The constants below depend only on \(\alpha\). Under the population
sample-size condition in Proposition~\ref{prop:population-boundary-approximation},
the following statements hold.
\begin{enumerate}
    \item The level set \(B^*_{n,\mathrm{pop}}\) consists of exactly two
    points,
    \[
        B^*_{n,\mathrm{pop}}
        =
        \{y^*_{L,n},y^*_{U,n}\},
        \qquad y^*_{L,n}<y^*_{U,n},
    \]
    one in each component of \(\mathcal K_r\).
    Moreover,
    \[
        y^*_{L,n}\longrightarrow\theta-z_\alpha,
        \qquad
        y^*_{U,n}\longrightarrow\theta+z_\alpha.
    \]

    \item There is a constant \(m_{\alpha,r}>0\), independent of \(n\), such
    that on the left component
    \(s_{n,\mathrm{pop}}\) is strictly increasing, on the right component it
    is strictly decreasing, and
    \[
        \inf_{y\in\mathcal K_r}
        |s'_{n,\mathrm{pop}}(y)|
        \ge m_{\alpha,r}.
    \]

    \item The population score has the \(n\)-uniform exterior margin
    \[
        \inf_{y\notin\mathcal K_r}
        |s_{n,\mathrm{pop}}(y)-\alpha|
        \ge\frac{\gamma_r}{2}.
    \]

    \item For every \(y\in\mathcal K_r\), the inverse-Lipschitz
    inequality
    \[
        d(y,B^*_{n,\mathrm{pop}})
        \le
        \frac1{m_{\alpha,r}}
        |s_{n,\mathrm{pop}}(y)-\alpha|
    \]
    holds.

    \item Each root \(y^*_{j,n}\), \(j\in\{L,U\}\), is at least
    \(3r/4\) from either endpoint of its component of \(\mathcal K_r\).
\end{enumerate}

\smallskip
\noindent\emph{Tower-rule representation of the population score.}
Starting from the empirical score and writing the randomness in every
expectation explicitly,
\[
\begin{aligned}
    s_{n,\mathrm{pop}}(y)
    &=
    \mathbb E_{Y_{1:n}}\!\left[s_n(y)\right]\\
    &=
    \frac1n\sum_{k=1}^n
    \mathbb E_{Y_{1:n}}
    \mathbf 1\{|y-\mu_{-k}|\le |Y_k-\mu_{-k}|\}\\
    &=
    \mathbb E_{\mu_{-k}}
    \left[
        \mathbb P_{Y_k\mid\mu_{-k}}
        \left(
            |y-\mu_{-k}|\le |Y_k-\mu_{-k}|
            \,\middle|\,\mu_{-k}
        \right)
    \right].
\end{aligned}
\]
The last equality uses the tower rule for each summand and the fact that
the \(n\) summands have the same distribution.  Since \(\mu_{-k}\) is a
function only of \(Y_{-k}\), it is independent of \(Y_k\).  Consequently,
conditionally on \(\mu_{-k}\), the variable \(Y_k\) still has distribution
\(\Ns(\theta,1)\).

For a deterministic center \(m\), define the conditional score
\[
    g_\theta(y;m)
    :=
    \mathbb P_{Y\sim \Ns(\theta,1)}
    \{|y-m|\le |Y-m|\}.
\]
The preceding calculation, followed by
\(\mu_{-k}\overset d=M_{h_n,x_n}\), gives
\[
\begin{aligned}
    s_{n,\mathrm{pop}}(y)
    &=
    \mathbb E_{\mu_{-k}}
    \left[g_\theta(y;\mu_{-k})\right]\\
    &=
    \mathbb E_{M_{h_n,x_n}}
    \left[g_\theta(y;M_{h_n,x_n})\right].
\end{aligned}
\]
At the oracle center,
\[
    s_\theta(y)=g_\theta(y;\theta).
\]

\medskip
\noindent\emph{Lipschitz continuity in the center.}
Here \(m\) is deterministic.  If \(m<y\), then
\[
\begin{aligned}
    g_\theta(y;m)
    &=
    1-
    \mathbb P_{Y\sim \Ns(\theta,1)}
    (2m-y\le Y\le y)\\
    &=
    1-\Phi(y-\theta)+\Phi(2m-y-\theta),
\end{aligned}
\]
and hence
\[
    \frac{\partial}{\partial m}g_\theta(y;m)
    =
    2\phi(2m-y-\theta).
\]
If \(m>y\), then
\[
\begin{aligned}
    g_\theta(y;m)
    &=
    1-
    \mathbb P_{Y\sim \Ns(\theta,1)}
    (y\le Y\le 2m-y)\\
    &=
    1-\Phi(2m-y-\theta)+\Phi(y-\theta),
\end{aligned}
\]
and hence
\[
    \frac{\partial}{\partial m}g_\theta(y;m)
    =
    -2\phi(2m-y-\theta).
\]
Thus, away from \(m=y\),
\[
    \left|
        \frac{\partial}{\partial m}g_\theta(y;m)
    \right|
    =
    2\phi(2m-y-\theta)
    \le 2L_0.
\]
This calculation differentiates the explicit conditional probability as a
function of the deterministic center \(m\); it does not differentiate the
outer expectation defining \(s_{n,\mathrm{pop}}\).

There is no discontinuity at the cusp \(m=y\): the two formulas for
\(g_\theta(y;m)\) agree there, with value one.  The Mean Value Theorem
therefore gives the \(2L_0\)-Lipschitz bound when two centers lie on the
same side of \(y\).  If \(m_1\le y\le m_2\), splitting at the cusp gives
\[
\begin{aligned}
    |g_\theta(y;m_2)-g_\theta(y;m_1)|
    &\le
    |g_\theta(y;m_2)-g_\theta(y;y)|\\
    &\quad+
    |g_\theta(y;y)-g_\theta(y;m_1)|\\
    &\le
    2L_0\{|m_2-y|+|y-m_1|\}\\
    &=
    2L_0|m_2-m_1|.
\end{aligned}
\]
Hence \(m\mapsto g_\theta(y;m)\) is globally \(2L_0\)-Lipschitz,
uniformly in \(y\).

\medskip
\noindent\emph{Uniform approximation of the population score.}
For every \(y\), the tower-rule representation and the preceding Lipschitz
bound give
\[
\begin{aligned}
    |s_{n,\mathrm{pop}}(y)-s_\theta(y)|
    &=
    \left|
        \mathbb E_{M_{h_n,x_n}}
        g_\theta(y;M_{h_n,x_n})
        -g_\theta(y;\theta)
    \right|\\
    &=
    \left|
        \mathbb E_{M_{h_n,x_n}}
        \left[
            g_\theta(y;M_{h_n,x_n})
            -g_\theta(y;\theta)
        \right]
    \right|\\
    &\le
    \mathbb E_{M_{h_n,x_n}}
    \left|
        g_\theta(y;M_{h_n,x_n})
        -g_\theta(y;\theta)
    \right|\\
    &\le
    2L_0
    \mathbb E_{M_{h_n,x_n}}
    |M_{h_n,x_n}-\theta|.
\end{aligned}
\]
The first inequality is Jensen's inequality.  The final expression is
independent of \(y\), so taking the supremum after obtaining this pointwise
bound yields
\[
    \sup_{y\in\mathbb R}
    |s_{n,\mathrm{pop}}(y)-s_\theta(y)|
    \le
    2L_0
    \mathbb E_{M_{h_n,x_n}}
    |M_{h_n,x_n}-\theta|.
\]
Now use the definition of the generic random center:
\[
    M_{h_n,x_n}-\theta=h_n+\sqrt{x_n}Z.
\]
It follows that
\begin{equation}
\label{eq:center-to-zero}
\begin{aligned}
    \mathbb E_{M_{h_n,x_n}}
    |M_{h_n,x_n}-\theta|
    &=
    \mathbb E_Z|h_n+\sqrt{x_n}Z|\\
    &\le
    |h_n|+\sqrt{x_n}\mathbb E_Z|Z|\\
    &=
    |h_n|+\sqrt{\frac{2x_n}{\pi}}
    \longrightarrow0.
\end{aligned}
\end{equation}

\begingroup
Put
\[
 A_n:=|h_n|+\sqrt{2x_n/\pi}.
\]
Writing \(\lambda=\tau_0^{-2}\), for \(n\ge2\) the definitions give
\begin{equation}
\label{eq:population-parameter-bounds}
 |h_n|=\frac{\lambda\Delta}{\lambda+n-1}
 \le\frac{2\lambda\Delta}{n},
 \qquad
 x_n=\frac{n-1}{(\lambda+n-1)^2}
 \le\frac2n.
\end{equation}
The first inequality uses \(\lambda+n-1\ge n-1\ge n/2\). For the second,
\(x_n\le 1/(n-1)\le2/n\). Consequently,
\[
 A_n\le \frac{2\lambda\Delta}{n}+\frac{2}{\sqrt{\pi n}}.
\]
\endgroup

\medskip
\noindent\emph{Derivative approximation and boundary geometry.}
We first justify the derivative of the outer expectation.  Direct
differentiation of the two conditional-score formulas, now with respect to
\(y\), gives
\[
    \frac{\partial}{\partial y}g_\theta(y;m)
    =
    \begin{cases}
    -\phi(y-\theta)-\phi(2m-y-\theta),&m<y,\\
    \phantom{-}\phi(y-\theta)+\phi(2m-y-\theta),&m>y.
    \end{cases}
\]
For fixed \(m\), the conditional-score formulas agree at \(y=m\), and the one-sided derivatives in the preceding display have absolute value at most \(2L_0\). As in the preceding argument with respect to \(m\), \(y\mapsto g_\theta(y;m)\) is therefore globally \(2L_0\)-Lipschitz, and its difference quotients are bounded by \(2L_0\). Jensen's inequality then gives the same Lipschitz bound for the population score: for any \(y_1,y_2\in\mathbb R\),
\[
\begin{aligned}
&|s_{n,\mathrm{pop}}(y_2)-s_{n,\mathrm{pop}}(y_1)|\\
&\quad\le
\mathbb E_{M_{h_n,x_n}}
\left|
g_\theta(y_2;M_{h_n,x_n})
-g_\theta(y_1;M_{h_n,x_n})
\right|\\
&\quad\le
2L_0|y_2-y_1|.
\end{aligned}
\]

In particular, \(s_{n,\mathrm{pop}}\) is continuous on \(\mathbb R\).
More explicitly, for {fixed} \(y\) and \(\varepsilon\ne0\), define
\[
    Q_\varepsilon(m)
    :=
    \frac{
        g_\theta(y+\varepsilon;m)-g_\theta(y;m)
    }{\varepsilon}.
\]
The global Lipschitz bound gives
\[
    |Q_\varepsilon(M_{h_n,x_n})|
    \le 2L_0
\]
for every \(\varepsilon\ne0\).  Thus we can take the constant random variable
\(2L_0\) (whose expectation is finite) to be the dominating random variable in
the Dominated Convergence Theorem (DCT) as it dominates all the random difference
quotients.

As the only problematic point of $M_{h_n, x_n} = y$ has measure zero,
\[
    Q_\varepsilon(M_{h_n,x_n})
    \longrightarrow
    \left.
        \frac{\partial}{\partial y}
        g_\theta(y;m)
    \right|_{m=M_{h_n,x_n}}
\]
almost surely as \(\varepsilon\to0\).  So we can apply DCT to differentiate the outer
expectation:
\[
\begin{aligned}
    s'_{n,\mathrm{pop}}(y)
    &=
    \lim_{\varepsilon\to0}
    \frac{
        s_{n,\mathrm{pop}}(y+\varepsilon)
        -s_{n,\mathrm{pop}}(y)
    }{\varepsilon}\\
    &=
    \lim_{\varepsilon\to0}
    \mathbb E_{M_{h_n,x_n}}
    \left[
        Q_\varepsilon(M_{h_n,x_n})
    \right]\\
    &\overset{\mathrm{DCT}}{=}
    \mathbb E_{M_{h_n,x_n}}
    \left[
        \lim_{\varepsilon\to0}
        Q_\varepsilon(M_{h_n,x_n})
    \right]\\
    &=
    \mathbb E_{M_{h_n,x_n}}
    \left[
        \frac{\partial}{\partial y}
        g_\theta(y;M_{h_n,x_n})
    \right].
\end{aligned}
\]

For \(y\in\mathcal K_r\), we have
\(|y-\theta|\ge z_\alpha-r\).  On
\[
    \{|M_{h_n,x_n}-\theta|<z_\alpha-r\},
\]
the case in the conditional derivative agrees with the corresponding
oracle branch throughout each component of \(\mathcal K_r\), and
\[
\begin{aligned}
    &|\phi(2M_{h_n,x_n}-y-\theta)-\phi(\theta-y)|\\
    &\qquad\le
    2L_\phi|M_{h_n,x_n}-\theta|.
\end{aligned}
\]
On the complementary event, the difference between the conditional
derivative and the oracle derivative is at most \(4L_0\).
Put
\[
 H_{\alpha,r}:=2L_\phi+\frac{4L_0}{z_\alpha-r}.
\]
By the law of total expectation, noting that the bounds above are independent
of \(y\), we obtain
\begin{equation}
\label{eq:sup-derivative-convergence}
\begin{aligned}
    &\sup_{y\in\mathcal K_r}
    |s'_{n,\mathrm{pop}}(y)-s'_\theta(y)|\\
    &\quad\le
    2L_\phi
    \mathbb E_{M_{h_n,x_n}}
    |M_{h_n,x_n}-\theta|\\
    &\qquad+
    4L_0
    \mathbb P_{M_{h_n,x_n}}
    (|M_{h_n,x_n}-\theta|\ge z_\alpha-r)\\
    &\quad\le H_{\alpha,r}A_n,
\end{aligned}
\end{equation}
where the second inequality is Markov's inequality and
\eqref{eq:center-to-zero} bounds the remaining expectation by \(A_n\).

\smallskip
\noindent\emph{Two roots and oriented local slopes.}
The oracle derivative satisfies
\[
    \inf_{y\in\mathcal K_r}|s'_\theta(y)|
    =
    2\phi(z_\alpha+r)>0.
\]
Take
\[
    m_{\alpha,r}:=\phi(z_\alpha+r).
\]
By \eqref{eq:sup-derivative-convergence}, the derivative comparison holds
whenever \(H_{\alpha,r}A_n\le m_{\alpha,r}\), because then
\[
    \sup_{y\in\mathcal K_r}
    |s'_{n,\mathrm{pop}}(y)-s'_\theta(y)|
    \le m_{\alpha,r}.
\]
Hence the reverse triangle inequality gives, uniformly on
\(\mathcal K_r\),
\[
\begin{aligned}
    |s'_{n,\mathrm{pop}}(y)|
    &\ge
    |s'_\theta(y)|
    -|s'_{n,\mathrm{pop}}(y)-s'_\theta(y)|\\
    &\ge 2m_{\alpha,r}-m_{\alpha,r}
    =m_{\alpha,r}.
\end{aligned}
\]
More precisely, \(s'_\theta\ge2m_{\alpha,r}\) on the left component and
\(s'_\theta\le-2m_{\alpha,r}\) on the right component.  The same derivative
comparison therefore gives
\[
\begin{aligned}
    s'_{n,\mathrm{pop}}&\ge m_{\alpha,r}>0
    &&\text{on the left component},\\
    s'_{n,\mathrm{pop}}&\le -m_{\alpha,r}<0
    &&\text{on the right component}.
\end{aligned}
\]

This monotonicity means there is \emph{at most} one population root in each
component of \(\mathcal K_r\).  It does not yet prove that a root exists in
either component, and it does not rule out additional roots outside
\(\mathcal K_r\).  For these two remaining tasks, we use the global score
uniform approximation established above.

\noindent\emph{Existence and number of roots.}

First consider the four endpoints of the two components of
\(\mathcal K_r\).  The centers of \(\mathcal K_r\) have
\(s_{\theta}(y)=\alpha\) by definition.

The two endpoints closer to \(\theta\) have distance
\(z_\alpha-r\) from \(\theta\), so
\[
    s_\theta(y)-\alpha
    =
    2\{1-\Phi(z_\alpha-r)\}-\alpha
    >0.
\]
The two endpoints farther from \(\theta\) have distance \(z_\alpha+r\)
from \(\theta\), so
\[
    \alpha-s_\theta(y)
    =
    \alpha-2\{1-\Phi(z_\alpha+r)\}
    >0.
\]
Thus the constant \(\gamma_r\) defined above is a vertical buffer
between the oracle score and the level \(\alpha\): at each of the four
window endpoints, the oracle score is at least \(\gamma_r\) away from
\(\alpha\).

The same constant controls the entire region outside the two windows.
Indeed,
\[
    \mathbb R\setminus\mathcal K_r
    =
    \{y:|y-\theta|<z_\alpha-r\}
    \cup
    \{y:|y-\theta|>z_\alpha+r\}.
\]
On the middle region, the oracle score is at least
\(2\{1-\Phi(z_\alpha-r)\}>\alpha\).  On the two outer tails, it is at most
\(2\{1-\Phi(z_\alpha+r)\}<\alpha\).  Consequently,
\[
    \inf_{y\notin\mathcal K_r}
    |s_\theta(y)-\alpha|
    \ge\gamma_r.
\]

If \(2L_0A_n\le\gamma_r/2\), the global score bound proved above gives
\[
    \sup_{y\in\mathbb R}
    |s_{n,\mathrm{pop}}(y)-s_\theta(y)|
    \le\frac{\gamma_r}{2}.
\]
For \(y\notin\mathcal K_r\), the reverse triangle inequality now gives
\[
\begin{aligned}
    |s_{n,\mathrm{pop}}(y)-\alpha|
    &\ge
    |s_\theta(y)-\alpha|
    -|s_{n,\mathrm{pop}}(y)-s_\theta(y)|\\
    &\ge
    \gamma_r-\frac{\gamma_r}{2}
    =
    \frac{\gamma_r}{2}>0.
\end{aligned}
\]
Therefore, \(s_{n,\mathrm{pop}}(y)=\alpha\) has no solution outside
\(\mathcal K_r\).

The same uniform bound preserves the oracle signs at the four endpoints:
\[
\begin{aligned}
    s_{n,\mathrm{pop}}(\theta-z_\alpha-r)&<\alpha,
    &
    s_{n,\mathrm{pop}}(\theta-z_\alpha+r)&>\alpha,\\
    s_{n,\mathrm{pop}}(\theta+z_\alpha-r)&>\alpha,
    &
    s_{n,\mathrm{pop}}(\theta+z_\alpha+r)&<\alpha.
\end{aligned}
\]
The population score is continuous, so the Intermediate Value Theorem
gives at least one root in each component of \(\mathcal K_r\).  The strict
increase on the left and strict decrease on the right give at most one
root in each component.  Hence there is exactly one root in each
component, and the preceding exterior bound shows that there are no other
roots.  This proves the first conclusion and the asserted slope
orientations.

\smallskip
\noindent\emph{Root convergence.}
Write
\[
    y_L^*:=\theta-z_\alpha,
    \qquad
    y_U^*:=\theta+z_\alpha.
\]
At either population root \(y^*_{j,n}\),
\[
    |s_\theta(y^*_{j,n})-\alpha|
    \le
    \sup_{y\in\mathbb R}
    |s_{n,\mathrm{pop}}(y)-s_\theta(y)|.
\]
Both \(y^*_{j,n}\) and \(y_j^*\) lie in the same interval component of
\(\mathcal K_r\), which does not contain \(\theta\).  The Mean Value
Theorem applied to \(s_\theta\) therefore gives
\[
\begin{aligned}
    2\phi(z_\alpha+r)|y^*_{j,n}-y_j^*|
    &\le
    |s_\theta(y^*_{j,n})-s_\theta(y_j^*)|\\
    &=
    |s_\theta(y^*_{j,n})-\alpha|\\
    &\le
    \sup_{y\in\mathbb R}
    |s_{n,\mathrm{pop}}(y)-s_\theta(y)|.
\end{aligned}
\]
The preceding global score bound makes the right hand side at most
\(2L_0A_n\). Hence, if
\[
 A_n\le \frac{r\phi(z_\alpha+r)}{4L_0},
\]
each \(y^*_{j,n}\) is within \(r/4\) of its oracle root and is therefore at
least \(3r/4\) from either endpoint of its component of
\(\mathcal K_r\).

\begingroup
All the population-geometry conclusions therefore hold whenever
\[
 A_n\le a_\alpha
 :=\min\left\{
 \frac{\gamma_r}{4L_0},
 \frac{m_{\alpha,r}}{H_{\alpha,r}},
 \frac{r\phi(z_\alpha+r)}{4L_0}
 \right\}>0.
\]
By \eqref{eq:population-parameter-bounds}, if
\(n\ge C_{\mathrm{geom}}(\alpha)\{1+\lambda\Delta\}\), then
\[
 A_n\le \frac{2}{C_{\mathrm{geom}}(\alpha)}
       +\frac{2}{\sqrt{\pi C_{\mathrm{geom}}(\alpha)}}.
\]
Choose the finite constant
\(C_{\mathrm{geom}}(\alpha)\ge\max\{2,\alpha^{-1}\}\) large enough that
the right hand side is at most \(a_\alpha\). The additional lower bound
ensures \(\lfloor\alpha(n+1)\rfloor\ge1\). This proves the stated population
sample-size condition.
\endgroup

\smallskip
\noindent\emph{Inverse-Lipschitz conclusion.}
For \(y\) in either component of \(\mathcal K_r\), let \(y^*_{j,n}\) be
the unique root in that component.  The interval between these two points
remains in the same component of \(\mathcal K_r\).  The Mean Value Theorem
and the derivative lower bound give
\[
\begin{aligned}
    |s_{n,\mathrm{pop}}(y)-\alpha|
    &=
    |s'_{n,\mathrm{pop}}(\xi)|
    |y-y^*_{j,n}|\\
    &\ge
    m_{\alpha,r}|y-y^*_{j,n}|
\end{aligned}
\]
for some \(\xi\) between \(y\) and \(y^*_{j,n}\).  Since
\(d(y,B^*_{n,\mathrm{pop}})\le|y-y^*_{j,n}|\), this proves
\[
    d(y,B^*_{n,\mathrm{pop}})
    \le
    \frac1{m_{\alpha,r}}
    |s_{n,\mathrm{pop}}(y)-\alpha|,
    \qquad y\in\mathcal K_r.
\]
\medskip
\noindent\textit{Step 3: Finite parameter-Lipschitz bound.}
Put \(\eta=z_\alpha/2\), and define
\[
\begin{aligned}
    N_\eta(B^*_\theta)
    :=\;&[\theta-z_\alpha-\eta,\theta-z_\alpha+\eta]\\
    &\cup[\theta+z_\alpha-\eta,\theta+z_\alpha+\eta].
\end{aligned}
\]
There exist finite constants \(L_h\) and \(L_x\), depending at most on
\(\alpha\) and \(\eta\), such that, uniformly for
\(y\in N_\eta(B^*_\theta)\), \(h\in\mathbb R\), and \(x\ge0\),
\[
    |s_{h,x}(y)-s_{0,0}(y)|
    \le
    L_h|h|+L_xx.
\]
\begingroup
The global center-Lipschitz calculation above shows that
\(m\mapsto g_\theta(y;m)\) is \(2L_0\)-Lipschitz, uniformly in \(y\).
Couple the random centers as \(\theta+h+\sqrt{x}Z\) and
\(\theta+\sqrt{x}Z\). Applying that Lipschitz bound inside the expectation
gives
\[
    |s_{h,x}(y)-s_{0,x}(y)|
    \le
    2L_0|h|.
\]
Thus we may take \(L_h=2L_0\). It remains to control the variance
parameter near \(x=0\), uniformly over the two boundary neighborhoods.
\endgroup

Let
\[
    K:=[z_\alpha-\eta,z_\alpha+\eta]
\]
and, for \(t\in K\), define
\[
    f_t(x):=s_{0,x}(\theta+t).
\]
Reflection about \(\theta\) gives
\[
    s_{0,x}(\theta-t)=s_{0,x}(\theta+t).
\]
Indeed, the transformation
\((Y,Z)\mapsto(2\theta-Y,-Z)\) preserves the joint law of \((Y,Z)\) and
maps the score event at \(\theta-t\) to the score event at \(\theta+t\).
It therefore suffices to control \(f_t\) uniformly for \(t\in K\).

If
\[
    U:=Y-(\theta+t),
    \qquad
    V:=Y+(\theta+t)-2(\theta+\sqrt{x}Z),
\]
then
\[
    V=U+2t-2\sqrt{x}Z.
\]
Conditioning on \(U=u\) gives the two one-dimensional integrals:
\[
    f_t(x)=I_{1,t}(x)+I_{3,t}(x),
\]
where
\[
    I_{1,t}(x)
    =
    \int_0^\infty
    \phi(u+t)
    \Phi\!\left(
        \frac{u+2t}{2\sqrt{x}}
    \right)\,du
\]
and
\[
    I_{3,t}(x)
    =
    \int_{-\infty}^0
    \phi(u+t)
    \Phi\!\left(
        \frac{-u-2t}{2\sqrt{x}}
    \right)\,du.
\]

This representation is useful because $x$ now appears
inside a one-dimensional normal cdf.

Fix \(x_0>0\) and choose \(0<a<x_0<b<\infty\). For example, if
\(H_t(u,x)\) denotes the integrand of \(I_{3,t}(x)\), then
\[
    \frac{\partial H_t}{\partial x}(u,x)
    =
    \phi(u+t)
    \phi\!\left(
        \frac{-u-2t}{2\sqrt{x}}
    \right)
    \frac{u+2t}{4x^{3/2}}.
\]
For \(x\in[a,b]\) and \(t\in K\), its absolute value is bounded by
\[
    \frac{\phi(0)}{4a^{3/2}}
    \sup_{t\in K}\{\phi(u+t)(|u|+2t)\},
\]
which is integrable in \(u\) on \((-\infty,0]\), as the exponential decay
overpowers the linear growth in \(|u|\). The same type of bound, on
\([0,\infty)\), applies to the derivative integrand of \(I_{1,t}\).
The Dominated Convergence Theorem (DCT) therefore justifies
differentiation under both integral signs.

To bound these derivatives uniformly as \(x\downarrow0\), write
(using \(\phi(-z)=\phi(z)\))
\[
    I_{3,t}'(x)
    =
    \int_{-\infty}^0
    \phi(u+t)
    \phi\!\left(
        \frac{u+2t}{2\sqrt{x}}
    \right)
    \frac{u+2t}{4x^{3/2}}\,du.
\]
With \(w=u+2t\), integration by parts gives
\[
\begin{aligned}
    I_{3,t}'(x)
    &=
    \left[
        -\frac1{\sqrt{x}}
        \phi(w-t)
        \phi\!\left(\frac{w}{2\sqrt{x}}\right)
    \right]_{-\infty}^{2t} \\
    &\quad+
    \int_{-\infty}^{2t}
    \phi'(w-t)
    \left[
        \frac1{\sqrt{x}}
        \phi\!\left(\frac{w}{2\sqrt{x}}\right)
    \right]dw.
\end{aligned}
\]
Define
\[
    K_x(w)
    :=
    \frac1{\sqrt{x}}\phi\!\left(\frac{w}{2\sqrt{x}}\right)
    =2f_{\Ns(0,4x)}(w).
\]
Similarly, differentiation of \(I_{1,t}\), followed by the same
change of variables and integration by parts, yields
\[
    I_{1,t}'(x)
    =
    -\phi(t)K_x(2t)
    -\int_{2t}^{\infty}\phi'(w-t)K_x(w)\,dw.
\]
The two integration-by-parts expressions give a bound uniform in
\(t\in K\) and \(x>0\). Define the single-boundary-term constant
\[
    B_K
    :=
    \left(\sup_{t\in K}\frac{\phi(t)}{t}\right)
    \left(\sup_{r\ge0}r\phi(r)\right)
    <\infty.
\]
Indeed, with \(r=t/\sqrt{x}\), the absolute value of either boundary term
is bounded by \(B_K\), since
\[
    \frac{\phi(t)}{\sqrt{x}}
    \phi\!\left(\frac{t}{\sqrt{x}}\right)
    =
    \frac{\phi(t)}{t}r\phi(r).
\]
Moreover, because \(K_x(w)\,dw\) has total mass two, the absolute value of
each integral term is at most \(2\|\phi'\|_\infty\). Consequently,
\[
    |I_{1,t}'(x)|
    \le B_K+2\|\phi'\|_\infty,
    \qquad
    |I_{3,t}'(x)|
    \le B_K+2\|\phi'\|_\infty.
\]
The triangle inequality therefore yields
\[
    |f_t'(x)|
    \le 2B_K+4\|\phi'\|_\infty.
\]
Thus, define
\[
    L_x:=2B_K+4\|\phi'\|_\infty<\infty,
\]
which is valid uniformly for every \(t\in K\) and \(x>0\).

It remains to connect this derivative bound to the value at \(x=0\). This
requires a third DCT argument, now applied to the original score integrands
rather than their derivatives. For {fixed} \(t\in K\), as \(x\downarrow0\),
\[
\begin{aligned}
    \phi(u+t)
    \Phi\!\left(\frac{u+2t}{2\sqrt{x}}\right)
    &\longrightarrow \phi(u+t),
    &&u\ge0,\\
    \phi(u+t)
    \Phi\!\left(\frac{-u-2t}{2\sqrt{x}}\right)
    &\longrightarrow
    \phi(u+t)\mathbf 1\{u<-2t\},
    &&u\le0,
\end{aligned}
\]
apart from the single point \(u=-2t\). Both integrands are
bounded by the integrable function \(\phi(u+t)\) on their respective
domains. The DCT therefore gives
\[
\begin{aligned}
    \lim_{x\downarrow0}I_{1,t}(x)
    &=\int_0^\infty\phi(u+t)\,du=1-\Phi(t),\\
    \lim_{x\downarrow0}I_{3,t}(x)
    &=\int_{-\infty}^{-2t}\phi(u+t)\,du
      =1-\Phi(t).
\end{aligned}
\]
Their sum is \(2\{1-\Phi(t)\}=f_t(0)\), so \(f_t\) is continuous at zero.
For any \(x>0\), the Mean Value Theorem on \([0,x]\) and the global
derivative bound now give
\[
    |f_t(x)-f_t(0)|\le L_xx.
\]
Because \(L_x\) does not depend on \(t\), this inequality holds uniformly
over \(t\in K\). It also holds trivially at \(x=0\).

Finally,
\[
\begin{aligned}
    |s_{h,x}(y)-s_{0,0}(y)|
    &\le
    |s_{h,x}(y)-s_{0,x}(y)|
    +|s_{0,x}(y)-s_{0,0}(y)|\\
    &\le L_h|h|+L_xx,
\end{aligned}
\]
uniformly for \(y\in N_\eta(B^*_\theta)\), as claimed.

\medskip
\noindent\textit{Step 4: Boundary approximation and constant dependence.}
Step 2 gives the asserted two-root structure
and the uniform lower bound on the root slopes.  It remains to control the
locations of those roots.

Use the neighborhood \(N_\eta(B^*_\theta)\) from Step 3. The two components are disjoint,
with the lower component strictly below \(\theta\) and the upper component
strictly above \(\theta\). For all \(y \in N_{\eta}(B^*_{\theta})\),
\[
\begin{aligned}
    |s_{n,\mathrm{pop}}(y)-s_\theta(y)|
    &=
    |s_{h_n,x_n}(y)-s_{0,0}(y)|\\
    &\le
    L_h|h_n|+L_xx_n\\
    &\le
    2\lambda L_h\frac{\Delta}{n}
    +2L_x\frac1n,
\end{aligned}
\]
where the final inequality follows from
\eqref{eq:population-parameter-bounds}.

Using the oracle score in \eqref{eq:oracle-score}, we note on
\(N_{\eta}(B^*_\theta)\),
\[
    |s_\theta'(y)|
    =
    2\phi(|y-\theta|)
    \ge
    2\phi(z_\alpha+\eta)
    =:c_{\alpha,\eta}
    >0.
\]
Because \(\eta=r=z_\alpha/2\), the neighborhood
\(N_\eta(B^*_\theta)\) equals \(\mathcal K_r\). Step 2 has already proved
that it contains exactly the two roots \(y^*_{L,n}\) and \(y^*_{U,n}\),
with no additional roots.

Concluding, for
\(j\in\{L,U\}\), the Mean Value Theorem applied to the oracle score on the
corresponding neighborhood gives
\[
\begin{aligned}
    c_{\alpha,\eta}|y^*_{j,n}-y_j^*|
    &\le
    |s_\theta(y^*_{j,n})-s_\theta(y_j^*)|\\
    &=
    |s_\theta(y^*_{j,n})
      -s_{n,\mathrm{pop}}(y^*_{j,n})|\\
    &\le
    \sup_{y\in N_\eta(B^*_\theta)}
    |s_\theta(y)-s_{n,\mathrm{pop}}(y)|.
\end{aligned}
\]
Because both boundary sets consist of two ordered points,
\[
\begin{aligned}
    d_H(B^*_{n,\mathrm{pop}},B^*_\theta)
    &=
    \max_{j\in\{L,U\}}|y^*_{j,n}-y_j^*|\\
    &\le
    c_{\alpha,\eta}^{-1}(L_h|h_n|+L_xx_n)\\
    &\le
    C_{\mathrm{pop}}
    \left(\frac{{\Delta}}{n}+\frac1n\right).
\end{aligned}
\]
\begingroup
The final inequality holds with the explicit choice
\[
 C_{\mathrm{pop}}(\alpha,\tau_0^2)
 :=\frac{2\max\{\tau_0^{-2}L_h,L_x\}}{c_{\alpha,\eta}}.
\]
Thus \(C_{\mathrm{pop}}\) depends only on \((\alpha,\tau_0^2)\), as
claimed, and \eqref{eq:population-boundary-rate} follows.
\endgroup
\endgroup
\end{proof}

\subsection{{Proof of the DKW empirical-boundary approximation}}
\label{app:proof-dkw-empirical-boundary-approximation}

The proof first controls the empirical score uniformly, then verifies the
exact empirical threshold, and finally transfers vertical score error into
the two directed Hausdorff distances.

\begin{proof}[{Proof of Proposition~
\ref{prop:dkw-empirical-boundary-approximation}}]
\begingroup

\medskip
\noindent\textit{Step 1: Affine endpoint representation.}
The one-dimensional Gaussian model permits a direct representation of the entire empirical score through the empirical CDF. This avoids separate control of the \(n\) dependent deleted-sample centers and eliminates the need to approximate the candidate space with a finite grid.
For a Borel set \(B\), write
\[
    \widehat P_n(B)
    :=
    \frac1n\sum_{k=1}^n\mathbf 1\{Y_k\in B\},
    \qquad
    P_\theta(B):=\mathbb P_\theta\{Y\in B\}.
\]

For \(n\ge2\), define
\[
\begin{aligned}
    a_n&:=1+\frac{2w}{n-1},\\
    c_n&:=2(1-w)\mu_0+\frac{2wn}{n-1}\Ybar_n,\\
    q_n(y)&:=\frac{c_n-y}{a_n}.
\end{aligned}
\]
Then, with
\[
    I_n(y):=
    \bigl(y\wedge q_n(y),\,y\vee q_n(y)\bigr),
\]
the empirical score satisfies the pathwise identity
\[
    s_n(y)=1-\widehat P_n\{I_n(y)\},
    \qquad y\in\mathbb R.
\]
The \(k\)th score summand is the indicator of the closed interval with
endpoints \(Y_k\) and
\[
    A_k:=2\mu_{-k}-Y_k=c_n-a_nY_k.
\]
Membership of \(y\) in this interval is equivalent to
\[
    (y-Y_k)(y-A_k)\le0.
\]
Since
\[
    (y-Y_k)(y-A_k)
    =
    -a_n(Y_k-y)\{Y_k-q_n(y)\},
\]
and \(a_n>0\), this event holds precisely when \(Y_k\) lies outside the
open interval with endpoints \(y\) and \(q_n(y)\).  Averaging over \(k\)
proves the identity.

Define the deterministic counterparts
\[
\begin{aligned}
    \bar c_n
    &:=
    2(1-w)\mu_0+\frac{2wn}{n-1}\theta,\\
    q_n^0(y)
    &:=
    \frac{\bar c_n-y}{a_n},\\
    I_n^0(y)
    &:=
    \bigl(y\wedge q_n^0(y),\,y\vee q_n^0(y)\bigr),\\
    s_n^0(y)
    &:=
    1-P_\theta\{I_n^0(y)\}.
\end{aligned}
\]
Let \(F_\theta\) and \(\widehat F_n\) denote the Gaussian and empirical
cdfs, and put
\[
    {K_n}:=\sup_{t\in\mathbb R}
    |\widehat F_n(t)-F_\theta(t)|,
    \qquad
    \kappa_n:=
    \frac{2wn}{a_n(n-1)}.
\]
For \(n\ge2\), \(0<w\le1\), \(a_n\ge1\), and \(n/(n-1)\le2\), so
\[
    0<\kappa_n\le4.
\]

\medskip
\noindent\textit{Step 2: Global DKW score bound.}
For every \(n\ge2\), define
\[
    R_n:=2{K_n}+L_0\kappa_n|\Ybar_n-\theta|.
\]
Then the following pathwise bound holds:
\[
    \sup_{y\in\mathbb R}
    |s_n(y)-s_{n,\mathrm{pop}}(y)|
    \le R_n+\mathbb E_\theta R_n.
\]
Moreover,
\[
    \mathbb E_\theta R_n
    \le
    \sqrt{\frac{2\pi}{n}}
    +L_0\kappa_n\sqrt{\frac{2}{\pi n}}.
\]
Consequently, for every \(\beta\in(0,1)\), with probability at least
\(1-\beta\),
\[
    \sup_{y\in\mathbb R}
    |s_n(y)-s_{n,\mathrm{pop}}(y)|
    \le\epsilon^{\mathrm{DKW}}_{n,\beta},
\]
where
\[
\begin{aligned}
\epsilon^{\mathrm{DKW}}_{n,\beta}
:={}&
2\sqrt{\frac{\log(4/\beta)}{2n}}
+L_0\kappa_n\sqrt{\frac{2\log(4/\beta)}{n}}\\
&+\sqrt{\frac{2\pi}{n}}
+L_0\kappa_n\sqrt{\frac{2}{\pi n}}.
\end{aligned}
\]
For any open interval \(I\), continuity of \(F_\theta\) and the definition
of \({K_n}\) give
\[
    |\widehat P_n(I)-P_\theta(I)|\le2{K_n}.
\]
The intervals \(I_n(y)\) and \(I_n^0(y)\) share the endpoint \(y\), and
their other endpoints satisfy
\[
    |q_n(y)-q_n^0(y)|
    =
    \kappa_n|\Ybar_n-\theta|.
\]
Their symmetric difference therefore has length
\(\kappa_n|\Ybar_n-\theta|\).  Since the Gaussian density is bounded by
\(L_0\),
\[
\begin{aligned}
|s_n(y)-s_n^0(y)|
&\le
|\widehat P_n\{I_n(y)\}-P_\theta\{I_n(y)\}|\\
&\quad+
|P_\theta\{I_n(y)\}-P_\theta\{I_n^0(y)\}|\\
&\le
2{K_n}+L_0\kappa_n|\Ybar_n-\theta|
=R_n
\end{aligned}
\]
uniformly in \(y\).  Because
\(s_{n,\mathrm{pop}}(y)=\mathbb E_\theta s_n(y)\) and \(s_n^0\) is
deterministic,
\[
    |s_n^0(y)-s_{n,\mathrm{pop}}(y)|
    \le\mathbb E_\theta R_n.
\]
The triangle inequality proves the first assertion.

The Dvoretzky--Kiefer--Wolfowitz inequality with Massart's sharp constant
\citep{massart1990tight} gives
\[
    \mathbb P_\theta({K_n}>u)\le2e^{-2nu^2},
    \qquad
    \mathbb E_\theta {K_n}
    \le\sqrt{\frac{\pi}{2n}}.
\]
Also, \(\Ybar_n-\theta\sim \Ns(0,1/n)\), so
\[
\begin{aligned}
    \mathbb P_\theta(|\Ybar_n-\theta|>v)
    &\le2e^{-nv^2/2},\\
    \mathbb E_\theta|\Ybar_n-\theta|
    &=\sqrt{\frac{2}{\pi n}}.
\end{aligned}
\]
Thus the expectation bound follows.  Finally take
\[
    u=\sqrt{\frac{\log(4/\beta)}{2n}},
    \qquad
    v=\sqrt{\frac{2\log(4/\beta)}{n}},
\]
and apply a union bound to the two tail events.

\medskip
\noindent\textit{Step 3: Empirical boundary score.}
Lemma~\ref{lem:extended-normal-full-conformal-equivalence} and
\eqref{eq:exact-threshold-main} already give
\(C_n^\alpha=\{y:s_n(y)\ge\alpha_n\}\) and
\(r_n=|\alpha_n-\alpha|\le1/n\). We now prove the additional boundary
identity. Under the continuous Gaussian model, almost surely
\[
    s_n(b)=\alpha_n
    \qquad\text{for every }b\in\partial C_n^\alpha.
\]
The population sample-size condition implies \(n\) is large enough that
\[
    \frac{1}{n}\le \alpha_n \le 1,
\]
so \(0<\alpha_n\le1\) and the threshold is nontrivial.

Under the continuous Gaussian model,
the endpoints
\[
    \{Y_1,\ldots,Y_n,A_1,\ldots,A_n\}
\]
are distinct almost surely.  Indeed, using
\(A_k=c_n-a_nY_k\) with \(a_n>0\), each possible equality between two
distinct members is a nonconstant affine equality in the Gaussian vector
\(Y_{1:n}\), and hence has probability zero.  The score is constant between
consecutive endpoints, so every empirical boundary point is one of these
endpoints and only one indicator changes there; the jump is always of size
\(1/n\).

The superlevel set \(\{s_n\ge\alpha_n\}\) is closed because each score
summand is the indicator of a closed interval.

For any empirical boundary point \(b\in\partial C_n^\alpha\), the score is exactly equal to the threshold:
\[
s_n(b)=\alpha_n.
\]
To see this, write \(s_n(b)=j/n\) and \(\alpha_n=k/n\), where \(j,k\in\{0,1,\ldots,n\}\). Closedness gives \(j\ge k\). Because exactly one closed-interval indicator changes at \(b\), the score on the adjacent side outside \(C_n^\alpha\) is \((j-1)/n<k/n\). Hence \(j=k\).

\medskip
\noindent\textit{Step 4: Localization on the global DKW event.}
Let
\[
    \mathcal E^{\mathrm{DKW}}_{n,\beta}
    :=
    \left\{
        \sup_{y\in\mathbb R}
        |s_n(y)-s_{n,\mathrm{pop}}(y)|
        \le\epsilon^{\mathrm{DKW}}_{n,\beta}
    \right\}.
\]
Step 2 gives
\[
    \mathbb P_\theta
    \{\mathcal E^{\mathrm{DKW}}_{n,\beta}\}
    \ge1-\beta.
\]
Suppose
\[
    \epsilon^{\mathrm{DKW}}_{n,\beta}+r_n
    <\frac{\gamma_r}{2}.
\]
Then \(\Cp\subseteq\mathcal K_r\) on
\(\mathcal E^{\mathrm{DKW}}_{n,\beta}\).
On \(\mathcal E^{\mathrm{DKW}}_{n,\beta}\), an empirical boundary point
\(b\notin\mathcal K_r\) would satisfy, by the population exterior margin,
\[
    |s_{n,\mathrm{pop}}(b)-\alpha|
    \ge\frac{\gamma_r}{2}.
\]
On the other hand, the exact boundary identity gives
\[
\begin{aligned}
|s_{n,\mathrm{pop}}(b)-\alpha|
&\le
|s_{n,\mathrm{pop}}(b)-s_n(b)|
+|\alpha_n-\alpha|\\
&\le
\epsilon^{\mathrm{DKW}}_{n,\beta}+r_n
<\frac{\gamma_r}{2},
\end{aligned}
\]
a contradiction.  Therefore
\[
    \Cp\subseteq\mathcal K_r
\]
on the same global score event; no additional localization failure
probability is required.

\medskip
\noindent\textit{Step 5: Finite-sample Hausdorff transfer.}
Put
\[
    e^{\mathrm{DKW}}_{n,\beta}
    :=
    \epsilon^{\mathrm{DKW}}_{n,\beta}+r_n.
\]
Suppose
\[
    e^{\mathrm{DKW}}_{n,\beta}<\frac{\gamma_r}{2},
    \qquad
    \frac{2e^{\mathrm{DKW}}_{n,\beta}}{m_{\alpha,r}}
    \le\frac r2.
\]
Then, with probability at least \(1-\beta\),
\[
    d_H(\Cp,B^*_{n,\mathrm{pop}})
    \le
    \frac{2e^{\mathrm{DKW}}_{n,\beta}}{m_{\alpha,r}}.
\]
Work on \(\mathcal E^{\mathrm{DKW}}_{n,\beta}\), whose probability is at
least \(1-\beta\).  Step 4 places every
\(b\in\Cp\) in \(\mathcal K_r\).  Hence the inverse-Lipschitz property and
the boundary identity in Step 3 give
\[
\begin{aligned}
d(b,B^*_{n,\mathrm{pop}})
&\le
\frac{|s_{n,\mathrm{pop}}(b)-\alpha|}{m_{\alpha,r}}\\
&\le
\frac{
|s_{n,\mathrm{pop}}(b)-s_n(b)|
+|\alpha_n-\alpha|
}{m_{\alpha,r}}\\
&\le
\frac{e^{\mathrm{DKW}}_{n,\beta}}{m_{\alpha,r}}.
\end{aligned}
\]
Therefore
\[
    d_{\to}(\Cp,B^*_{n,\mathrm{pop}})
    \le
    \frac{e^{\mathrm{DKW}}_{n,\beta}}{m_{\alpha,r}}.
\]

For the reverse direction, fix
\(b^*\in B^*_{n,\mathrm{pop}}\) and set
\[
    t^{\mathrm{DKW}}_{n,\beta}
    :=
    \frac{2e^{\mathrm{DKW}}_{n,\beta}}{m_{\alpha,r}}.
\]
The root-clearance property and the assumed bound on
\(t^{\mathrm{DKW}}_{n,\beta}\) keep
\(b^*\pm t^{\mathrm{DKW}}_{n,\beta}\) inside the same component of
\(\mathcal K_r\).  At the left root, the oriented slope bound yields
\[
\begin{aligned}
s_{n,\mathrm{pop}}(b^*-t^{\mathrm{DKW}}_{n,\beta})
&\le\alpha-2e^{\mathrm{DKW}}_{n,\beta},\\
s_{n,\mathrm{pop}}(b^*+t^{\mathrm{DKW}}_{n,\beta})
&\ge\alpha+2e^{\mathrm{DKW}}_{n,\beta},
\end{aligned}
\]
with the inequalities reversed at the right root.  Global score control
then gives, at the left root,
\[
\begin{aligned}
s_n(b^*-t^{\mathrm{DKW}}_{n,\beta})
&\le
\alpha-\epsilon^{\mathrm{DKW}}_{n,\beta}-2r_n
<\alpha-r_n\le\alpha_n,\\
s_n(b^*+t^{\mathrm{DKW}}_{n,\beta})
&\ge
\alpha+\epsilon^{\mathrm{DKW}}_{n,\beta}+2r_n
>\alpha+r_n\ge\alpha_n.
\end{aligned}
\]
The two points have opposite membership in the closed set
\(C_n^\alpha\), so an empirical boundary point lies between them.  The
same argument at the right root proves
\[
    d_{\to}(B^*_{n,\mathrm{pop}},\Cp)
    \le
    \frac{2e^{\mathrm{DKW}}_{n,\beta}}{m_{\alpha,r}}.
\]
Taking the maximum of the two directed bounds proves the transfer claim.

\medskip
\noindent\textit{Step 6: Constants and empirical sample-size condition.}
Recall that \(r=z_\alpha/2\), and let \(m_{\alpha,r}\) and \(\gamma_r\)
be the constants from Step 2 of the population proof. Since \(\kappa_n\le4\)
and \(\log(4/\beta)\ge\log 4\), the formula in
Step 2 implies that there is a finite universal constant
\(K_{\mathrm{DKW}}>0\), independent of \(n\) and \(\beta\), such that
\[
    \epsilon^{\mathrm{DKW}}_{n,\beta}
    \le
    K_{\mathrm{DKW}}
    \sqrt{\frac{\log(4/\beta)}{n}}.
\]
\begingroup
Put
\[
 b_\alpha:=\min\left\{\frac{\gamma_r}{2},
                  \frac{m_{\alpha,r}r}{4}\right\}>0.
\]
The two smallness conditions in Step 5 hold whenever
\(e^{\mathrm{DKW}}_{n,\beta}<b_\alpha\). If
\[
 n\ge C_{\mathrm{DKW}}(\alpha)\{1+\log(4/\beta)\},
\]
then
\[
 e^{\mathrm{DKW}}_{n,\beta}
 \le \frac{K_{\mathrm{DKW}}}
          {\sqrt{C_{\mathrm{DKW}}(\alpha)}}
     +\frac{1}{C_{\mathrm{DKW}}(\alpha)}.
\]
Choose the finite constant \(C_{\mathrm{DKW}}(\alpha)\) large enough that
this upper bound is strictly smaller than \(b_\alpha\). Step 5 then gives,
on an event of probability at least \(1-\beta\),
\endgroup
\[
    d_H(\Cp,B^*_{n,\mathrm{pop}})
    \le
    \frac{2}{m_{\alpha,r}}
    \left\{
        K_{\mathrm{DKW}}
        \sqrt{\frac{\log(4/\beta)}{n}}
        +\frac1n
    \right\}.
\]
Choosing
\(C_{\mathrm{emp}}=2\max\{K_{\mathrm{DKW}},1\}/m_{\alpha,r}\) proves
\eqref{eq:dkw-empirical-boundary-rate}. Since \(K_{\mathrm{DKW}}\) is
universal and \(r=z_\alpha/2\), both \(C_{\mathrm{DKW}}\) and
\(C_{\mathrm{emp}}\) depend only on \(\alpha\).
\endgroup
\end{proof}

\begin{remark}[Extensions to varying sequences]
\label{rem:varying-sequences}
If \(\beta=\beta_n\) varies with \(n\), the same conclusions hold whenever
\(\log(4/\beta_n)=o(n)\).  If in addition
\(\beta_n\le\bar\beta<1\), then
\(\log(4/\beta_n)\asymp\log(1/\beta_n)\).  If only the means
\(\theta_n,\mu_{0,n}\) vary while \(\alpha\) and \(\tau_0^2\) remain {fixed},
then \({\Delta}_n:=|\mu_{0,n}-\theta_n|=o(n)\) is sufficient for the
population argument.  If \(\tau_{0,n}^2\) also varies, the required
condition is the exact deleted-sample displacement condition
\[
    |h_n|
    =
    \frac{\tau_{0,n}^{-2}}
         {\tau_{0,n}^{-2}+n-1}\,{\Delta}_n
    \longrightarrow0.
\]
\end{remark}

\subsection{{Proofs of the diagnostic bounds}}
\label{app:normal-normal-diagnostic-proofs}

\begin{proof}[{Joint proof of Theorem~\ref{thm:normal-normal-misspecified}
and Corollaries~\ref{cor:normal-normal-well-specified},
\ref{cor:normal-normal-prior-predictive}, and
\ref{cor:normal-normal-prior-predictive-centered}}]
\begingroup
\begingroup
Let
\[
 C_0(\alpha):=
 \max\{C_{\mathrm{geom}}(\alpha),C_{\mathrm{DKW}}(\alpha)\}.
\]
If
\[
 n\ge C_0(\alpha)
 \{1+\tau_0^{-2}\Delta+\log(4/\beta)\},
\]
then the sample-size conditions in both approximation propositions hold.
Indeed, the displayed bound is at least
\(C_{\mathrm{geom}}(\alpha)\{1+\tau_0^{-2}\Delta\}\) and at least
\(C_{\mathrm{DKW}}(\alpha)\{1+\log(4/\beta)\}\).

On the empirical event from
Proposition~\ref{prop:dkw-empirical-boundary-approximation}, define
\endgroup
\[
\begin{aligned}
 E_{n,\beta}
 &:={}C_{\mathrm{pop}}\left(\frac{\Delta}{n}+\frac1n\right)\\
 &\quad+C_{\mathrm{emp}}\left\{
 \sqrt{\frac{\log(4/\beta)}{n}}+\frac1n\right\}
\end{aligned}
\]
so the ordinary triangle inequality through \(B^*_{n,\mathrm{pop}}\) gives
\[
 d_H(\partial C_n^\alpha,B^*_\theta)\le E_{n,\beta}.
\]
This event has probability at least \(1-\beta\).

\medskip
\noindent\textit{Prior-center target with \(\Delta>0\).}
Since \(d_H(B^*_\theta,B_{R_c})=\Delta\), the reverse triangle inequality
gives
\[
 {D_n(R_c)\ge\Delta-d_H(\partial C_n^\alpha,B^*_\theta).}
\]
Substituting the boundary-approximation bound proves
\eqref{eq:misspecified-separation-rate}. For fixed \(\Delta>0\), the
subtracted error tends to zero, so the boundary discrepancy remains asymptotically separated from zero.

\medskip
\noindent\textit{Prior-center target with \(\Delta=0\).}
When \(\Delta=0\), \(B_{R_c}=B^*_\theta\). The same constants and event
give
\[
{
\begin{aligned}
 D_n(R_c)
 &\le d_H(\partial C_n^\alpha,B^*_\theta)\\
 &\le \frac{C_{\mathrm{pop}}}{n}
       +C_{\mathrm{emp}}\left\{
         \sqrt{\frac{\log(4/\beta)}{n}}+\frac1n\right\}.
\end{aligned}
}
\]
This proves the bound. Its validity for every fixed
\(\beta\in(0,1)\) also gives the stated stochastic rate and convergence
in probability.

\medskip
\noindent\textit{Prior-predictive target.}
For any nonempty compact target boundary \(B_R\), the Hausdorff triangle inequalities give the two-sided transfer bound
\begin{equation}
\label{eq:normal-normal-reference-transfer-revised}
\bigl|D_n(R)-d_H(B^*_\theta,B_R)\bigr|
\le d_H(\partial C_n^\alpha,B^*_\theta).
\end{equation}
For two boundaries with centers \(c_1,c_2\) and positive radii \(r_1,r_2\),
\[
\begin{aligned}
&d_H(\{c_1-r_1,c_1+r_1\},\{c_2-r_2,c_2+r_2\})\\
&\qquad=\max\{|(c_1-c_2)-(r_1-r_2)|,
|(c_1-c_2)+(r_1-r_2)|\}\\
&\qquad=|c_1-c_2|+|r_1-r_2|.
\end{aligned}
\]
The ordered endpoint pairing gives the upper bound, and the extreme endpoints give the reverse bound. Therefore \(d_H(B^*_\theta,B_{R_{\mathrm{pp}}})=\Delta+b_\tau\). The lower side of \eqref{eq:normal-normal-reference-transfer-revised}, together with \(d_H(\partial C_n^\alpha,B^*_\theta)\le E_{n,\beta}\), gives
\[
D_n(R_{\mathrm{pp}})\ge \Delta+b_\tau-E_{n,\beta}
\qquad(\Delta>0),
\]
which proves Corollary~\ref{cor:normal-normal-prior-predictive}. When \(\Delta=0\), the upper side of \eqref{eq:normal-normal-reference-transfer-revised} gives
\[
D_n(R_{\mathrm{pp}})\le b_\tau+
\frac{C_{\mathrm{pop}}}{n}
+C_{\mathrm{emp}}\left\{
\sqrt{\frac{\log(4/\beta)}{n}}+\frac1n\right\},
\]
which proves Corollary~\ref{cor:normal-normal-prior-predictive-centered}. The same two-sided transfer bound gives the stated stochastic rates and convergence.

\medskip
\noindent\textit{Unsimplified finite-sample bound.}
Before applying the bounds in
\eqref{eq:population-parameter-bounds}, Step 4 of the population proof gives
\[
 \Delta_{n,\mathrm{pop}}
 :=\frac{L_h|h_n|+L_xx_n}{c_{\alpha,\eta}},
 \qquad \eta=z_\alpha/2.
\]
Step 5 of the empirical proof gives, on the same event and with
\(r=z_\alpha/2\),
\[
 d_H(\partial C_n^\alpha,B^*_\theta)
 \le \Delta_{n,\mathrm{pop}}
 +\frac{2}{m_{\alpha,r}}
   \left(\epsilon^{\mathrm{DKW}}_{n,\beta}+r_n\right).
\]
The ordinary triangle inequality gives this display from the population and
empirical approximation bounds. Combining it with
\(d_H(B^*_\theta,B_{R_c})=\Delta\) and the reverse triangle inequality
therefore yields
\[
\begin{aligned}
&\mathbb P_\theta\left\{
d_H(\Cp,B_{R_c})
\ge \Delta-\Delta_{n,\mathrm{pop}}
-\frac{2}{m_{\alpha,r}}
 \left(\epsilon^{\mathrm{DKW}}_{n,\beta}+r_n\right)
\right\}\\
&\hspace{12em}\ge1-\beta.
\end{aligned}
\]
The population and empirical sample-size conditions stated in the two
propositions are sufficient for every quantity used in this display.
\endgroup
\end{proof}

\section{Normal--normal numerical validation}
\label{app:normal-normal-validation}

\begingroup
For the numerical illustration in
Section~\ref{subsec:normal-normal-validation}, the observations are independent
draws from \(\Ns(0,1)\), with \(\theta=0\), and the working priors are
\(\Ns(\mu_0,0.5)\). The prior-predictive comparison uses
\(\mu_0\in\{0,0.25,0.5,1,2\}\) and
\(n\in\{10,20,30,50,100,200,500,1000,2000\}\). For each \(n\), 4,000
datasets generated with seed 12345 are shared across the prior means. Each
full-conformal boundary is compared with
\(R_{\mathrm{pp}}=\Ns(\mu_0,1.5)\) and with the posterior-predictive target
\(R_n=\Ns(m_n,1+v_n)\). The latter is computed once from the \(n\)
observations and excludes candidate \(y\). The extended posterior display
uses \(n=10,20,200,1000\) and
\(\mu_0=0,0.25,\ldots,6\), evaluated on the same datasets.

Lemma~\ref{lem:extended-normal-full-conformal-equivalence} gives the
complete boundary without a candidate grid. We use weak score comparisons,
strict acceptance \(p_{\mathrm{full}}(y)>\alpha\), and the cutoff
\(k_\alpha=\lfloor\alpha(n+1)\rfloor\). Every finite boundary point enters
the symmetric Hausdorff distance.

For the posterior-target limit, let
\(B^*_\theta=\{\theta-z_\alpha,\theta+z_\alpha\}\) and
\(B_{R_n}=\{m_n-z_\alpha\sqrt{1+v_n},m_n+z_\alpha\sqrt{1+v_n}\}\).
The Hausdorff triangle inequality gives
\[
\begin{aligned}
 D_n(R_n)\le{}&d_H(\partial C_n^\alpha,B^*_\theta)\\
 &+|m_n-\theta|+z_\alpha\{\sqrt{1+v_n}-1\}.
\end{aligned}
\]
For fixed \(\mu_0,\theta\) and \(0<\tau_0^2<\infty\),
Propositions~\ref{prop:population-boundary-approximation}
and~\ref{prop:dkw-empirical-boundary-approximation} make the first term
\(O_{\mathbb P}(n^{-1/2})\). Writing \(\lambda_0=\tau_0^{-2}\), we have
\(\Ybar_n-\theta=O_{\mathbb P}(n^{-1/2})\) and
\(n/(n+\lambda_0)=O(1)\), while the prior-mean bias in \(m_n\) and the
predictive half-width correction are \(O(n^{-1})\). Hence
\(D_n(R_n)=O_{\mathbb P}(n^{-1/2})\to0\) in probability. The fixed
prior-predictive target instead retains the limit \(\Delta+b_\tau\).
\endgroup

\section{{Projection methodology and GP computational details}}
\label{app:gp-computational-details}

\subsection{ECDF representation of the projection scores}
\label{app:gp-projection-ecdf}

Fix a candidate target \(k\) and projection direction \((b,r)\), and abbreviate \(X_i=X_{i,k,br}\). Let \(\eta=\log\ell\) and \(\eta_k=\log\ell_k\), with the working model specified in Section~\ref{subsec:gp-reference-grid-experiment}. For each candidate value \(z\), full conformal prediction uses the augmented dataset \(D_k^z=\{X_1,\ldots,X_n,z\}\). Let \(q_{k,br,z}\) and \(F_{k,br,z}\) denote the density and CDF of the common candidate-refitted scalar posterior predictive distribution defined in that section; below, we abbreviate them as \(q_z\) and \(F_z\). The Bayesian nonconformity scores in Section~\ref{subsec:experimental-score-basket} are then evaluated using this common density and CDF.
The posterior predictive is a mixture of centered Gaussian densities:
\[
\begin{aligned}
    q_z(t)
    =p(t\mid D_k^z)
    &=
    \int_{\mathbb R}
    \underbrace{p(t\mid\eta)}_{
        \Ns\!\left(
            0,
            \frac{a_{br}^{\mathsf T}C_{e^\eta}a_{br}}
                 {a_{br}^{\mathsf T}C_{\ell_k}a_{br}}
        \right)
    }
    p(\eta\mid D_k^z)\,d\eta .
\end{aligned}
\]
For fixed \(D_k^z\), the posterior measure \(p(\eta\mid D_k^z)\,d\eta\) supplies continuous mixing weights over centered Gaussian components. Changing the prior center \(\eta_k\) changes these weights, but every component remains symmetric about zero and strictly decreasing in \(\lvert t\rvert\). Consequently, the mixture density \(q_z(t)\) has the same symmetry and monotonicity, while \(F_z(t)\) is strictly increasing in \(t\).
{These properties verify the hypotheses of
Appendix~\ref{sec:rank-simplification-scope} with \(c=0\).
Applying \eqref{eq:v8-tail-rank-reduction} and
\eqref{eq:v8-density-rank-reduction}, the tail ranks are the ranks of
\(X_i\), and the density ranks are the ranks of \(|X_i|\), with the
comparison directions specified there. The candidate changes the common
predictive distribution but does not change these orderings within the
augmented sample. The boundary identities in
\eqref{eq:v8-empirical-boundaries} therefore apply to every
candidate-refitted posterior.}

More explicitly, let
\[
    k_\alpha=\lfloor\alpha(n+1)\rfloor,
    \qquad
    h_\alpha=n-k_\alpha+1,
\]
and denote the ordered projected values by
\(X_{(1)}\le\cdots\le X_{(n)}\).  If
\(R_i=|X_i|\) and \(R_{(1)}\le\cdots\le R_{(n)}\), the signed departures of
the empirical score boundaries from their {target} values are
\[
\begin{aligned}
    d_L(\alpha)
    &=
    -X_{(k_\alpha)}-\Phi^{-1}(1-\alpha),\\
    d_U(\alpha)
    &=
    X_{(h_\alpha)}-\Phi^{-1}(1-\alpha),\\
    d_D(\alpha)
    &=
    R_{(h_\alpha)}-\Phi^{-1}(1-\alpha/2).
\end{aligned}
\]
The corresponding scalar boundary discrepancies are
\(\Delta_\tau(\alpha)=|d_\tau(\alpha)|\) for
\(\tau\in\{L,U,D\}\).

\begingroup
{The GP experiments use \(\alpha_D=0.10\) and
\(\alpha_L=\alpha_U=0.05\).}
Under strict acceptance \(p_{\mathrm{full}}(y)>\alpha_s\), the nominal
level is not rounded and the {score-specific} finite-sample cutoffs are
\[
\begin{array}{c|rrrr}
n & 30 & 50 & 100 & 200\\ \hline
{k_D}=\lfloor0.10(n+1)\rfloor & 3 & 5 & 10 & 20\\
{k_L=k_U=\lfloor0.05(n+1)\rfloor} & {1} & {2} & {5} & {10}
\end{array}
\]
At \(n=30\), the tail boundaries are {the sample minimum and maximum.}
Outer calibration retains the
finite-rank discreteness.
\endgroup

The production implementation uses these order-statistic formulas directly;
it does not evaluate \(q_z\), \(F_z\), or a scalar posterior.

\subsection{Local Gaussian-scale benchmarks for score-specific levels}
\label{app:gp-optimal-quantile}

For a nonzero direction \(a\), write
\[
 X_{ik}(a)=\frac{a^{\mathsf T}Y_i}{\{a^{\mathsf T}C_k a\}^{1/2}}
\]
for the projection expressed in candidate-{target} units.

\begin{lemma}[Local Gaussian-scale level benchmarks]
\label{lem: optimal-quantile}
For a nonzero projection direction \(a\), let
\[
    \gamma_k(a)
    =
    \frac{a^\mathsf{T}\dot C_k a}{a^\mathsf{T}C_k a},
\]
and consider \(\eta_{k,n}=\eta_k+t/\sqrt n\), with \(t\ne0\), at any {fixed}
outer testing level \(\delta\in(0,1)\). If \(\gamma_k(a)\ne0\), the
density-score boundary has locally power-optimal level
\[
    \alpha_D^*\simeq0.138321,
\]
whereas either one-sided Gaussian tail boundary, restricted to its outward
tail \(0<\alpha<1/2\), has locally power-optimal level
\[
    \alpha_L^*=\alpha_U^*\simeq0.057623.
\]
The optimal projection direction remains \(a_k^*\) from
Lemma~\ref{lem: optimal-projection}. If \(\gamma_k(a)=0\), every level has
limiting power \(\delta\).
\end{lemma}

\begin{proof}
Fix a candidate \(k\) and a nonzero direction \(a\), and write
\[
    \gamma_k(a)
    =
    \frac{a^\mathsf{T}\dot C_k a}{a^\mathsf{T}C_k a}.
\]
Since
\(\dot C_k=\ell_k
\left.\partial C_\ell/\partial\ell\right|_{\ell=\ell_k}\), the log
reparameterization leaves the maximizing direction unchanged. The direction
depends on the {target} and maximizes standardized variance sensitivity. At
any {fixed} density-score threshold, {target}-standardized projections share
the standard normal null law and hence the same quantile noise, so it also
maximizes the directional local-power factor.
Under the local alternative \(\eta_{k,n}=\eta_k+t/\sqrt n\), the expansion
in Lemma~\ref{lem: optimal-projection} gives
\[
    \operatorname{Var}_{\eta_{k,n}}\{{X}_{ik}(a)\}
    =
    1+\frac{t\gamma_k(a)}{\sqrt n}+O(n^{-1}).
\]
Consequently, the standard deviation and the population
\((1-\alpha)\)-quantile of \(R_i(a)=|{X}_{ik}(a)|\) are
\[
    \sigma_n(a)
    =1+\frac{t\gamma_k(a)}{2\sqrt n}+O(n^{-1}),
    \qquad
    q_{\alpha,n}(a)=\sigma_n(a)c_\alpha,
\]
where \(c_\alpha=\Phi^{-1}(1-\alpha/2)\). Hence
\begin{equation}
    \sqrt n\{q_{\alpha,n}(a)-c_\alpha\}
    \longrightarrow
    \frac{t\gamma_k(a)c_\alpha}{2}.
    \label{eq:gp-alpha-population-shift}
\end{equation}

Write \(\sigma_n=\sigma_n(a)\). Along the local sequence, \(R_i(a)\) is a
half-normal variable multiplied by \(\sigma_n\), with distribution and density
\[
    F_{n,a}(r)
    =2\Phi(r/\sigma_n)-1,
    \qquad
    f_{n,a}(r)
    =\frac{2}{\sigma_n}\phi(r/\sigma_n),
    \quad r>0.
\]
Since \(q_{\alpha,n}(a)=\sigma_nc_\alpha\),
\(
    f_{n,a}\{q_{\alpha,n}(a)\}
    =
    2\phi(c_\alpha)/\sigma_n
\), and the variance appearing in the quantile central limit theorem satisfies
\[
    \frac{\alpha(1-\alpha)}
         {f_{n,a}\{q_{\alpha,n}(a)\}^2}
    =
    \frac{\sigma_n^2\alpha(1-\alpha)}
         {4\phi(c_\alpha)^2}
    \longrightarrow
    \frac{\alpha(1-\alpha)}{4\phi(c_\alpha)^2}.
\]
Consequently,
\[
    \sqrt n\{\widehat q_{\alpha,n}(a)-q_{\alpha,n}(a)\}
    \Longrightarrow
    \Ns\!\left(
        0,
        \frac{\alpha(1-\alpha)}{4\phi(c_\alpha)^2}
    \right).
\]
The conformal order-statistic convention changes the target quantile
probability by only \(O(n^{-1})\), and therefore does not affect this limit.
Using the corresponding population-plus-empirical decomposition,
Slutsky's theorem and \eqref{eq:gp-alpha-population-shift} therefore give
\begin{equation}
    S_{n,\alpha}(a)
    :=
    \frac{2\phi(c_\alpha)}{\sqrt{\alpha(1-\alpha)}}
    \sqrt n\{\widehat q_{\alpha,n}(a)-c_\alpha\}
    \Longrightarrow
    \Ns\{\lambda_\alpha(a,t),1\},
    \label{eq:gp-alpha-local-limit}
\end{equation}
where
\[
    \lambda_\alpha(a,t)
    =
    t\gamma_k(a)
    \frac{c_\alpha\phi(c_\alpha)}
         {\sqrt{\alpha(1-\alpha)}}.
\]

The density-boundary discrepancy is \(\Delta_{n,\alpha}(a)=|\widehat q_{\alpha,n}(a)-c_\alpha|\), so a two-sided outer calibration based on this single discrepancy has the same ordering as \(|S_{n,\alpha}(a)|\). Let \(d_\delta=\Phi^{-1}(1-\delta/2)\). If \(X\sim\Ns(\lambda,1)\), the limiting frequency with which this calibrated rule flags disagreement is
\[
    \pi_\delta(\lambda)
    =
    \Pr(|X|>d_\delta)
    =
    1-\Phi(d_\delta-\lambda)+\Phi(-d_\delta-\lambda).
\]
This function is even, and for \(\lambda>0\),
\[
    \pi_\delta'(\lambda)
    =
    \phi(d_\delta-\lambda)-\phi(d_\delta+\lambda)>0.
\]
Thus, under this local departure, the limiting detection frequency is increasing in \(|\lambda_\alpha(a,t)|\).

Moreover,
\[
|\lambda_\alpha(a,t)|
=
|t|\,|\gamma_k(a)|
\frac{c_\alpha\phi(c_\alpha)}
{\sqrt{\alpha(1-\alpha)}}.
\]
For this single-component local Gaussian-scale calculation, the direction and boundary level control separate factors. Holding \(\delta\) and \(t\ne0\) fixed does not change their maximizers: \(\delta\) changes the calibrated cutoff and resulting detection frequency because \(\pi_\delta\) is increasing in \(|\lambda|\), whereas \(|t|\) is common to all choices. Note that maximizing the direction factor recovers Lemma~\ref{lem: optimal-projection}. If \(\gamma_k(a)=0\), then \(\lambda_\alpha(a,t)=0\) for every \(\alpha\), and the limiting detection frequency remains at the reference level \(\delta\). Otherwise, it remains to maximize the \(\alpha\)-dependent factor. Parameterize it by \(c>0\), with
\[
    \alpha(c)=2\{1-\Phi(c)\},
    \qquad
    G(c)
    =
    \frac{c\phi(c)}
         {\sqrt{\alpha(c)\{1-\alpha(c)\}}}.
\]
Direct differentiation gives
\[
    \frac{d}{dc}\log G(c)
    =
    \frac1c-c+
    \frac{\phi(c)\{1-2\alpha(c)\}}
         {\alpha(c)\{1-\alpha(c)\}}.
\]
The objective tends to zero as \(c\downarrow0\) and as \(c\to\infty\).
Numerical solution of the one-dimensional maximization gives
\[
    c^*\simeq1.482072,
    \qquad
    \alpha_D^*
    =2\{1-\Phi(c^*)\}
    \simeq0.138321.
\]

For either one-sided score, put
\(z_\alpha=\Phi^{-1}(1-\alpha)\) and restrict attention to the outward tail
\(0<\alpha<1/2\). The upper population boundary is
\(q^{U}_{\alpha,n}(a)=\sigma_n(a)z_\alpha\), so
\[
    \sqrt n\{q^{U}_{\alpha,n}(a)-z_\alpha\}
    \longrightarrow
    \frac{t\gamma_k(a)z_\alpha}{2}.
\]
The one-sided quantile central limit theorem has limiting variance
\[
    \frac{\alpha(1-\alpha)}{\phi(z_\alpha)^2}.
\]
Consequently, its standardized local shift is
\[
    \lambda^{U}_\alpha(a,t)
    =
    \frac{t\gamma_k(a)}{2}
    \frac{z_\alpha\phi(z_\alpha)}
         {\sqrt{\alpha(1-\alpha)}}.
\]
The lower-tail calculation is identical by Gaussian symmetry. It remains to
maximize the final factor. Parameterizing
\(\alpha(z)=1-\Phi(z)\) gives
\[
    \frac{d}{dz}
    \log\left\{
      \frac{z\phi(z)}
           {\sqrt{\alpha(z)\{1-\alpha(z)\}}}
    \right\}
    =
    \frac1z-z+
    \frac{\phi(z)\{1-2\alpha(z)\}}
         {2\alpha(z)\{1-\alpha(z)\}}.
\]
The objective tends to zero at both endpoints. Numerical maximization yields
\[
    z^*\simeq1.575045,
    \qquad
    \alpha_L^*=\alpha_U^*
    =1-\Phi(z^*)
    \simeq0.057623.
\]
\end{proof}

We emphasize these values are sensitivity benchmarks for individual boundary discrepancies under a contiguous Gaussian scale departure, and they are \textit{not} the protocol levels used in the exploratory GP study. The experiments use \(\alpha_D=0.10\) and \(\alpha_L=\alpha_U=0.05\), which align the three population target boundaries with the endpoints of the central 90\% Gaussian interval. The local benchmarks do not determine levels that maximize detection frequency for the combined diagnostic or under other departures. Comparing score-level choices across a broader collection of departures is left for future work.

\clearpage
\begin{table}[H]
\centering
\small
\setlength{\tabcolsep}{5pt}
\renewcommand{\arraystretch}{1.15}
\caption{{Specification for the canonical 31-candidate, three-score GP study.}}
\label{tab:gp-density-specification}
\begin{tabular}{@{}p{0.25\textwidth}p{0.68\textwidth}@{}}
\hline
Quantity & Setting \\
\hline
Data-generating law & \(P^*=P_{0.2}\); \(q=20\), signal variance 1, noise standard deviation 0.1. \\
Observation grid & \(x_j=(j-1)/19\), \(j=1,\ldots,20\). \\
Sample sizes & \(n=30,50,100,200\); one complete curve is one exchangeable unit. \\
Candidate {targets} & \(\log(\ell_k/0.2)=-1.5,-1.4,\ldots,1.5\), giving 31 candidates. \\
Boundary levels & {\({\alpha_D=0.10,\ \alpha_L=\alpha_U=0.05}\); outer testing level \(\delta=0.05\). No level varies within a score.} \\
Simulation banks & 2,000 pilot, 3,999 calibration, 4,000 evaluation datasets; independent bank roles, shared data across methods and direction seeds. \\
Score & Candidate-refitted Bayesian density, lower-tail, and upper-tail scores; exact rankings by \(|Z|\), \(-Z\), and \(Z\), respectively. \\
Directions & One candidate-specific Local Optimal direction, or 20 IID directions, or one orthonormal basis (Haar-distributed) giving 20 orthogonal-basket directions (\(B=1\)). \\
Components & Three for Local Optimal; 20 for each individual-score projection basket; 60 for either combined 20-direction three-score basket. \\
Aggregation & Upper maximum of pilot-standardized absolute boundary discrepancies; separate calibration for each test. \\
Main figures & Figure~\ref{fig:gp-density-reference-grid-rejection} retains the prespecified orthogonal design with seed 12345; Figure~\ref{fig:gp-scores-local-vs-orthogonal} uses pointwise medians and 10th--90th percentiles over seeds 0--19 at \(n=100\). \\
Direction variability & Appendix Figure~\ref{fig:gp-reference-grid-seed-bands} gives orthogonal-basket medians and 10th--90th percentiles over seeds 0--19 at all four sample sizes. \\
Illustration & The {target}-grid illustration retains seed 12345. The projection-design comparison includes all 20 audited direction realizations, with no individual-seed selection. \\
Random data streams & Scheduling-invariant streams are frozen by sample size, bank role, and candidate. Main and audit validation confirms matching simulation-bank provenance. \\
\hline
\end{tabular}
\end{table}
\clearpage

\subsection{Sensitivity to projection directions}
\label{app:gp-direction-sensitivity}

\begin{figure}[H]
\centering
\includegraphics[width=0.85\linewidth]{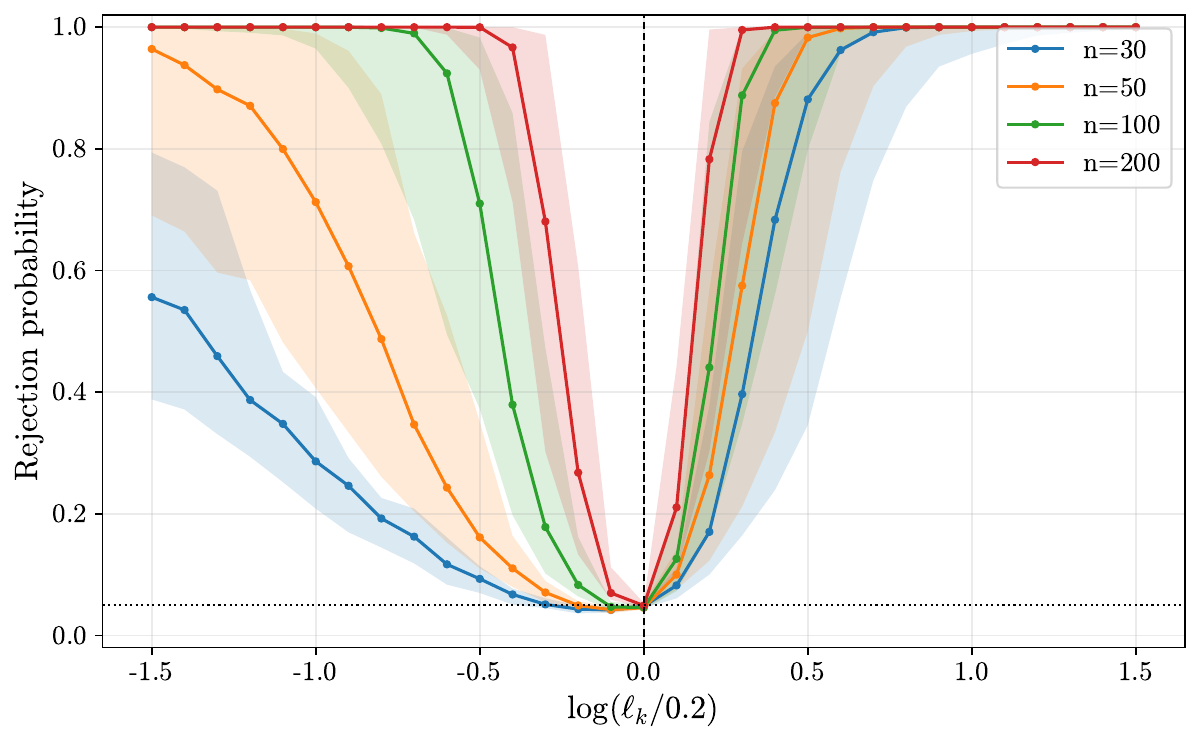}
\caption{Sensitivity of the three-score orthogonal projection basket to
direction choice in Experiment~1. For each \(n=30,50,100,200\), curves
show pointwise median rejection frequencies over direction seeds 0--19,
and shading gives empirical 10th--90th percentiles, computed separately
at each candidate. Each basis contains 20 directions and produces a
60-component basket. The DGP is \(P_{0.2}\), and the 31 candidate targets
satisfy \(\log(\ell_k/0.2)=-1.5,-1.4,\ldots,1.5\). At each sample size
and candidate, every basis receives separate pilot standardization and null
calibration using the same raw banks of 2,000 pilot and 3,999 calibration
datasets. A shared bank of 4,000 evaluation datasets is used across
candidates and direction seeds at each sample size. The bands describe
variation across bases conditional on these banks; they are not confidence
intervals and do not quantify variability from independently regenerating
the banks. Boundary levels are \(\alpha_D=0.10\) and
\(\alpha_L=\alpha_U=0.05\), with outer level \(\delta=0.05\).
The horizontal dotted line marks \(\delta\), and the vertical dashed line
marks the true parameter. Complete settings appear in
Table~\ref{tab:gp-density-specification}.}
\label{fig:gp-reference-grid-seed-bands}
\end{figure}

Figure~\ref{fig:gp-reference-grid-seed-bands} complements the prespecified
orthogonal basket in Figure~\ref{fig:gp-density-reference-grid-rejection}
by summarizing 20 direction realizations separately at each candidate and
sample size. Its \(n=100\) summaries coincide with those for the orthogonal
basket in Figure~\ref{fig:gp-scores-local-vs-orthogonal}.

\clearpage

\section{Cable projection design and conditional uncertainty}
\label{app:cable-robustness}

\subsection{Frozen representation and score boundaries}
\label{app:cable-score-boundaries}
We use the fixed official Cable data-split described in
Section~\ref{subsec:mvtec-cable}. The defective test images cover eight defect
categories. Images are loaded with OpenCV, converted
from BGR to RGB, linearly resized directly to \(224\times224\), and
normalized using ImageNet channel means and standard deviations.
EfficientNet-B0 from \texttt{efficientnet-pytorch} version 0.6.3 is used for evaluation. {We extract the
output of its penultimate MBConv stage. For a \(224\times224\) input, this
stage returns a \(192\times7\times7\) activation tensor, which we average over
its 49 spatial locations to obtain a 192-dimensional vector.} Full-SVD leading-PC PCA retains 99\% of training
variance, giving \(q=\CableDimension\) and retained variance
\CableRetainedVariance{}. The training-feature sample mean and
Ledoit--Wolf covariance determine the Gaussian {target} and symmetric
covariance inverse square root used for whitening.

Our implementation uses ordinary leading-principal-component PCA rather than the low-variance NPCA alternative of Rippel et al.; it uses each training image once, without augmentation or five-fold averaging. Because discarded low-variance components may contain anomaly information, the retained representation is itself a limitation of the analysis.

For a unit direction \(a\), write \(t=a^\top W\). The frozen projected
{target} supplies the scores
\begin{align*}
 S_D(t)&=-\log\phi(t), &\alpha_D&=0.10,\\
 S_L(t)&=-\log\Phi(t), &\alpha_L&={0.05},\\
 S_U(t)&=-\log\{1-\Phi(t)\}, &\alpha_U&={0.05},
\end{align*}
where \(\phi\) and \(\Phi\) are the standard normal density and CDF. These
are {fixed}-{target} conformal rank constructions: the {target} is not
refitted after appending a candidate observation.
{The strict monotonicity of \(\Phi\) and strict decrease of
\(\phi(t)\) in \(|t|\) give the boundary identities in
Appendix~\ref{sec:rank-simplification-scope} with \(c=0\).}
For component \(j\),
the discrepancy is
\begin{equation}
 \label{eq:cable-statistic}
 \Delta_j=d_H\!\left(\partial_{\mathrm{fin}}\widehat C_j,
                         \partial_{\mathrm{fin}}C^0_j\right),
\end{equation}
using every finite boundary point. The pilot standardization
\ifcsname r@sec:component-standardization\endcsname
in Section~\ref{subsec:component-standardization} and upper-maximum calibration
\else
and upper-maximum calibration
\fi
in Section~\ref{subsec:experimental-calibration}
are applied to these discrepancies.

\begingroup
The population density boundaries remain \(\pm\Phi^{-1}(0.95)\).
The lower- and upper-score boundaries are \(\Phi^{-1}({0.05})\) and
\(\Phi^{-1}({0.95})\){, the same endpoints}. At \(n=58\), {the density cutoff is}
\(\lfloor59(0.10)\rfloor=5\){, and each tail cutoff is \(\lfloor59(0.05)\rfloor=2\)}. Writing \(t_{(r)}\) for projected
order statistics and \(|t|_{(r)}\) for ordered absolute projections,
the density radius is \(|t|_{(54)}\), the lower boundary is \({t_{(2)}}\),
and the upper boundary is \({t_{(57)}}\).
\endgroup The Hausdorff discrepancy reduces
to the absolute difference of the radii for the symmetric density sets
and to the absolute difference of the single finite boundaries for each
tail set.

\subsection{{Projection designs and calibration}}
{For the fitted Cable target, we use seed 20260929 to generate
20 orthonormal bases by QR orthogonalization of independent Gaussian
matrices with fixed sign conventions. We denote these one-basis
projection designs by \(Q_0,\ldots,Q_{19}\). Each design contains 117
directions and therefore 351 CPR components. Design 0 is the primary
design, and all 20 designs are reported without selecting one for
favorable results. Each design receives its own joint calibration,
accounting for dependence between directions and, for CPR, between
scores.}

Each simulated assessment dataset contains \(n=58\) vectors whitened using the mean and covariance refitted to an independently simulated training sample, as detailed in Appendix~\ref{app:cable-training-refit}. All projections within a replicate are computed from that same multivariate assessment dataset. CPR uses 2,000 independent pilot datasets to estimate component means and sample standard deviations. Each procedure then uses 3,999 independent calibration datasets and 4,000 additional fitted-reference checks. The plus-one upper-rank calibration includes ties, has rank grid \(1/4000\), and flags disagreement at outer level \(\delta=0.05\). Pilot, calibration, and check banks have independent roles. Methods and projection designs share cached training simulation, refitting, and whitening replicates, yielding paired comparisons. Comparisons on the observed data also reuse the same frozen features, training fit, and contamination batches. The 4,000 checks evaluate reference calibration under the fixed fitted simulator; they do not assess whether the real-image features follow that simulator.

\subsection{{Training-refitted calibration and size assessment}}
\label{app:cable-training-refit}
\begingroup
{We use a fitted parametric bootstrap that represents estimation of the mean and Ledoit--Wolf covariance.} Its motivating family-level question is whether the training and assessment vectors are independent draws from one $N_q(\mu,\Sigma)$ distribution for some unknown $\mu$ and positive-definite $\Sigma$, in an idealized fixed representation. Feature extraction, the observed training PCA map, retained dimension, and projection designs remain fixed. In each replicate, independent training and test samples of sizes 224 and 58 are generated in the retained coordinates from $N_q(\widehat\mu,\widehat\Sigma)$. The replicate's sample mean and Ledoit--Wolf covariance are fitted on its training sample and used to whiten its test sample. {CPR and projected AD statistics} are then recomputed using the same frozen projection designs.

{The 2,000 pilot, 3,999 calibration, and 4,000 known-fitted-null check datasets have independent simulation roles. CPR component standardizers are estimated from the pilot bank and held fixed for the observed, calibration, and check statistics; each procedure uses its own statistics from the shared calibration bank.} {Independent checks under the fixed fitted generator produced rejection frequencies near \(0.05\) across the 20 retained designs for both procedures. These checks condition on the completed banks and fixed outer generating parameters; they do not repeat estimation of the bootstrap generator across outer experiments.} {{Both procedures} use the training-refit simulator. CPR uses} ${\alpha_D=0.10,\ \alpha_L=\alpha_U=0.05}$ and $\delta=0.05$. {The bootstrap generator uses the covariance estimated from the Cable training features. Replacing it by the identity changes the Ledoit--Wolf fitting problem.}

This fitted parametric bootstrap provides an approximate reference distribution, not exact calibration for an unrestricted Gaussian family. It conditions on the observed feature representation and does not repeat PCA or retained-dimension selection. The resulting rank values measure disagreement relative to the fitted training-refit simulator; they cannot distinguish discrepancies caused by training-sample estimation from those caused by non-Gaussianity.
\endgroup

\begingroup
The repeated-experiment size screen uses 200 independent outer training/test pairs in each of two Gaussian covariance scenarios, 400 total. {The isotropic scenario generates observations with covariance \(I_q\). The Cable-shaped scenario uses the covariance estimated from the observed Cable training features, normalized to unit average marginal variance.} Each outer training sample has 224 observations and each independent assessment sample has 58. Each outer fit supplies its own bootstrap-generating mean and Ledoit--Wolf covariance, then rebuilds independent 2,000-dataset pilot and 3,999-dataset calibration banks. {Both methods share each outer pair. This repeats estimation and calibration across experiments, separately from the 4,000 checks of a fixed fitted generator.}

Table~\ref{tab:cable-bootstrap-size} reports the four retained method/scenario
rejection counts and rates, along with exact pointwise 95\% Clopper--Pearson
binomial intervals \citep{ClopperPearson1934} that quantify Monte Carlo
uncertainty in the repeated-experiment rejection rates.
\endgroup

\begingroup
Under Cable-shaped covariance, CPR flagged \(17/200=0.085\) outer experiments, with a 95\% interval of \([0.0503,0.1326]\); projected AD flagged \(11/200=0.055\), with interval \([0.0278,0.0963]\). The lower endpoint for CPR is only slightly above the reference level \(0.05\), and the projected-AD interval contains both \(0.05\) and \(0.085\). This finite screen therefore indicates possible upward calibration error for CPR in the Cable-shaped scenario but does not resolve a calibration difference between the methods. In particular, it does not support a claim of exact or empirically demonstrated 5\% reference calibration for CPR. The Cable analysis can still be interpreted as a diagnostic illustration under an explicitly approximate fitted reference. Increasing the number of outer experiments would reduce Monte Carlo uncertainty in these frequencies but would not remove approximation error from the plug-in bootstrap.
\endgroup

\begingroup
These intervals are not adjusted for multiplicity. Only the interval for CPR under Cable-shaped covariance lies entirely above 0.05, and no pointwise interval lies entirely below 0.05. With 200 experiments per scenario, an exceedance probability of 0.05 has Monte Carlo standard error approximately 0.0154. The screen uses only the first projection design and fixed PCA, so it does not establish uniform calibration across designs or validity when PCA is re-estimated. The reported procedure was not tuned using these results.
\endgroup

\begin{table}[H]
\centering
\begingroup
\caption{{The nested training-refit size screen uses 200 independent outer training/test pairs per covariance scenario, 400 total, with CPR and projected AD sharing each pair.} Every outer fit rebuilds independent 2,000-dataset pilot and 3,999-dataset calibration banks. Intervals are exact pointwise 95\% {Clopper--Pearson} binomial intervals. {The screen uses only the first projection design and fixed PCA.} {The CPR score levels are \(\alpha_D=0.10,\ \alpha_L=\alpha_U=0.05\).}}
\label{tab:cable-bootstrap-size}
\small
\setlength{\tabcolsep}{3pt}
\sbox{0}{%
\begin{tabular}{llrrl}
\hline
Covariance & Method & Rejections/outer & Rate & 95\% interval \\
\hline
\csname @@input\endcsname sections/cable_size_rows.tex
\hline
\end{tabular}}
\ifdim\wd0>\linewidth
  \resizebox{\linewidth}{!}{\usebox{0}}
\else
  \usebox{0}
\fi
\endgroup
\end{table}

\subsection{{Projected Anderson--Darling comparator}}
\label{app:cable-ad-baselines}
Projected AD uses the following univariate discrepancy for ordered probabilities \(u_{(1)},\ldots,u_{(n)}\):
\begin{equation}
\label{eq:cable-ad-statistic-revised}
\begin{aligned}
A_n^2(u_1,\ldots,u_n)
&=-n-\frac1n\sum_{i=1}^n(2i-1)\\
&\quad\times\bigl[\log u_{(i)}+
\log\{1-u_{(n+1-i)}\}\bigr],
\end{aligned}
\end{equation}
with \(n=58\). Here the AD formula measures disagreement in the CDF transforms under the Gaussian target. We obtain its calibration distribution from the training-refit simulator rather than from the classical iid-uniform AD law. To avoid taking logarithms of zero, we impose a small positive lower bound on logarithm arguments, using the same bound for observed and simulated statistics.\footnote{The lower bound is \(2^{-52}\).}

{Let \(\mathcal A_s\) denote the directions in one-basis
projection design \(s\).} Projected AD uses
\(U_{ij}=\Phi(a_j^\top W_i)\) and the raw maximum
\[
 {T_{\mathrm{proj},s}
 =\max_{j\in\mathcal A_s}A_n^2(U_{1j},\ldots,U_{nj}).}
\]
{Projected AD uses raw AD statistics without CPR's pilot standardization.}
\begingroup
The observed statistics use the original training fit; no projected mean
or variance is estimated from the held-out images. {Each of the 3,999 calibration replicates simulates independent
training and test samples, refits the mean and Ledoit--Wolf covariance on
that simulated training sample, and whitens the simulated test sample
with its new fit, as in Appendix~\ref{app:cable-training-refit}. Each
replicate then {applies the same \(\Phi\) transform and raw AD
formula along each frozen direction.}} Under the
training-refitted simulator, those transformed observations generally are
not iid uniform; their resulting AD statistics are calibrated by that
simulator, rather than by an iid-uniform AD law.

For projected AD, the maximum is recomputed over the same frozen
directions in every simulated dataset, preserving their dependence.
{Each design has its own training-refit calibration;}
no marginal-direction \(p\)-values are combined.
\endgroup
{For projected AD}, the plus-one upper-rank \(p\)-value is
\begin{equation}
 \label{eq:cable-ad-pvalue}
 p=\frac{1+\sum_{b=1}^{3999}
       \mathbf 1\{T_b^{\mathrm{cal}}\ge T_{\mathrm{obs}}\}}{4000}.
\end{equation}
Thus calibration ties are included, the minimum \(p\)-value is
\(1/4000\), and rejection occurs at \(p\le0.05\). The 4,000 further
known-null checks described above are independent of calibration.

\section{Shared calibration and scalar studies}
\label{app:shared-scalar-protocol}

\subsection{Pilot estimates and rank conventions}
\label{app:pilot-rank-conventions}

For an independent null pilot bank, we estimate
\[
 \begin{aligned}
 \widehat m_{0j}&=\frac1{B_{\mathrm{pil}}}
       \sum_{b=1}^{B_{\mathrm{pil}}}\Delta_b(j;R),\\
 \widehat\sigma_{0j}^2&=\frac1{B_{\mathrm{pil}}-1}
       \sum_{b=1}^{B_{\mathrm{pil}}}
       \{\Delta_b(j;R)-\widehat m_{0j}\}^2.
 \end{aligned}
\]
These estimates are held {fixed} for calibration and evaluation. Pilot
standard deviations are required to be positive and finite. Component selection uses the first
maximizer of the standardized components in the {fixed} basket ordering;
the selected index, score name, and signed standardized value refer to that
same component. This selection is exploratory and does not itself provide
post-selection inference.

The Bayesian scalar procedure uses the common candidate-refitted scores from Section~\ref{subsec:experimental-score-basket}, the nonrandomized full-conformal rank including ties, and strict acceptance \(p_{\mathrm{full}}(y)>\alpha_s\). The algebraic rank shortcuts preserve this construction exactly. Requested score levels are not rounded before computing the finite-sample cutoff \(k_{\alpha_s}=\lfloor\alpha_s(n+1)\rfloor\). At \(n=30,50,100,200\), the density cutoffs are \(3,5,10,20\), and each tail uses \(1,2,5,10\). Every finite boundary point contributes to the discrepancy.

The classical scalar comparators apply their statistics after the probability integral transform under the fixed target and use independent Monte Carlo calibration and evaluation roles. The \emph{Density only} baseline uses \(T_D=Z_D\), the pilot-standardized density-boundary Hausdorff discrepancy at \(\alpha_D=0.10\), and is calibrated against the upper tail of its single-component reference statistics using the same pilot standardizer as CPR. KS, CvM, and AD use their usual empirical-distribution-function statistics. All five methods apply the plus-one upper-rank convention from Section~\ref{subsec:experimental-calibration} to their own calibration-statistic arrays. Methods share calibration and evaluation datasets, while pilot, calibration, and evaluation banks have independent roles.

For an exact prescribed null, independent simulation banks, well-defined
standardization, and a continuous conditional null distribution of \(T\),
condition on the pilot bank and any independently generated projection
directions. With \(B_{\mathrm{cal}}=3999\) and \(\delta=0.05\),
rejection occurs above the 3800th calibration statistic in increasing
order. Let \(\pi_{\mathrm{bank}}\) denote the null rejection probability
for a fixed calibration bank. The probability integral transform and the
uniform order-statistic law give, across regenerated calibration banks,
\[
 \pi_{\mathrm{bank}}\sim\operatorname{Beta}(200,3800),\qquad
 \operatorname{SD}(\pi_{\mathrm{bank}})
 =\sqrt{\frac{0.05(0.95)}{4001}}\approx0.00345.
\]
For the rejection fraction \(\widehat\pi\) from 4,000 independent
evaluation datasets, the law of total variance gives
\[
 \begin{aligned}
 \operatorname{Var}(\widehat\pi)
 &=\frac{\mathbb E\{\pi_{\mathrm{bank}}(1-\pi_{\mathrm{bank}})\}}{4000}
   +\operatorname{Var}(\pi_{\mathrm{bank}})\\
 &=\frac{2(0.05)(0.95)}{4001}.
 \end{aligned}
\]
Thus the unconditional standard error is approximately \(0.00487\),
compared with the evaluation-only approximation
\(\sqrt{0.05(0.95)/4000}\approx0.00345\). Calibration variability is
modest in absolute terms, at approximately 0.345 percentage points, but
comparable to evaluation Monte Carlo error at the null. The conditional
beta law does not depend on the pilot estimates, so averaging over the
pilot bank adds no further variance term under these assumptions. These
null calculations do not quantify bank variability along the alternative
power curves.

\subsection{Prior-predictive-matched skew-normal localization experiment}
\label{app:skew-normal-specification}

The DGP and working Bayesian model are given in
Section~\ref{subsec:skew-normal-localization}. The transformed density used
in Figure~\ref{fig:skew-normal-shape-and-selection} is
\[
 \begin{aligned}
 z_a(y)&=m_a+\frac{\sqrt{v_a}}{s_0}(y-\mu_0),\\
 f_a(y)&=\frac{2\sqrt{v_a}}{s_0}\,\phi\{z_a(y)\}\Phi\{a z_a(y)\}.
 \end{aligned}
\]
The factor \(\sqrt{v_a}/s_0\) is the transformation's Jacobian.
This density has mean \(\mu_0\) and variance \(s_0^2=1+\tau_0^2\),
and satisfies \(f_{-a}(y)=f_a(2\mu_0-y)\).
At \(a=0\), it is exactly the density of \(R\).

For each candidate \(y\), conjugate updating of
\eqref{eq:skew-working-model} gives
\[
 \begin{aligned}
 \lambda_0=\tau_0^{-2},\qquad
 &v_{n+1}=\frac1{\lambda_0+n+1},\\
 &m_y=v_{n+1}\Bigl(\lambda_0\mu_0+\sum_{i=1}^nY_i+y\Bigr),
 \end{aligned}
\]
and
\[
 \mu\mid Y_{1:n},y\sim \Ns(m_y,v_{n+1}),\qquad
 q_y=\Ns(m_y,1+v_{n+1}).
\]
All \(n+1\) augmented observations are scored using this same
posterior predictive density and its CDF
\(F_y(t)=\Phi\{(t-m_y)/\sqrt{1+v_{n+1}}\}\).
We apply the three scores defined in
Section~\ref{subsec:experimental-score-basket}.
These formulas allow any \(\mu_0\in\mathbb R\) and \(\tau_0^2>0\).
Numerically, \(\mu_0=0\), \(\tau_0^2=0.5\), and the {fixed} audit
{target} is \(R=\Ns(0,1.5)\); the likelihood variance remains one.

The complete finite conformal boundaries are evaluated exactly.
{For the two tail scores, strict monotonicity of the common
predictive CDF gives the order-statistic boundaries in
Appendix~\ref{sec:rank-simplification-scope}.} The density calculation
uses the exact normal--normal full-conformal geometry, including every
finite boundary point. These are computational identities of the
Bayesian score construction. Acceptance uses \(p_{\mathrm{full}}(y)>\alpha_s\)
with weak score ties and cutoff \(\lfloor(n+1)\alpha_s\rfloor\).
Each component discrepancy is the Hausdorff distance from its {target}
boundary; {the density {target} uses \(\mu_0\pm s_0\Phi^{-1}(0.95)\),
whereas the lower and upper {target} boundaries use
\(\mu_0+s_0\Phi^{-1}({0.05})\) and \(\mu_0+s_0\Phi^{-1}({0.95})\).}
Classical goodness-of-fit comparators use the same {target} through
\(\Phi\{(Y_i-\mu_0)/s_0\}\).

We use \(a\in\{-8,-4,-2,0,2,4,8\}\),
\(n\in\{30,50,100,200\}\), and {seed} 12345.
For each \(n\), 2,000 independent \(\Ns(0,1.5)\) pilot datasets determine
the component means and sample standard deviations. A further 3,999
independent null datasets calibrate \(T=\max_{s\in\{D,L,U\}}Z_s\).
The plus-one upper-rank \(p\)-value includes calibration ties and has
grid \(1/4000\); rejection occurs at \(p\le0.05\).
The same 3,999 null datasets also supply the method-specific calibration
statistics for Density only, KS, CvM, and AD, as described above.
Evaluation uses 4,000 independently generated datasets for each
\((n,a)\), totaling 112,000 datasets.
Pilot, calibration, and evaluation streams have distinct deterministic
lineages.

At \(a=0\), the evaluation datasets are additional draws from the target distribution. Across the four sample sizes, the observed flagging frequencies for CPR, Density only, KS, CvM, and AD are near the reference level \(0.05\).

\begin{figure}[H]

\centering
\includegraphics[width=\textwidth]{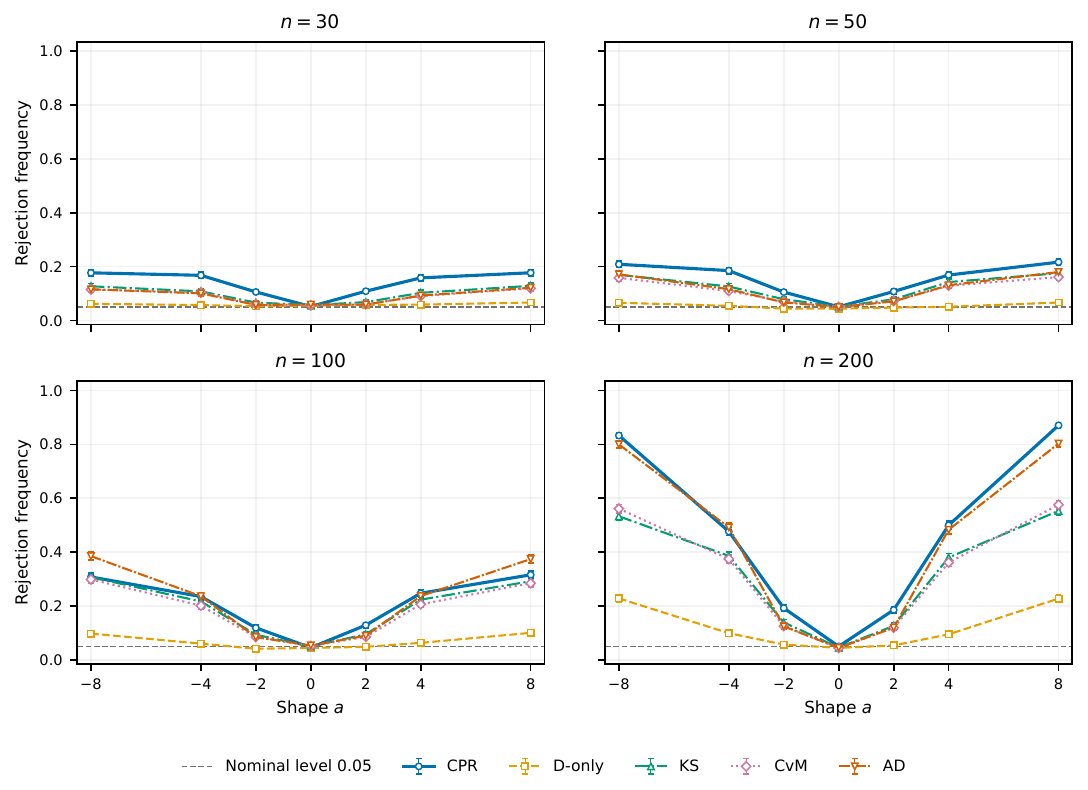}
\caption{{Rejection frequencies for CPR, Density only, KS, CvM, and AD
in the mean-and-variance-matched skew-normal experiment. Panels show
\(n=30,50,100,200\), with the same {target}, score levels, and
evaluation datasets as Figure~\ref{fig:skew-normal-diagnostic-values-by-shape}.
Each point uses 4,000 evaluation datasets. Error bars are 95\% Wilson
intervals for Monte Carlo uncertainty conditional on the frozen pilot
estimates and method-specific calibration statistics at that sample size.
The dashed horizontal line is the nominal rejection level \(0.05\);
\(a=0\) is the {target} null. Density only tests \(Z_D\) using its
single-component calibration rather than the basket maximum.} {The score levels are \(\alpha_D=0.10,\ \alpha_L=\alpha_U=0.05\).}}
\label{fig:skew-normal-rejection-by-shape}
\end{figure}

\clearpage

\begingroup
\section{Exact rank reductions and dependence on the scoring fit}
\label{sec:rank-simplification}
\label{app:rank-reductions}

\subsection{Exact reductions and boundary identities}
\label{sec:rank-simplification-scope}
Consider the scores of Section~\ref{subsec:experimental-score-basket}. For each
candidate $y$, all augmented observations $Y_1,\ldots,Y_n,y$ are evaluated
under the same predictive CDF $\widehat F_y$ and density
$\widehat q_y$, which may be candidate-refitted or fixed. The conformal
rank and acceptance convention are
\begin{equation}
 p_s(y)=\frac{1+\sum_{i=1}^n
  \mathbf1\{S_s(Y_i;y)\ge S_s(y;y)\}}{n+1},
 \qquad C_n(s)=\{y:p_s(y)>\alpha_s\}.
 \label{eq:v8-common-fit-rank}
\end{equation}

Let $n\ge1$ and $0\le\alpha_s<1$. Write
$Y_{(1)}\le\cdots\le Y_{(n)}$ and set
\[
 k_s=\lfloor(n+1)\alpha_s\rfloor,
 \qquad h_s=n+1-k_s.
\]
Let $N_s(y)$ denote the number of observations counted in
\eqref{eq:v8-common-fit-rank}. Since $N_s(y)$ is an integer,
\[
 p_s(y)>\alpha_s
 \iff 1+N_s(y)>(n+1)\alpha_s
 \iff N_s(y)\ge k_s.
\]
If $\widehat F_y$ is strictly increasing on $\mathbb R$ for every
augmented sample, monotonicity of $-\log$ and of $\widehat F_y$ gives
the pairwise comparisons below. Substituting them into
\eqref{eq:v8-common-fit-rank} gives the rank formulas, and applying the
integer-count identity above gives the acceptance inequalities:
\begin{equation}
 \begin{gathered}
 \begin{aligned}
 S_L(Y_i;y)\ge S_L(y;y)
 &\iff \widehat F_y(Y_i)\le \widehat F_y(y)
 \iff Y_i\le y,\\
 S_U(Y_i;y)\ge S_U(y;y)
 &\iff \widehat F_y(Y_i)\ge \widehat F_y(y)
 \iff Y_i\ge y,
 \end{aligned}\\[3pt]
 \begin{aligned}
 p_L(y)&=\frac{1+\sum_{i=1}^n\mathbf1\{Y_i\le y\}}{n+1},
 &p_L(y)>\alpha_L&\iff y\ge Y_{(k_L)},\\
 p_U(y)&=\frac{1+\sum_{i=1}^n\mathbf1\{Y_i\ge y\}}{n+1},
 &p_U(y)>\alpha_U&\iff y\le Y_{(h_U)}.
 \end{aligned}
 \end{gathered}
 \label{eq:v8-tail-rank-reduction}
\end{equation}
The rightmost equivalences in
\eqref{eq:v8-tail-rank-reduction} apply when the corresponding $k_s\ge1$.
Indeed, at least $k_L$ observations are no larger than $y$ exactly when
$y\ge Y_{(k_L)}$, and at least $k_U$ are no smaller than $y$ exactly
when $y\le Y_{(n+1-k_U)}$. These count identities include ties.
The candidate can change the common fitted CDF and its score values,
but strict monotonicity prevents the refit from reversing the ordering
or creating ties through CDF plateaus.

For the density score, a sufficient condition for a reduction to a function of order statistics is that
$\widehat q_y(t)=g_y(|t-c|)$, where $g_y$ is positive, finite, and strictly
decreasing on $[0,\infty)$, and where $c$ is one prescribed center \textit{unchanged}
across augmented samples and choices of scoring model or prior. Let
$A_i=|Y_i-c|$ with $A_{(1)}\le\cdots\le A_{(n)}$.
Applying monotonicity of $-\log$ and the strict decrease of $g_y$, then
substituting into \eqref{eq:v8-common-fit-rank}, gives
\begin{equation}
 \begin{aligned}
 S_D(Y_i;y)\ge S_D(y;y)
 &\iff \widehat q_y(Y_i)\le \widehat q_y(y)
 \iff |Y_i-c|\ge |y-c|,\\
 p_D(y)&=\frac{1+\sum_{i=1}^n
  \mathbf1\{|Y_i-c|\ge |y-c|\}}{n+1},\\
 p_D(y)>\alpha_D&\iff |y-c|\le A_{(h_D)}.
 \end{aligned}
 \label{eq:v8-density-rank-reduction}
\end{equation}
The final equivalence in \eqref{eq:v8-density-rank-reduction} applies when
$k_D\ge1$. By the integer-count identity, acceptance requires at least
$k_D$ absolute deviations no smaller than $|y-c|$, equivalently
$|y-c|\le A_{(n+1-k_D)}$.
Inverting these inequalities gives half-lines for the tail scores and
a closed interval for the density score. Taking their topological
boundaries gives
\begin{equation}
 \begin{aligned}
 C_n(L)&=[Y_{(k_L)},\infty),
 &\partial C_n(L)&=\{Y_{(k_L)}\},\\
 C_n(U)&=(-\infty,Y_{(h_U)}],
 &\partial C_n(U)&=\{Y_{(h_U)}\},\\
 C_n(D)&=[c-A_{(h_D)},c+A_{(h_D)}],
 &\partial C_n(D)&=\{c-A_{(h_D)},c+A_{(h_D)}\}.
 \end{aligned}
 \label{eq:v8-empirical-boundaries}
\end{equation}
Strict monotonicity rules out additional ties created by CDF or density
plateaus, but it does not rule out repeated observations $Y_i=Y_j$ or equal
absolute deviations $|Y_i-c|=|Y_j-c|$, including observations symmetric
about $c$. The weak comparisons in the $p$-values retain these
ties, so the set and boundary identities remain valid, including when
the density interval collapses to a singleton.
The finite boundary discrepancies considered here use $k_s\ge1$, as in
all reported experiments. If $k_s=0$, the integer-count condition is
automatic, so $C_n(s)=\mathbb R$ and its boundary is empty.

\subsection{Scope across the examples}
\label{app:rank-reduction-scope}

The tail reduction requires neither symmetry nor a fixed predictive center
or scale. Thus both tail boundaries are exactly empirical quantiles with the
finite-sample indices in \eqref{eq:v8-empirical-boundaries}. The density
condition is sufficient and stronger than symmetry and unimodality alone,
since density plateaus can create additional ties. Mixtures of Gaussian
densities centered at the same prescribed $c$, with positive variances and
finite predictive density, satisfy it even when their mixing weights change
with the candidate. To see the strict decrease, take $0\le r_1<r_2$.
Every positive-variance Gaussian component has a strictly larger density
at radius $r_1$ than at radius $r_2$; integrating this positive
difference against the mixing distribution preserves the strict inequality.
Appendix~\ref{app:gp-projection-ecdf} verifies the GP specialization
with $c=0$. All three GP scores therefore reduce to order statistics
of the projected observations or their absolute values.

A Gaussian predictive density centered at a fitted $m_y$ instead yields
\[
 S_D(Y_i;y)\ge S_D(y;y)
 \iff |Y_i-m_y|\ge|y-m_y|.
\]
Its common variance cancels, but its fitted center generally remains
and depends on the prior parameters. This is the distinction in the
normal--normal and normal--SN examples.
Although the exact interval-vote representation in
Appendix~\ref{app:extended-normal-full-conformal-equivalence} avoids repeatedly evaluating
posterior densities, it retains the
prior-dependent deleted-sample centers.
Table~\ref{tab:v8-rank-simplification} summarizes the scope across the examples.

\begin{table}[H]
\centering\small
\caption{Dependence of the conformal boundaries on Bayesian scoring fit,
with the observations, target, and transformations held fixed. A
$\checkmark$ means that fitting can affect the boundary, and $\times$
means that the boundary is independent of Bayesian scoring fit under the
stated construction. Unused scores are identified separately.}
\label{tab:v8-rank-simplification}
\renewcommand{\arraystretch}{1.18}
\begin{tabular}{p{0.43\textwidth}p{0.49\textwidth}}
\hline
Example & Does Bayesian fitting affect the conformal boundaries?\\
\hline
Normal--normal density illustration under both target choices
(Section~\ref{sec:normal-normal}).
& $D\;\checkmark$. The tail scores are not used here.\\
Multiple Components
(Section~\ref{subsec:normal-normal-validation}).
& $D\;\checkmark$. The tail scores are not used here.\\
Normal--SN
(Section~\ref{subsec:skew-normal-localization}).
& $D\;\checkmark$, $L\;\times$, and $U\;\times$.\\
GP Experiment 1
(Section~\ref{subsec:gp-reference-grid-experiment}).
& $D\;\times$, $L\;\times$, and $U\;\times$.\\
GP Experiment 2
(Section~\ref{subsec:gp-lengthscale-optimal-projections}).
& $D\;\times$, $L\;\times$, and $U\;\times$.\\
Cable (Section~\ref{subsec:mvtec-cable}).
& $D\;\times$, $L\;\times$, and $U\;\times$ under its fixed Gaussian
scoring construction.\\
\hline
\end{tabular}
\end{table}

Invariance to the scoring fit does not imply invariance to the target.
For example, when prior parameters define
$R=\Ns(\mu_0,1+\tau_0^2)$, changing them changes its target boundaries
even for tail scores whose conformal boundaries are unchanged.
Likewise, the GP target covariance determines normalization and the
targeted projection, and the Cable training fit determines whitening.
These transformations change the observations to which the reductions
are applied and remain consequential when the Bayesian scoring fit has
no effect.

For a basket consisting of invariant scores, these identities extend beyond
a computational shortcut. Holding the target distribution, transformations, directions,
score levels, and pilot and calibration datasets fixed, changing or omitting
Bayesian scoring fit leaves every conformal boundary, component discrepancy,
pilot standardizer, maximum statistic, and Monte Carlo $p$-value unchanged.
Indeed, \eqref{eq:v8-empirical-boundaries} first fixes the boundaries
for every assessment, pilot, and calibration sample. Their distances to
the fixed target boundaries are then unchanged, so the pilot estimates,
standardized discrepancies, maximum, and Monte Carlo rank are unchanged
by their definitions in Sections~\ref{sec:component-standardization}
and~\ref{subsec:experimental-calibration}.

\endgroup

\bibliographystyle{biblio/nessart-number}
\bibliography{biblio/references}

\end{document}